\documentclass[a4paper,12pt]{article}
\usepackage{amsmath, amssymb, graphicx, physics, bm}
\usepackage[a4paper, margin=1in]{geometry}
\usepackage{tikz, booktabs,tabularx}
\usetikzlibrary{arrows.meta,calc}
\usepackage{jheppub, appendix, mathrsfs} 
\usepackage{lineno}
\usepackage[most]{tcolorbox}
\newtcolorbox{workedexample}[1]{
    breakable,
    colback=gray!8,
    colframe=gray!50,
    coltitle=black,
    colbacktitle=gray!20,
    fonttitle=\bfseries,
    title={Worked Example: #1},
    boxrule=0.5pt,
    arc=0pt,
    left=10pt,
    right=10pt,
    top=8pt,
    bottom=8pt,
    before skip=12pt,
    after skip=12pt
}
\newcommand{\R}{\mathbb R}

\newcommand{\opbra}[1]{\langle #1\rvert}
\newcommand{\opket}[1]{\lvert #1\rangle}
\newcommand{\opbraket}[2]{\langle #1\mid #2\rangle}
\newcommand{\opmel}[3]{\langle #1\lvert #2\rvert #3\rangle}

\title{Lectures on Orthogonal Polynomials for Quantum Complexity}
\author{Jeff Murugan}
\affiliation{The Laboratory for Quantum Gravity \& Strings,\\ University of Cape Town, Private Bag, Rondebosch, 7701, South Africa\,,and\\
National Institute for Theoretical and Computational Sciences (NITheCS),\\
Stellenbosch, 7604, South Africa}

\abstract{These lectures provide a pedagogical introduction to the mathematical foundations of orthogonal polynomial theory, with particular emphasis on aspects relevant to quantum complexity and operator growth. The first lecture develops the algebraic and analytic theory of orthogonal polynomials, including their construction from positive measures, three-term recurrence relations,  and interlacing of zeros, culminating in the Christoffel–Darboux identity. The second lecture then builds on this to explore the connections with functional analysis and spectral theory. Particular attention is paid to the existence and uniqueness of orthogonality measures and the role of self-adjointness in spectral reconstruction. Finally, in an extensive third lecture, we develop the machinery of the Riemann--Hilbert problem and associated nonlinear steepest descent method to extract the asymptotic properties of orthogonal polynomials. Together, these topics establish a mathematical framework for understanding the spectral structures underlying Krylov complexity and provide a foundation for more advanced analytical approaches to quantum dynamics. The lectures are intended for advanced undergraduates, graduate students and researchers in theoretical and mathematical physics, assuming familiarity with undergraduate linear algebra, quantum mechanics and elementary complex analysis, but no prior knowledge of orthogonal polynomial theory. Even though they are organised as three lectures, this should be understood in the Arkani-Hamed sense in that they would probably form the basis for a fifteen-lecture short course.}
\begin{document}
\maketitle
\section{Lecture I: The mathematics of orthogonal polynomials}

\subsection{Introduction}
One of the central challenges in the study of quantum complexity is to understand how the dynamical properties of quantum systems are encoded in their spectral data. In the context of Krylov complexity, this relationship is particularly direct since the Lanczos coefficients that govern the growth of operators are precisely the recurrence coefficients of a family of orthogonal polynomials associated with an underlying spectral measure. This observation places the study of Krylov complexity within a rich and well-established branch of mathematics, connecting it to spectral theory, the classical moment problem, approximation theory, integrable systems and random matrix theory. More importantly, it offers the possibility of moving beyond the numerical construction of Lanczos coefficients towards an analytical understanding of their structure, asymptotic behaviour and universality. Familiarity with orthogonal polynomial theory therefore equips the quantum complexity theorist not only with a powerful set of mathematical tools, but also with a different perspective from which to formulate and address fundamental questions about operator growth, quantum chaos and the emergence of universal dynamical behaviour.\\

\noindent
Let me begin with a rather elementary mathematical question. Suppose I give you the vector space of real polynomials, $\mathcal P=\R[x]$. A perfectly natural basis is $1,x,x^2,\ldots$. Differentiation and multiplication by $x$ are particularly simple:
\begin{equation}\frac{\dd}{\dd x}x^n=nx^{n-1},\qquad x\cdot x^n=x^{n+1}.\end{equation}
However, something is missing in that we do not yet have a notion of length, angle or orthogonality. In finite-dimensional quantum mechanics we introduce an inner product $\ip{\psi}{\phi}=\sum_i\overline{\psi_i}\phi_i$. For functions we can introduce a weight, or more generally a measure,
\begin{equation}
\ip{f}{g}=\int_{\R}\overline{f(x)}g(x)\dd\mu(x).\end{equation}
Here $\opket{f}$ denotes the polynomial or function $f$ regarded as a vector in the measure-induced inner-product space; the subscript $\mu$ specifies the inner product. The advantage of measures is that continuous and discrete systems are treated on precisely the same footing. For instance, $\dd\mu(x)=\sum_{j=1}^M w_j\delta(x-x_j)\dd x$ gives $\ip{f}{g}=\sum_j w_j\overline{f(x_j)}g(x_j)$, a weighted Euclidean inner product.
For most of this lecture we're going to assume a positive measure with infinite support, finite moments of every order and $\int\dd\mu=1$. Infinite support ensures that no nonzero polynomial has zero norm. Our central question is then: \textit{given such a measure, can we construct a mutually orthogonal polynomial basis?}

\subsection{Constructing orthogonal polynomials}
\subsubsection{Monic and orthonormal polynomials}
Write $P_n(x)=x^n+c_{n,n-1}x^{n-1}+\cdots+c_{n,0}$. Such a polynomial is called \textbf{monic}. We require

\begin{equation}
   \ip{P_n}{P_m}=h_n\delta_{nm},\qquad h_n=\int P_n^2\dd\mu>0,\qquad p_n=\frac{P_n}{\sqrt{h_n}}\,,
\end{equation}
so that $\ip{p_n}{p_m}=\delta_{nm}$. The monic convention is convenient algebraically, while the orthonormal convention is natural in Hilbert space theory.

\subsubsection{Gram--Schmidt orthogonalisation}
We should all be familiar with the Gram-Schmidt algorithm from elementary linear algebra, but it will be very useful to remind ourselves of the notation since it will recur frequently in what follows. To that end, define $\mu_k=\int x^k\dd\mu(x)$, so that $\mu_0=1$. We start with $P_0=1$. Removing the projection of $x$ onto the constant polynomial gives,
\begin{equation}
   P_1=x-\frac{\ip{P_0}{x}}{h_0}P_0=x-\mu_1.
\end{equation}
Its norm is $h_1=\mu_2-2\mu_1^2+\mu_1^2=\mu_2-\mu_1^2$. Thus
\begin{equation}
   p_1(x)=\frac{x-\mu_1}{\sqrt{\mu_2-\mu_1^2}}.
\end{equation}
The denominator is simply the standard deviation. Continuing to degree two, we find
\begin{align}
   P_2&=x^2-\frac{\ip{P_0}{x^2}}{h_0}P_0-\frac{\ip{P_1}{x^2}}{h_1}P_1\\
   &=x^2-\mu_2-\frac{\mu_3-\mu_1\mu_2}{\mu_2-\mu_1^2}(x-\mu_1).
\end{align}
We now have enough to spot the general rule that
\begin{equation}
   P_n=x^n-\sum_{k=0}^{n-1}\frac{\ip{P_k}{x^n}}{h_k}P_k\,.
\end{equation}
Existence follows from Gram--Schmidt and uniqueness follows because the difference of two monic orthogonal polynomials of degree $n$ has degree at most $n-1$ and is orthogonal to itself.

\subsubsection{Symmetric measures}
For symmetric measures $\dd\mu(-x)=\dd\mu(x)$, all odd moments vanish. Hence $P_0=1$, $P_1=x$, $P_2=x^2-\mu_2$. For $P_3$, only the projection onto $P_1$ survives, with
\begin{equation}
   P_3=x^3-\frac{\mu_4}{\mu_2}x\,.
\end{equation}
The norms are
\begin{align}
   h_0&=1,\quad h_1=\mu_2,\\ h_2&=\int(x^2-\mu_2)^2\dd\mu=\mu_4-\mu_2^2,\\ h_3&=\int(x^3-\mu_4x/\mu_2)^2\dd\mu=\mu_6-\mu_4^2/\mu_2.
\end{align}
Consequently,
\begin{equation}
   \begin{aligned}p_0&=1,&p_1&=\frac{x}{\sqrt{\mu_2}},\\p_2&=\frac{x^2-\mu_2}{\sqrt{\mu_4-\mu_2^2}},&p_3&=\frac{\mu_2x^3-\mu_4x}{\sqrt{\mu_2(\mu_2\mu_6-\mu_4^2)}}.
   \end{aligned}
\end{equation}
Uniqueness also implies $P_n(-x)=(-1)^nP_n(x)$, since $(-1)^nP_n(-x)$ is another monic orthogonal polynomial of degree $n$.

\begin{workedexample}{The uniform measure}
   For $\dd\mu=\frac12\dd x$ on $[-1,1]$,
   \begin{equation}
   \mu_{2k}=\frac12\int_{-1}^1x^{2k}\dd x=\frac1{2k+1}.
   \end{equation}
   Substitution gives the normalised Legendre polynomials
   \begin{equation}
      p_0=1,\quad p_1=\sqrt3x,\quad p_2=\frac{\sqrt5}{2}(3x^2-1),\quad p_3=\frac{\sqrt7}{2}(5x^3-3x).
    \end{equation}
\end{workedexample}

\begin{workedexample}{Gaussian measure}
    For $\dd\mu=(2\pi)^{-1/2}e^{-x^2/2}\dd x$, integration by parts yields
    \begin{align}\mu_{2k}&=-\frac1{\sqrt{2\pi}}\int_{\R}x^{2k-1}\frac{\dd}{\dd x}e^{-x^2/2}\dd x\\&=(2k-1)\mu_{2k-2}=(2k-1)!! .
    \end{align}
    Hence $\mu_2=1,\mu_4=3,\mu_6=15$, giving the normalised probabilists' Hermite polynomials
    \begin{equation}
        p_0=1,\quad p_1=x,\quad p_2=\frac{x^2-1}{\sqrt2},\quad p_3=\frac{x^3-3x}{\sqrt6}.
    \end{equation}
We applied the same procedure to different measures and obtained entirely different special functions. An orthogonal polynomial family is determined by its underlying measure.
\end{workedexample}
\begin{figure}[tbp]\centering\includegraphics[width=.48\linewidth]{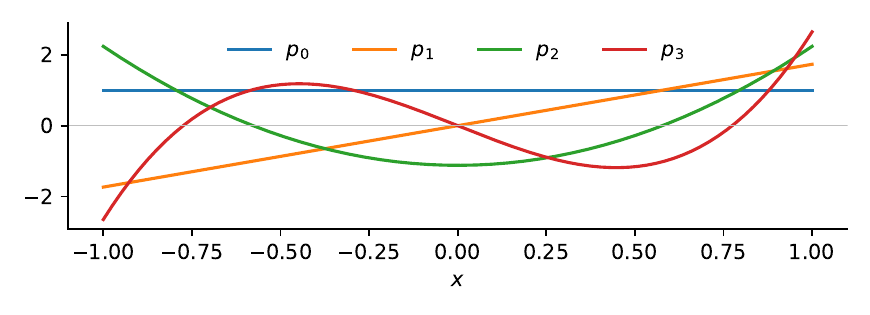}\hfill\includegraphics[width=.48\linewidth]{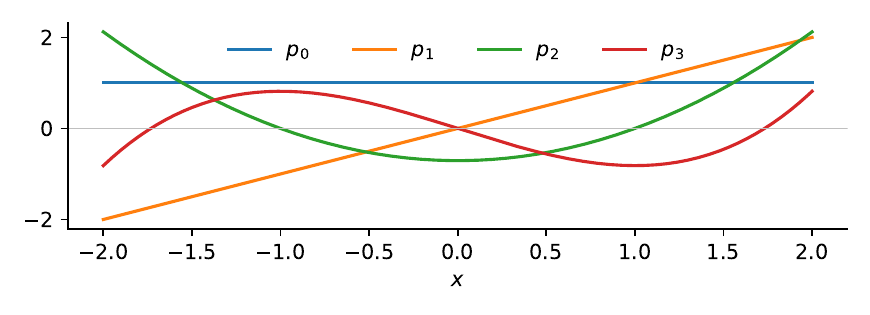}\caption{Normalised Legendre (left) and Hermite (right) polynomials.}\label{fig:classical}\end{figure}

\subsection{The three-term recurrence}
At first sight it looks like Gram--Schmidt requires all the preceding polynomials. In fact, we only need the preceding two. To see why, let's define the multiplication operator $\mathsf Xf:=xf$. It is symmetric since
\begin{equation}
    \ip{f}{\mathsf X g} = \opmel{f}{\mathsf X}{g}=\int\bar f xg\,\dd\mu=\ip{\mathsf Xf}{g}.
\end{equation}
Since $xP_n$ is monic of degree $n+1$, we can expand
\begin{equation}
    xP_n=P_{n+1}+\sum_{k=0}^n c_{nk}P_k,\qquad c_{nk}=\frac{\opmel{P_k}{\mathsf X}{P_n}}{h_k}=\frac{\ip{xP_k}{P_n}}{h_k}.
\end{equation}
For $k\le n-2$, $xP_k$ has degree at most $n-1$, hence the coefficient vanishes. Therefore
\begin{equation}
    xP_n=P_{n+1}+a_nP_n+b_n^2P_{n-1}.
\end{equation}
The diagonal coefficient is $a_n=h_n^{-1}\int xP_n^2\dd\mu$. For the other coefficient, $xP_{n-1}=P_n+Q_{n-1}$ with $\deg Q_{n-1}\le n-1$, so
\begin{equation}
   b_n^2=\frac{\opmel{P_{n-1}}{\mathsf X}{P_n}_\mu}{h_{n-1}}=\frac{\ip{xP_{n-1}}{P_n}}{h_{n-1}}=\frac{h_n}{h_{n-1}}>0.
\end{equation}
Substituting $P_n=\sqrt{h_n}p_n$ and dividing by $\sqrt{h_n}$ gives
\begin{equation}
   xp_n=\sqrt{\frac{h_{n+1}}{h_n}}p_{n+1}+a_np_n+b_n^2\sqrt{\frac{h_{n-1}}{h_n}}p_{n-1}.
\end{equation}
Consequently,
\begin{equation}
   xp_n=b_{n+1}p_{n+1}+a_np_n+b_np_{n-1},\qquad p_{-1}=0,\quad b_0=0.
\end{equation}
Anyone familiar with the \textbf{Lanczos algorithm} will immediately recognise this structure, but we obtained it entirely from symmetry and degree counting. For a symmetric measure, parity implies 
\begin{eqnarray}
    a_n=\int xp_n^2\,\dd\mu=0\,.
\end{eqnarray}
One question that comes to mind at this point is whether we can reverse the construction? Given arbitrary $a_n\in\R$ and $b_n>0$, define $P_{n+1}=(x-a_n)P_n-b_n^2P_{n-1}$ with $P_0=1,P_{-1}=0$. Favard's theorem \cite{chihara} states that this sequence is orthogonal with respect to some positive measure on the real line. Existence does not necessarily imply uniqueness; we return to this in Lecture II.

\subsection{Classical orthogonal polynomials}
\noindent
The construction of orthogonal polynomials developed thus far
is quite general. Given essentially any positive measure
with finite moments of all orders and infinite support, we can
construct an associated sequence of orthogonal polynomials
satisfying a three-term recurrence relation. However, the
classical orthogonal polynomials encountered in mathematical
physics, such as the Legendre, Hermite and Laguerre polynomials,
possess an additional property in that they are also eigenfunctions
of a second-order differential operator. It is natural to ask where this additional structure comes
from. In particular, what properties must the weight function
$w(x)$ possess in order for the associated orthogonal
polynomials to satisfy a second-order differential equation?\\

\noindent
To address this question, let's look for a differential operator
$\mathcal D$ with two important properties:
\begin{enumerate}
    \item It maps polynomials of degree at most $n$ into
    polynomials of degree at most $n$.
    \item It is symmetric with respect to the inner product
    induced by the weight function $w(x)$.
\end{enumerate}
As we will see, these two properties are sufficient to ensure
that the orthogonal polynomials are eigenfunctions of
$\mathcal D$.

\paragraph{Construction of the differential operator:}

Motivated by the familiar \textbf{Sturm--Liouville operators} of quantum mechanics, consider a differential operator of the form
\begin{equation}
    \mathcal D f(x)
    =\frac{1}{w(x)}\frac{\dd}{\dd x}
    \left[\sigma(x)w(x)\frac{\dd f}{\dd x}\right],
\end{equation}
where $\sigma(x)$ is a function to be determined.
Expanding the derivative gives
\begin{align}
    \mathcal D f
    &=\frac{1}{w}\left[
        \sigma wf''+(\sigma w)'f'
    \right]\nonumber\\
    &=\sigma f''+\frac{(\sigma w)'}{w}f'.
\end{align}
Suppose now that $f(x)$ is a polynomial of degree $n$.
Its first derivative has degree $n-1$, while its second
derivative has degree $n-2$. Consequently, if $\sigma(x)$
is a polynomial of degree at most two, the first term
$\sigma f''$ has degree at most $n$. Similarly, the second
term will have degree at most $n$ provided that $(\sigma w)'/w$ is a polynomial of degree at most one.
We are therefore led naturally to impose the condition
\begin{equation}
        \frac{\dd}{\dd x}[\sigma(x)w(x)]
        =\tau(x)w(x),
    \label{eq:pearson}
\end{equation}
where
\begin{equation}
    \deg\sigma\leq 2,
    \qquad
    \deg\tau\leq 1.
\end{equation}
Equation~\eqref{eq:pearson} is known as the
\textbf{Pearson equation}. Under this condition, our
differential operator takes the particularly simple form
\begin{equation}
        \mathcal D
        =\sigma(x)\frac{\dd^2}{\dd x^2}
        +\tau(x)\frac{\dd}{\dd x}.
\end{equation}
Denoting by $\mathcal P_n$ the vector space of polynomials
of degree at most $n$, we have then established that
\begin{equation}
    \mathcal D:\mathcal P_n\longrightarrow\mathcal P_n.
\end{equation}
In other words, the differential operator preserves the
nested sequence of polynomial subspaces
\begin{equation}
    \mathcal P_0\subset\mathcal P_1\subset
    \mathcal P_2\subset\cdots.
\end{equation}
The Pearson equation may also be regarded as a differential
equation for the weight itself. Indeed, expanding
$(\sigma w)'=\tau w$ gives
\begin{equation}
    \sigma w'+\sigma'w=\tau w,
\end{equation}
or, wherever $\sigma(x)\neq 0$,
\begin{equation}
    \frac{w'}{w}=\frac{\tau-\sigma'}{\sigma}\,,
\end{equation}
which integrates to give
\begin{equation}
    w(x)=C\exp\left[
        \int^x\frac{\tau(y)-\sigma'(y)}
        {\sigma(y)}\,\dd y
    \right].
    \label{eq:pearson_weight}
\end{equation}
In other words, rather than choosing the weight function arbitrarily,
we can generate candidate weights by specifying the polynomials $\sigma(x)$ and $\tau(x)$. Positivity, integrability and suitable boundary conditions must,
of course, also be imposed.

\paragraph{Symmetry of the differential operator:} Having established the first of our two desired properties, let's turn to the second. Recall that the inner product associated with the weight $w(x)$ on an interval $(a,b)$ is
\begin{equation}
    \ip{f}{g}_w
    =\int_a^b\overline{f(x)}g(x)w(x)\,\dd x.
\end{equation}
The matrix element of $\mathcal D$ is therefore
\begin{align}
    \opmel{f}{\mathcal D}{g}_w
    &=\int_a^b\overline{f(x)}
    \frac{1}{w(x)}
    \frac{\dd}{\dd x}(\sigma wg')w(x)\,\dd x
    \nonumber\\
    &=\int_a^b\overline{f(x)}(\sigma wg')'\,\dd x.
\end{align}
Integrating by parts once, we find
\begin{equation}
    \opmel{f}{\mathcal D}{g}_w
    =\left[\bar f\sigma wg'\right]_a^b
    -\int_a^b\sigma w\overline{f'}g'\,\dd x.
\end{equation}
Similarly, integrating by parts in the expression for
$\opbraket{\mathcal Df}{g}_w$ gives
\begin{equation}
    \opbraket{\mathcal Df}{g}_w
    =\left[\sigma w\overline{f'}g\right]_a^b
    -\int_a^b\sigma w\overline{f'}g'\,\dd x.
\end{equation}
Subtracting these two expressions yields
\begin{equation}
    \opmel{f}{\mathcal D}{g}_w
    -\opbraket{\mathcal Df}{g}_w
    =
    \left[
        \sigma w
        \left(\bar f g'-\overline{f'}g\right)
    \right]_a^b.
\end{equation}
Provided that the boundary term vanishes for polynomial
arguments, we conclude that
\begin{equation}
        \ip{f}{\mathcal Dg}_w
        =\ip{\mathcal Df}{g}_w.
\end{equation}
The operator $\mathcal D$ is therefore symmetric on
the polynomial space with respect to the weighted inner
product. Notice that the boundary conditions are an essential part
of this construction. The Pearson equation alone does
not guarantee symmetry.

\paragraph{Orthogonal polynomials as eigenfunctions:} We are now in a position to establish the central result of this section. Let $P_n(x)$ be the monic orthogonal
polynomial of degree $n$ associated with the weight $w(x)$. Since $\mathcal D$ preserves the polynomial subspace
$\mathcal P_n$, the polynomial $\mathcal DP_n$ can be
expanded in the orthogonal basis
$\{P_0,P_1,\ldots,P_n\}$ as
\begin{equation}
    \mathcal DP_n(x)=\sum_{k=0}^nc_kP_k(x).
\end{equation}
Taking the inner product with $P_k$, we obtain
\begin{equation}
    c_k=\frac{1}{h_k}
    \opmel{P_k}{\mathcal D}{P_n}_w,
\end{equation}
where $h_k=\ip{P_k}{P_k}_w$. Now use the symmetry of $\mathcal D$ to transfer the
differential operator from $P_n$ to $P_k$ so that
\begin{equation}
    c_k=\frac{1}{h_k}
    \ip{\mathcal DP_k}{P_n}_w.
\end{equation}
Suppose in addition that $k<n$. Since $\mathcal D$ preserves
polynomial degree in the sense established above,
$\mathcal DP_k$ is a polynomial of degree at most $k$.
It is therefore a linear combination of
$P_0,P_1,\ldots,P_k$, all of which are orthogonal
to $P_n$. Consequently,
\begin{equation}
    \ip{\mathcal DP_k}{P_n}_w=0,
    \qquad k<n.
\end{equation}
All the coefficients in the expansion of $\mathcal DP_n$
therefore vanish except, possibly, the coefficient of $P_n$
itself. Writing this remaining coefficient as
$c_n=-\lambda_n$, we have
\begin{equation}
        \mathcal DP_n=-\lambda_nP_n\,,
\end{equation}
thereby establishing that the orthogonal polynomials
are eigenfunctions of the differential operator $\mathcal D$.
In explicit form, they satisfy the second-order differential
equation
\begin{equation}
        \sigma(x)P_n''(x)+\tau(x)P_n'(x)
        +\lambda_nP_n(x)=0.
    \label{eq:classical_OP_differential}
\end{equation}
There is a useful linear algebra interpretation of this
result. Degree preservation implies that the matrix
representation of $\mathcal D$ in the orthonormal
polynomial basis is upper triangular. Symmetry implies
that the same matrix is Hermitian. But a Hermitian
triangular matrix must be diagonal. The orthogonal
polynomials therefore diagonalise $\mathcal D$!

\paragraph{Determination of the eigenvalues:} Remarkably, the eigenvalues $\lambda_n$ can be determined
without explicitly constructing the orthogonal polynomials.
To see this, write
\begin{align}
    \sigma(x)&=s_2x^2+s_1x+s_0,\\
    \tau(x)&=t_1x+t_0.
\end{align}
Since $P_n(x)$ is monic, we have
\begin{align}
    P_n(x)&=x^n+\cdots,\\
    P_n'(x)&=nx^{n-1}+\cdots,\\
    P_n''(x)&=n(n-1)x^{n-2}+\cdots.
\end{align}
It follows that
\begin{align}
    \sigma(x)P_n''(x)
    &=s_2n(n-1)x^n+\cdots,\\
    \tau(x)P_n'(x)
    &=t_1nx^n+\cdots.
\end{align}
Substituting into
\eqref{eq:classical_OP_differential} and comparing
the coefficients of $x^n$ gives
\begin{equation}
    s_2n(n-1)+t_1n+\lambda_n=0.
\end{equation}
Hence,
\begin{equation}
        \lambda_n=-n[(n-1)s_2+t_1].
\end{equation}
Equivalently, since $\sigma''=2s_2$ and $\tau'=t_1$,
we can express this result as
\begin{equation}
        \lambda_n=-n\tau'
        -\frac{n(n-1)}{2}\sigma''.
\end{equation}
The eigenvalues are determined entirely by the coefficients appearing in the Pearson equation!

\begin{workedexample}{Rodrigues' formula}
    For the classical Pearson weights,
\begin{equation}
   P_n(x)=\frac{C_n}{w(x)}\frac{\dd^n}{\dd x^n}[\sigma(x)^nw(x)],
\end{equation}
where $C_n$ fixes the normalisation. The Pearson relation ensures that the expression without $C_n$ is a degree-$n$ polynomial for the classical families. Integrating by parts $n$ times,
\begin{equation}
   \int x^k\frac{\dd^n}{\dd x^n}(\sigma^nw)\dd x=(-1)^n\int\frac{\dd^nx^k}{\dd x^n}\sigma^nw\dd x=0\quad(k<n),
\end{equation}
under the appropriate boundary conditions. For Hermite,
\begin{equation}
   \mathrm{H}_n=(-1)^ne^{x^2/2}\frac{\dd^n}{\dd x^n}e^{-x^2/2}.
\end{equation}
In particular $(e^{-x^2/2})'=-xe^{-x^2/2}$ and $(e^{-x^2/2})''=(x^2-1)e^{-x^2/2}$, recovering $\mathrm{H}_2=x^2-1$.
\begin{center}
   \small
   \begin{tabular}{llll}\toprule Family&Weight&$\sigma$&$\tau$\\\midrule Legendre&$1$&$1-x^2$&$-2x$\\ Jacobi&$(1-x)^\alpha(1+x)^\beta$&$1-x^2$&$\beta-\alpha-(\alpha+\beta+2)x$\\ Hermite&$e^{-x^2/2}$&$1$&$-x$\\ Laguerre&$x^\alpha e^{-x}$&$x$&$\alpha+1-x$\\\bottomrule
   \end{tabular}
\end{center}
Jacobi and Laguerre parameters exceed $-1$. These families diagonalise a second-order differential operator and tridiagonalise multiplication. A generic weight such as $e^{-x^4}$ is not classical in this sense. For further details on the classical families, see \cite{szego,dlmf}. The three-term recurrence is universal; the differential equation is special.
\end{workedexample}

\subsection{Zeros and interlacing}
\label{sec:zeros_interlacing}

Up to this point, we have been concerned primarily with the algebraic properties of orthogonal polynomials; their construction,
recurrence relations and, in the case of the classical
families, their differential equations. Let's now turn
our attention to their analytic properties, beginning with
the distribution of their zeros.\\

\noindent
Recall, from your early encounters with calculus, that a polynomial of degree $n$ has precisely $n$
complex zeros, counting multiplicities. In general, there
is very little that we can say about the location of these
zeros. Even restricting the coefficients of the polynomial
to be real does not guarantee that its zeros are real, as
an elementary example like $P(x)=x^2+1$ demonstrates. Orthogonal polynomials, however, are considerably more
constrained. As we will now show, the positivity of
the underlying measure, together with orthogonality, imposes
remarkably strong restrictions on the location and multiplicity of their zeros.

\subsubsection{Reality and simplicity of the zeros}

Let $\mu$ be a positive measure with infinite support and
finite moments of all orders, and denote by $I$ the convex
hull of its support. In particular, if the support of the
measure consists of several disjoint intervals, $I$ is the
smallest interval containing all of them. Then,

\medskip
\noindent
\textbf{Theorem:}
\textit{The monic orthogonal polynomial $P_n(x)$ has precisely $n$
distinct real zeros, all of which lie in the interior of $I$}. 

\medskip
\noindent
Before presenting the proof, recall that the defining
property of $P_n$ is that it is orthogonal to every
polynomial of degree strictly less than $n$. In other words,
\begin{equation}
    \ip{Q}{P_n}_\mu
    =\int_{\mathbb R}\overline{Q(x)}P_n(x)\,\dd\mu(x)
    =0,
    \qquad \deg Q<n.
    \label{eq:orthogonality_lower_degree}
\end{equation}
Since the measure is positive, this integral can vanish
for a real polynomial $Q$ only if the positive and negative
contributions to the integrand cancel, or if the integrand
vanishes almost everywhere. This observation suggests
that the oscillatory behaviour of $P_n(x)$ is intimately
related to its orthogonality.\\

\noindent
The strategy of the proof is to construct a polynomial
$Q$ that removes all the sign changes of $P_n$ on the
support of the measure. If this can be accomplished with
a polynomial of degree less than $n$, we will arrive at
a contradiction. Toward that end, 
suppose that $P_n$ has $m$ distinct zeros
\begin{equation}
    x_1,x_2,\ldots,x_m
\end{equation}
in the interior of $I$ at which it changes sign. These
are precisely the real zeros in the interior of $I$ having
odd multiplicity. Notice that a zero of even multiplicity
does not produce a sign change.
Next, construct the auxiliary polynomial
\begin{equation}
    Q_m(x)=\prod_{j=1}^{m}(x-x_j).
\end{equation}
By construction, $Q_m$ changes sign at precisely the same
points at which $P_n$ changes sign in the interior of $I$.
Consequently, their product
\begin{equation}
    F(x)=P_n(x)Q_m(x)
\end{equation}
does not change sign in the interior of $I$. To understand this, consider what happens as we pass
through one of the zeros $x_j$. Both $P_n$ and $Q_m$
change sign, so the two sign changes cancel in their
product. Zeros of even multiplicity, on the other hand, do not change the sign of either the original polynomial or the product.\\

\noindent
In other words, up to an overall sign, we have
\begin{equation}
    P_n(x)Q_m(x)\geq 0,
    \qquad x\in I.
\end{equation}
Moreover, since the measure has infinite support and a
nonzero polynomial can have only finitely many zeros,
the product cannot vanish almost everywhere with respect
to $\mu$. It follows that
\begin{equation}
    \int_{\mathbb R}P_n(x)Q_m(x)\,\dd\mu(x)
    \neq 0.
    \label{eq:zeros_nonvanishing_integral}
\end{equation}
Now suppose that $m<n$. Since $Q_m$ is a polynomial of
degree $m$, the orthogonality condition
\eqref{eq:orthogonality_lower_degree} would require
\begin{equation}
    \int_{\mathbb R}P_n(x)Q_m(x)\,\dd\mu(x)=0.
\end{equation}
This contradicts \eqref{eq:zeros_nonvanishing_integral} and we must therefore have
\begin{equation}
    m\geq n.
\end{equation}
However, $P_n$ is a polynomial of degree $n$, so it
cannot have more than $n$ distinct zeros. Consequently, $m=n$.
Since all $n$ zeros have now been accounted for as
distinct real sign-changing zeros in the interior of
$I$, there can be no additional complex zeros, repeated
zeros or zeros outside this interval. This completes
the proof.\\

\noindent
There is an important qualification to this result.
The zeros are constrained to lie within the convex hull
of the support of the measure, but need not lie within
the support itself. In particular, if the support consists
of several disconnected intervals, some zeros may lie
within the gaps separating these intervals. This distinction will become particularly important
when considering orthogonal polynomials associated with
spectral measures having disconnected support.

\subsubsection{Interlacing of zeros}

Having established that all the zeros of an orthogonal
polynomial are real and simple, we may order them as
\begin{equation}
    x_1^{(n)}<x_2^{(n)}<\cdots<x_n^{(n)},
\end{equation}
where the superscript indicates the degree of the
polynomial. You might imagine then that, as we increase the polynomial
degree, the locations of the zeros could rearrange
themselves in a rather arbitrary fashion. Remarkably,
this is not the case. The zeros of consecutive orthogonal
polynomials obey a precise ordering property known as \textbf{interlacing}.

\medskip
\noindent
\textbf{Theorem.}
\textit{Between every pair of consecutive zeros of $P_{n+1}$
there lies precisely one zero of $P_n$. Equivalently,}
\begin{equation}
        x_j^{(n+1)}<x_j^{(n)}<x_{j+1}^{(n+1)},
        \qquad j=1,\ldots,n.
    \label{eq:interlacing}
\end{equation}

\medskip
\noindent
In contrast to our previous proof, which relied directly
on orthogonality, the proof of interlacing makes essential
use of the three-term recurrence relation. Recall that
the monic orthogonal polynomials satisfy
\begin{equation}
    P_{n+1}(x)
    =(x-a_n)P_n(x)-b_n^2P_{n-1}(x),
    \qquad b_n^2>0.
    \label{eq:interlacing_recurrence}
\end{equation}
We first need to establish a useful preliminary observation that
two consecutive orthogonal polynomials cannot have a
common zero. To see why, suppose, to the contrary, that for some $x_*$,
\begin{equation}
    P_n(x_*)=P_{n+1}(x_*)=0.
\end{equation}
Evaluating \eqref{eq:interlacing_recurrence} at $x_*$,
we obtain
\begin{equation}
    b_n^2P_{n-1}(x_*)=0.
\end{equation}
Since $b_n^2>0$, it follows that $P_{n-1}(x_*)=0$.
Repeating this argument recursively would eventually
imply
\begin{equation}
    P_0(x_*)=0.
\end{equation}
But $P_0(x)=1$, so this is impossible.\\

\noindent
We can now proceed by induction. Suppose that the zeros of
$P_{n-1}$ interlace those of $P_n$. We want to show that
the zeros of $P_n$ similarly interlace those of
$P_{n+1}$. Evaluate the recurrence relation at the $j$th zero
of $P_n$. Since $P_n\left(x_j^{(n)}\right)=0$, we find
\begin{equation}
        P_{n+1}\left(x_j^{(n)}\right)
        =-b_n^2P_{n-1}\left(x_j^{(n)}\right).
    \label{eq:interlacing_sign_relation}
\end{equation}
This equation is the key to the proof. It tells us
that, at the zeros of $P_n$, the sign of $P_{n+1}$
is opposite to that of $P_{n-1}$.

\paragraph{Zeros in the interior intervals.} By the induction hypothesis, $P_{n-1}$ has precisely
one simple zero between any two consecutive zeros of
$P_n$. Consequently, it changes sign between
$x_j^{(n)}$ and $x_{j+1}^{(n)}$, so that
\begin{equation}
    P_{n-1}(x_j^{(n)})
    P_{n-1}(x_{j+1}^{(n)})<0.
\end{equation}
Using \eqref{eq:interlacing_sign_relation}, we therefore have
\begin{align}
    &P_{n+1}(x_j^{(n)})
    P_{n+1}(x_{j+1}^{(n)})
    \nonumber\\
    &\qquad =
    b_n^4P_{n-1}(x_j^{(n)})
    P_{n-1}(x_{j+1}^{(n)})<0.
\end{align}
Since $P_{n+1}(x)$ is a continuous function, the
intermediate value theorem guarantees that it must
vanish somewhere in each of the intervals
\begin{equation}
    (x_1^{(n)},x_2^{(n)}),\quad
    (x_2^{(n)},x_3^{(n)}),\quad\ldots,\quad
    (x_{n-1}^{(n)},x_n^{(n)}).
\end{equation}
This accounts for at least $n-1$ distinct zeros of
$P_{n+1}$. However, $P_{n+1}$ is a polynomial of degree $n+1$,
so we still have two zeros to locate.

\paragraph{The rightmost zero.}
By the induction hypothesis, the largest zero of
$P_n$ lies to the right of every zero of $P_{n-1}$.
Since $P_{n-1}$ is monic, its value at this point
must be positive:
\begin{equation}
    P_{n-1}(x_n^{(n)})>0.
\end{equation}
Equation~\eqref{eq:interlacing_sign_relation} then gives
\begin{equation}
    P_{n+1}(x_n^{(n)})<0.
\end{equation}
On the other hand, because $P_{n+1}$ is monic,
\begin{equation}
    \lim_{x\to+\infty}P_{n+1}(x)=+\infty.
\end{equation}
The intermediate value theorem therefore guarantees
the existence of another zero in the interval
\begin{equation}
    (x_n^{(n)},+\infty).
\end{equation}

\paragraph{The leftmost zero.}
A similar argument applies at the smallest zero of
$P_n$. By the induction hypothesis, $x_1^{(n)}$ lies
to the left of all the zeros of $P_{n-1}$. Since
$P_{n-1}$ is monic and has degree $n-1$, we have
\begin{equation}
    \operatorname{sgn}
    P_{n-1}\left(x_1^{(n)}\right)=(-1)^{n-1}.
\end{equation}
It follows from \eqref{eq:interlacing_sign_relation}
that
\begin{equation}
    \operatorname{sgn}
    P_{n+1}(x_1^{(n)})=(-1)^n.
\end{equation}
For sufficiently large negative $x$, however, the
sign of the monic polynomial $P_{n+1}$ is
$(-1)^{n+1}$. These two signs are opposite, so there
must be another zero in
\begin{equation}
    (-\infty,x_1^{(n)}).
\end{equation}

\paragraph{Completing the induction.}
We have now identified at least one zero of
$P_{n+1}$ in each of the $n+1$ disjoint intervals
\begin{align}
    &(-\infty,x_1^{(n)}),\nonumber\\
    &(x_1^{(n)},x_2^{(n)}),\nonumber\\
    &\hspace{1.5cm}\vdots\nonumber\\
    &(x_{n-1}^{(n)},x_n^{(n)}),\nonumber\\
    &(x_n^{(n)},+\infty).
\end{align}
Since $P_{n+1}$ has degree $n+1$, each of these
intervals must contain precisely one zero. The induction begins with $P_0=1$ and
$P_1(x)=x-a_0$, for which the interlacing condition
is vacuous. Applying the argument successively
establishes \eqref{eq:interlacing} for every $n$. It is worth emphasising that we have proved this
result without knowing the explicit form of any
of the orthogonal polynomials. Interlacing follows
directly from the three-term recurrence relation
and the positivity of its off-diagonal coefficients.
It is therefore a universal structural property of
orthogonal polynomials on the real line.

\begin{workedexample}{Interlacing of the Legendre zeros}

Consider the first few monic orthogonal polynomials
associated with the uniform measure on $[-1,1]$:
\begin{align}
    P_1(x)&=x,\\
    P_2(x)&=x^2-\frac13,\\
    P_3(x)&=x^3-\frac35x.
\end{align}
Their zeros are respectively
\begin{align}
    P_1:\quad &x_1^{(1)}=0,\\
    P_2:\quad &x_{1,2}^{(2)}=\pm\frac1{\sqrt3},\\
    P_3:\quad &x_{1,3}^{(3)}=\pm\sqrt{\frac35},
    \qquad x_2^{(3)}=0.
\end{align}

The zero of $P_1$ lies between the two zeros of $P_2$:
\begin{equation}
    -\frac1{\sqrt3}<0<\frac1{\sqrt3}.
\end{equation}
Similarly, the zeros of $P_2$ interlace those of $P_3$:
\begin{equation}
    -\sqrt{\frac35}
    <-\frac1{\sqrt3}
    <0
    <\frac1{\sqrt3}
    <\sqrt{\frac35}.
\end{equation}

Notice that, as the polynomial degree increases,
the zeros do not simply accumulate at arbitrary points.
Each additional polynomial introduces a new set of
zeros constrained by the locations of those of the
preceding polynomial.

\end{workedexample}
\noindent
In the next lecture, we will encounter a rather different
interpretation of these results. We will show that the
zeros of $P_n$ are the eigenvalues of an $n\times n$
Hermitian tridiagonal matrix. Interlacing will then emerge
as a consequence of the spectral properties of successive
principal submatrices of an infinite Jacobi matrix.

\subsection{The Christoffel--Darboux identity}
\label{sec:christoffel_darboux}

We have thus far studied properties of individual
orthogonal polynomials and the relationships between
successive members of an orthogonal polynomial sequence. We now turn to an object that encodes information about an entire finite-dimensional polynomial subspace which will lead us to one of the most remarkable identities
in orthogonal polynomial theory, the Christoffel--Darboux
identity.

\subsubsection{Projection operators and reproducing kernels}

Recall from elementary quantum mechanics that, given
a set of orthonormal vectors
\begin{equation}
    \opket{0},\opket{1},\ldots,\opket{N-1},
\end{equation}
we can construct the orthogonal projection operator
onto the subspace spanned by these vectors,
\begin{equation}
    \Pi_N=\sum_{k=0}^{N-1}\opket{k}\opbra{k}.
\end{equation}
For an arbitrary state $\opket{\psi}$, the action of
the projection operator is
\begin{equation}
    \Pi_N\opket{\psi}
    =\sum_{k=0}^{N-1}\opket{k}\ip{k}{\psi}.
\end{equation}
If $\opket{\psi}$ already belongs to the subspace
onto which $\Pi_N$ projects, then
\begin{equation}
    \Pi_N\opket{\psi}=\opket{\psi}.
\end{equation}
We can construct an entirely analogous projection
operator in the Hilbert space $L^2(\mu)$ associated
with a positive measure $\mu$.
Recall that the orthonormal polynomials
\begin{equation}
    p_0(x),p_1(x),\ldots,p_{N-1}(x)
\end{equation}
form an orthonormal basis for the $N$-dimensional
space $\mathcal P_{N-1}$ of polynomials of degree at
most $N-1$. The orthogonal projection onto this
subspace is therefore
\begin{equation}
        \Pi_N=\sum_{k=0}^{N-1}
        \opket{p_k}\opbra{p_k}.
    \label{eq:polynomial_projector}
\end{equation}
Let $f\in L^2(\mu)$ be an arbitrary function.
The action of this projection operator is
\begin{equation}
    \Pi_N\opket{f}
    =\sum_{k=0}^{N-1}
    \opket{p_k}\ip{p_k}{f}_\mu.
\end{equation}
In the function representation, this becomes
\begin{align}
    (\Pi_Nf)(x)
    &=\sum_{k=0}^{N-1}
    p_k(x)\int_{\mathbb R}
    p_k(y)f(y)\,\dd\mu(y)
    \nonumber\\
    &=\int_{\mathbb R}
    \left[\sum_{k=0}^{N-1}p_k(x)p_k(y)\right]
    f(y)\,\dd\mu(y)\,,
\end{align}
using the fact that the orthonormal
polynomials may be chosen to have real coefficients. This in turn motivates the definition
\begin{equation}
        K_N(x,y)=\sum_{k=0}^{N-1}p_k(x)p_k(y).
    \label{eq:CD_kernel}
\end{equation}
We can therefore express the projection operator
as an integral operator,
\begin{equation}
        (\Pi_Nf)(x)
        =\int_{\mathbb R}K_N(x,y)f(y)\,\dd\mu(y).
\end{equation}
The function $K_N(x,y)$ is the integral kernel of
the orthogonal projection onto $\mathcal P_{N-1}$.
It is known as the \textbf{Christoffel--Darboux kernel},
or the \emph{reproducing kernel} of the polynomial
subspace.\\

\noindent
Why is it called a reproducing kernel? Suppose that
$f$ is itself a polynomial of degree less than $N$.
It then belongs to $\mathcal P_{N-1}$, so that
$\Pi_Nf=f$. Consequently,
\begin{equation}
        f(x)=\int_{\mathbb R}K_N(x,y)f(y)\,\dd\mu(y),
        \qquad f\in\mathcal P_{N-1}.
    \label{eq:reproducing_property}
\end{equation}
In other words, the kernel reproduces the value of
any polynomial in this finite-dimensional subspace. For a general function $f\in L^2(\mu)$, the right-hand side instead gives the polynomial of degree less than
$N$ that provides the best approximation to $f$ in the
weighted $L^2$ norm.\\

\noindent
To see this, let $Q\in\mathcal P_{N-1}$ be an arbitrary
polynomial. We can write
\begin{equation}
    f-Q=(f-\Pi_Nf)+(\Pi_Nf-Q).
\end{equation}
The first term belongs to the orthogonal complement
of $\mathcal P_{N-1}$, while the second belongs to
$\mathcal P_{N-1}$. By the Pythagorean theorem,
\begin{equation}
    \|f-Q\|_\mu^2
    =\|f-\Pi_Nf\|_\mu^2
    +\|\Pi_Nf-Q\|_\mu^2.
\end{equation}
The second term is nonnegative and vanishes precisely
when $Q=\Pi_Nf$. Hence,
\begin{equation}
    \Pi_Nf
    =\operatorname*{arg\,min}_{Q\in\mathcal P_{N-1}}
    \|f-Q\|_\mu^2.
\end{equation}
The reproducing kernel therefore provides a direct
connection between orthogonal polynomial theory and
the theory of optimal approximation.

\subsubsection{Properties of the reproducing kernel}

Several properties of the kernel follow immediately from its definition and the properties of an orthogonal projection operator.

\paragraph{Symmetry.}
Since the polynomials are real, we have
\begin{equation}
    K_N(x,y)=K_N(y,x).
\end{equation}
This is the function-space manifestation of the
Hermiticity condition $\Pi_N^\dagger=\Pi_N$.

\paragraph{Idempotence.}
An orthogonal projection operator satisfies
$\Pi_N^2=\Pi_N$. In terms of its integral kernel,
this translates into
\begin{equation}
        \int_{\mathbb R}K_N(x,z)K_N(z,y)\,\dd\mu(z)
        =K_N(x,y).
    \label{eq:kernel_idempotence}
\end{equation}
We can verify this explicitly by substituting the
definition of the kernel,
\begin{align}
    &\int_{\mathbb R}K_N(x,z)K_N(z,y)\,\dd\mu(z)
    \nonumber\\
    &\quad =
    \sum_{j,k=0}^{N-1}
    p_j(x)p_k(y)
    \int_{\mathbb R}p_j(z)p_k(z)\,\dd\mu(z)
    \nonumber\\
    &\quad =
    \sum_{j,k=0}^{N-1}
    p_j(x)p_k(y)\delta_{jk}
    \nonumber\\
    &\quad =
    \sum_{k=0}^{N-1}p_k(x)p_k(y)
    =K_N(x,y).
\end{align}

\paragraph{Positivity on the diagonal.}
Setting $y=x$ in the definition gives
\begin{equation}
        K_N(x,x)=\sum_{k=0}^{N-1}p_k(x)^2>0.
    \label{eq:kernel_diagonal_positivity}
\end{equation}
The strict inequality follows because $p_0$ is a
nonzero constant. More generally, $K_N$ is a positive semidefinite
kernel since for any finite collection of points
$x_1,\ldots,x_M$ and complex coefficients
$c_1,\ldots,c_M$,
\begin{align}
    \sum_{i,j=1}^{M}\bar c_i K_N(x_i,x_j)c_j
    &=
    \sum_{k=0}^{N-1}
    \left|\sum_{j=1}^{M}c_jp_k(x_j)\right|^2
    \nonumber\\
    &\geq 0.
\end{align}

\paragraph{Trace.}
Finally, integrating the diagonal of the kernel gives
\begin{align}
    \int_{\mathbb R}K_N(x,x)\,\dd\mu(x)
    &=\sum_{k=0}^{N-1}
    \int_{\mathbb R}p_k(x)^2\,\dd\mu(x)
    \nonumber\\
    &=N.
\end{align}
Thus,
\begin{equation}
        \operatorname{Tr}\Pi_N
        =\int_{\mathbb R}K_N(x,x)\,\dd\mu(x)=N,
\end{equation}
as expected for a projection operator onto an
$N$-dimensional subspace.

\subsubsection{Derivation of the Christoffel--Darboux identity}

At first sight, the definition \eqref{eq:CD_kernel}
suggests that evaluating the reproducing kernel requires
explicit knowledge of all the orthogonal polynomials
$p_0,p_1,\ldots,p_{N-1}$. For large $N$, this could
represent a considerable computational undertaking.
Remarkably, it turns out that the entire sum can be
expressed in terms of just two consecutive orthogonal
polynomials. The origin of this simplification is,
once again, the three-term recurrence relation.\\

\noindent
Recall that
\begin{equation}
    xp_k(x)
    =b_{k+1}p_{k+1}(x)+a_kp_k(x)
    +b_kp_{k-1}(x).
    \label{eq:CD_recurrence_x}
\end{equation}
The same recurrence holds if we replace $x$ by another
variable $y$:
\begin{equation}
    yp_k(y)
    =b_{k+1}p_{k+1}(y)+a_kp_k(y)
    +b_kp_{k-1}(y).
    \label{eq:CD_recurrence_y}
\end{equation}
Now multiply \eqref{eq:CD_recurrence_x} by $p_k(y)$
and \eqref{eq:CD_recurrence_y} by $p_k(x)$:
\begin{align}
    xp_k(x)p_k(y)
    &=b_{k+1}p_{k+1}(x)p_k(y)
    \nonumber\\
    &\quad+a_kp_k(x)p_k(y)
    +b_kp_{k-1}(x)p_k(y),
    \\
    yp_k(x)p_k(y)
    &=b_{k+1}p_k(x)p_{k+1}(y)
    \nonumber\\
    &\quad+a_kp_k(x)p_k(y)
    +b_kp_k(x)p_{k-1}(y).
\end{align}
Subtracting the second equation from the first, the
diagonal terms proportional to $a_k$ cancel, leaving
\begin{align}
    &(x-y)p_k(x)p_k(y)
    \nonumber\\
    &\quad =
    b_{k+1}\left[
        p_{k+1}(x)p_k(y)-p_k(x)p_{k+1}(y)
    \right]
    \nonumber\\
    &\qquad -
    b_k\left[
        p_k(x)p_{k-1}(y)-p_{k-1}(x)p_k(y)
    \right].
    \label{eq:CD_difference}
\end{align}
The crucial observation here is that the two terms on the
right-hand side have precisely the same mathematical
structure, differing only in their polynomial indices.
To make this structure explicit, define
\begin{equation}
    A_k(x,y)=b_k\left[
        p_k(x)p_{k-1}(y)-p_{k-1}(x)p_k(y)
    \right].
\end{equation}
Equation~\eqref{eq:CD_difference} then takes the form
\begin{equation}
    (x-y)p_k(x)p_k(y)=A_{k+1}(x,y)-A_k(x,y).
\end{equation}
We recognise the right-hand side as a discrete
derivative with respect to the polynomial index $k$.
Summing over $k=0,1,\ldots,N-1$, we therefore obtain
\begin{align}
    (x-y)\sum_{k=0}^{N-1}p_k(x)p_k(y)
    &=
    \sum_{k=0}^{N-1}
    \left[A_{k+1}(x,y)-A_k(x,y)\right]
    \nonumber\\
    &=(A_1-A_0)+(A_2-A_1)
    \nonumber\\
    &\quad+\cdots+(A_N-A_{N-1})
    \nonumber\\
    &=A_N-A_0.
\end{align}
Every intermediate term cancels, leaving only the
boundary contributions. Since $b_0=0$, we have
$A_0=0$, and hence
\begin{equation}
    (x-y)K_N(x,y)
    =b_N\left[
        p_N(x)p_{N-1}(y)
        -p_{N-1}(x)p_N(y)
    \right].
\end{equation}
Dividing by $x-y$, gives the celebrated
\textbf{Christoffel--Darboux identity},
\begin{equation}
\boxed{
        K_N(x,y)
        =b_N\frac{
            p_N(x)p_{N-1}(y)
            -p_{N-1}(x)p_N(y)
        }{x-y}.}
    \label{eq:CD_identity}
\end{equation}
This is a remarkable result. The left-hand side contains
information about an entire $N$-dimensional polynomial
subspace, whereas the right-hand side depends only on
the two consecutive polynomials $p_{N-1}$ and $p_N$,
together with the recurrence coefficient $b_N$.
In particular, notice that $p_N$ itself does not belong
to the subspace onto which the kernel projects. It enters
through the recurrence relation at the boundary of that
subspace.

\subsubsection{An operator-theoretic interpretation.}

There is actually an illuminating way to understand why only
boundary terms survive in the Christoffel--Darboux
identity. Recall that the multiplication operator
$\mathsf X$ acts on the orthonormal polynomial basis
according to
\begin{equation}
    \mathsf X\opket{p_k}
    =b_{k+1}\opket{p_{k+1}}
    +a_k\opket{p_k}
    +b_k\opket{p_{k-1}}.
\end{equation}
Consider its commutator with the projection operator
\begin{equation}
    \Pi_N=\sum_{k=0}^{N-1}
    \opket{p_k}\opbra{p_k}.
\end{equation}
For $k<N-1$, multiplication by $x$ maps $p_k$ back
into the subspace $\mathcal P_{N-1}$. Consequently,
projecting before or after multiplication gives the
same result. The only exception within this subspace is the
highest-degree polynomial $p_{N-1}$, because
\begin{equation}
    \mathsf X\opket{p_{N-1}}
    =b_N\opket{p_N}
    +a_{N-1}\opket{p_{N-1}}
    +b_{N-1}\opket{p_{N-2}}.
\end{equation}
The first term lies outside the projected subspace. A short calculation therefore gives
\begin{equation}
        [\mathsf X,\Pi_N]
        =b_N\left(
            \opket{p_N}\opbra{p_{N-1}}
            -\opket{p_{N-1}}\opbra{p_N}
        \right).
    \label{eq:CD_commutator}
\end{equation}
In other words, the commutator is a rank-two operator,
supported entirely on the boundary between the
polynomial subspace and its orthogonal complement. In the function representation, the integral kernel
of $\mathsf X\Pi_N$ is $xK_N(x,y)$, while that of
$\Pi_N\mathsf X$ is $yK_N(x,y)$. Thus, the integral
kernel of their commutator is simply
\begin{equation}
    (x-y)K_N(x,y).
\end{equation}
On the other hand, the integral kernel of the
right-hand side of \eqref{eq:CD_commutator} is
\begin{equation}
    b_N\left[
        p_N(x)p_{N-1}(y)-p_{N-1}(x)p_N(y)
    \right].
\end{equation}
Equating these two expressions reproduces the
Christoffel--Darboux identity.
From this perspective, the identity is a direct
consequence of the tridiagonal structure of the
multiplication operator. Multiplication by $x$
can connect the projected polynomial subspace to
its orthogonal complement only through a single
off-diagonal matrix element, namely $b_N$.

\begin{workedexample}{The Legendre reproducing kernel}

Consider the normalised uniform measure
\begin{equation}
    \dd\mu(x)=\frac12\dd x,
    \qquad x\in[-1,1].
\end{equation}
Recall that the first few orthonormal polynomials are
\begin{align}
    p_0(x)&=1,\\
    p_1(x)&=\sqrt3\,x,\\
    p_2(x)&=\frac{\sqrt5}{2}(3x^2-1).
\end{align}

The projection kernel onto the two-dimensional
space $\mathcal P_1$ is therefore
\begin{align}
    K_2(x,y)
    &=p_0(x)p_0(y)+p_1(x)p_1(y)
    \nonumber\\
    &=1+3xy.
\end{align}

Let us verify its reproducing property explicitly.
Consider an arbitrary polynomial of degree at most one,
\begin{equation}
    f(y)=A+By.
\end{equation}
Then
\begin{align}
    \int_{-1}^{1}K_2(x,y)f(y)\frac{\dd y}{2}
    &=
    \frac12\int_{-1}^{1}
    (1+3xy)(A+By)\,\dd y
    \nonumber\\
    &=
    \frac12\int_{-1}^{1}
    \left[A+(B+3Ax)y+3Bxy^2\right]\dd y
    \nonumber\\
    &=A+Bx
    \nonumber\\
    &=f(x).
\end{align}
The kernel indeed reproduces every polynomial in
$\mathcal P_1$.

We can also recover $K_2$ from the
Christoffel--Darboux identity. For the Legendre
measure, the second recurrence coefficient is
\begin{equation}
    b_2=\frac{2}{\sqrt{15}}.
\end{equation}
Consequently,
\begin{align}
    K_2(x,y)
    &=
    b_2\frac{
        p_2(x)p_1(y)-p_1(x)p_2(y)
    }{x-y}
    \nonumber\\
    &=
    \frac{(3x^2-1)y-x(3y^2-1)}{x-y}
    \nonumber\\
    &=
    \frac{(x-y)(1+3xy)}{x-y}
    \nonumber\\
    &=1+3xy,
\end{align}
in agreement with the direct construction.

Finally, the diagonal kernel is
\begin{equation}
    K_2(x,x)=1+3x^2.
\end{equation}
Its integral gives
\begin{equation}
    \int_{-1}^{1}K_2(x,x)\frac{\dd x}{2}=2,
\end{equation}
as expected for a projection onto a two-dimensional
subspace.

\end{workedexample}
\subsubsection{The Christoffel function}
\label{sec:christoffel_function}

The reproducing kernel introduced above gives rise to another important object in orthogonal polynomial theory, known as the \textbf{Christoffel function}. To motivate its introduction, let's pose the following
variational problem. Fix a point $x\in\mathbb R$ and
consider all polynomials $Q(y)$ of degree less than
$N$ satisfying the constraint $Q(x)=1$. Among all such polynomials, we would like to find the one with the smallest possible weighted $L^2$ norm,
\begin{equation}
    \|Q\|_\mu^2
    =\int_{\mathbb R}|Q(y)|^2\,\dd\mu(y).
\end{equation}
Intuitively, we are asking how efficiently a polynomial
of restricted degree can attain a prescribed value at
a specified point while remaining small, in the
weighted mean-square sense, over the support of the
measure. At first sight, this appears to require a separate
constrained minimisation calculation for every choice
of $x$ and $N$. However, the problem can be solved
exactly using the reproducing kernel.

\paragraph{Variational characterisation.}

Since $Q$ has degree less than $N$, the reproducing
property gives
\begin{equation}
    Q(x)=\int_{\mathbb R}K_N(x,y)Q(y)\,\dd\mu(y).
\end{equation}
Applying the Cauchy--Schwarz inequality, we obtain
\begin{align}
    |Q(x)|^2
    &\leq
    \left[
        \int_{\mathbb R}|K_N(x,y)|^2\,\dd\mu(y)
    \right]
    \left[
        \int_{\mathbb R}|Q(y)|^2\,\dd\mu(y)
    \right].
    \label{eq:Christoffel_CS}
\end{align}
The first integral on the right-hand side can be
evaluated exactly. Using the symmetry and idempotence
of the reproducing kernel, we find
\begin{align}
    \int_{\mathbb R}|K_N(x,y)|^2\,\dd\mu(y)
    &=
    \int_{\mathbb R}K_N(x,y)K_N(y,x)\,\dd\mu(y)
    \nonumber\\
    &=K_N(x,x).
\end{align}
Consequently, \eqref{eq:Christoffel_CS} becomes
\begin{equation}
    |Q(x)|^2\leq K_N(x,x)\|Q\|_\mu^2.
\end{equation}
Imposing the constraint $Q(x)=1$, then gives the lower bound
\begin{equation}
    \|Q\|_\mu^2\geq\frac{1}{K_N(x,x)}.
    \label{eq:Christoffel_lower_bound}
\end{equation}
The natural question is whether this bound can
actually be attained. Recall that equality in the
Cauchy--Schwarz inequality occurs when the two
vectors are linearly dependent. We should therefore
seek a polynomial proportional to the kernel itself,
\begin{equation}
    Q_*(y)=C K_N(x,y).
\end{equation}
Since the constraint requires $Q_*(x)=1$, we must
choose
\begin{equation}
    C=\frac{1}{K_N(x,x)}.
\end{equation}
Thus, the candidate minimiser is
\begin{equation}
        Q_*(y)=\frac{K_N(x,y)}{K_N(x,x)}.
    \label{eq:Christoffel_minimiser}
\end{equation}
For fixed $x$, the numerator is a polynomial of
degree at most $N-1$ in $y$, so $Q_*$ is an admissible
polynomial. Its squared norm is
\begin{align}
    \|Q_*\|_\mu^2
    &=
    \frac{1}{K_N(x,x)^2}
    \int_{\mathbb R}|K_N(x,y)|^2\,\dd\mu(y)
    \nonumber\\
    &=\frac{1}{K_N(x,x)}.
\end{align}
The lower bound is therefore attained. This motivates the definition of the \textbf{Christoffel
function},
\begin{equation}
        \lambda_N(x)
        =\frac{1}{K_N(x,x)}
        =\frac{1}{\displaystyle\sum_{k=0}^{N-1}p_k(x)^2}.
    \label{eq:Christoffel_function}
\end{equation}
Our preceding calculation establishes its variational
characterisation,
\begin{equation}
        \lambda_N(x)
        =
        \min_{\substack{Q\in\mathcal P_{N-1}\\Q(x)=1}}
        \int_{\mathbb R}|Q(y)|^2\,\dd\mu(y).
    \label{eq:Christoffel_variational}
\end{equation}
The Christoffel function therefore measures the minimum
weighted norm required for a polynomial of restricted
degree to attain unit amplitude at a specified point.

\paragraph{Hilbert-space interpretation.}

It is quite instructive to reformulate the preceding
variational problem in the language of finite-dimensional
Hilbert spaces. To do so, we start by expanding an arbitrary polynomial $Q\in\mathcal P_{N-1}$
in the orthonormal polynomial basis as
\begin{equation}
    \opket{Q}=\sum_{k=0}^{N-1}c_k\opket{p_k}.
\end{equation}
By orthonormality, this means that
\begin{equation}
    \|Q\|_\mu^2
    =\ip{Q}{Q}_\mu
    =\sum_{k=0}^{N-1}|c_k|^2.
\end{equation}
For each point $x$, introduce the vector
\begin{equation}
    \opket{\chi_N(x)}
    =\sum_{k=0}^{N-1}p_k(x)\opket{p_k}\,,
    \label{eq:evaluation_vector}
\end{equation}
whose overlap with $\opket{Q}$ is
\begin{align}
    \ip{\chi_N(x)}{Q}_\mu
    &=\sum_{k=0}^{N-1}p_k(x)c_k
    \nonumber\\
    &=Q(x).
\end{align}
In words, the evaluation of a polynomial at the point $x$ can be represented as an inner product with the vector $\opket{\chi_N(x)}$.
Moreover, the inner product of two such evaluation
vectors is
\begin{equation}
        \ip{\chi_N(x)}{\chi_N(y)}_\mu
        =K_N(x,y).
\end{equation}
In particular, $\|\chi_N(x)\|_\mu^2=K_N(x,x)$.
The Christoffel variational problem can now be
expressed entirely in Hilbert-space language:
find the vector $\opket{Q}$ of minimum norm
subject to the overlap constraint
\begin{equation}
    \ip{\chi_N(x)}{Q}_\mu=1.
\end{equation}
Geometrically, it is clear that the minimum-norm
vector must be parallel to $\opket{\chi_N(x)}$.
Any component orthogonal to this vector would
increase the norm without contributing to the
constraint. More explicitly, if we write
\begin{equation}
    \opket{Q}
    =c\opket{\chi_N(x)}+\opket{Q_\perp},
\end{equation}
where
\begin{equation}
    \ip{\chi_N(x)}{Q_\perp}_\mu=0\,,
\end{equation}
then the constraint fixes
\begin{equation}
    c=\frac{1}{K_N(x,x)},
\end{equation}
whereas the squared norm is
\begin{equation}
    \|Q\|_\mu^2
    =\frac{1}{K_N(x,x)}+\|Q_\perp\|_\mu^2.
\end{equation}
The minimum is therefore attained for
$\opket{Q_\perp}=0$, giving
\begin{equation}
        \opket{Q_*}
        =\frac{\opket{\chi_N(x)}}{K_N(x,x)}.
\end{equation}
In the function representation, this is precisely
the minimising polynomial
\eqref{eq:Christoffel_minimiser}. This provides a particularly simple geometric
interpretation of the Christoffel function as the
minimum squared norm of a vector subject to a
specified overlap constraint.

\begin{workedexample}{A Christoffel variational problem}

Consider once again the normalised uniform measure
on $[-1,1]$,
\begin{equation}
    \dd\mu(y)=\frac12\dd y.
\end{equation}
We seek the polynomial of degree at most one that
satisfies $Q(x)=1$ at a prescribed point $x$ and
minimises
\begin{equation}
    \|Q\|_\mu^2
    =\frac12\int_{-1}^{1}|Q(y)|^2\,\dd y.
\end{equation}

Let us first solve the problem directly. Since
the minimiser may be chosen real, write
\begin{equation}
    Q(y)=A+By,
\end{equation}
where $A,B\in\mathbb R$. The constraint becomes
\begin{equation}
    A+Bx=1.
\end{equation}
The squared norm is
\begin{align}
    \|Q\|_\mu^2
    &=\frac12\int_{-1}^{1}
    (A^2+2ABy+B^2y^2)\,\dd y
    \nonumber\\
    &=A^2+\frac{B^2}{3}.
\end{align}

Eliminating $A$ using the constraint, we obtain
\begin{equation}
    \|Q\|_\mu^2=(1-Bx)^2+\frac{B^2}{3}.
\end{equation}
Differentiating with respect to $B$,
\begin{equation}
    \frac{\dd}{\dd B}\|Q\|_\mu^2
    =-2x(1-Bx)+\frac{2B}{3}.
\end{equation}
Setting this derivative equal to zero gives
\begin{equation}
    B\left(x^2+\frac13\right)=x.
\end{equation}
Thus,
\begin{equation}
    B=\frac{3x}{1+3x^2},
    \qquad
    A=\frac{1}{1+3x^2}.
\end{equation}
The second derivative is $2x^2+2/3>0$, so this is
indeed the unique minimum.

The minimising polynomial is therefore
\begin{equation}
    \boxed{
        Q_*(y)=\frac{1+3xy}{1+3x^2}.
    }
\end{equation}
Its norm is
\begin{align}
    \|Q_*\|_\mu^2
    &=\frac{1}{(1+3x^2)^2}
    +\frac{3x^2}{(1+3x^2)^2}
    \nonumber\\
    &=\frac{1}{1+3x^2}.
\end{align}

Now let us repeat the calculation using the
reproducing kernel. From our previous example,
we already know that
\begin{equation}
    K_2(x,y)=1+3xy.
\end{equation}
The variational solution follows immediately:
\begin{equation}
    Q_*(y)=\frac{K_2(x,y)}{K_2(x,x)}
    =\frac{1+3xy}{1+3x^2}.
\end{equation}
The Christoffel function is simply
\begin{equation}
    \boxed{
        \lambda_2(x)=\frac{1}{1+3x^2},
    }
\end{equation}
in agreement with the direct variational calculation.

Notice how the reproducing kernel solves the constrained
minimisation problem without the need to introduce
variational parameters or perform any differentiation.

\end{workedexample}

\paragraph{A connection with spectral theory.}

Although the Christoffel function has been introduced
here through a problem in approximation theory, we will
see in the next lecture that it also has a natural
spectral interpretation. Suppose that $x_1^{(N)},\ldots,x_N^{(N)}$ are the
zeros of the orthogonal polynomial $P_N$. We will
construct a discrete measure of the form
\begin{equation}
    \dd\mu_N(x)
    =\sum_{j=1}^{N}w_j
    \delta(x-x_j^{(N)})\,\dd x,
\end{equation}
which reproduces the first $2N$ moments of the
original measure, counting the zeroth moment.

Remarkably, the weights of this discrete measure
will turn out to be given by the Christoffel function
evaluated at the polynomial zeros,
\begin{equation}
        w_j=\lambda_N(x_j^{(N)})
        =\frac{1}{K_N(x_j^{(N)},x_j^{(N)})}.
\end{equation}
This is the foundation of Gaussian quadrature, one
of the most important applications of orthogonal
polynomials in numerical analysis.
Furthermore, the same nodes and weights will emerge
from the eigenvalues and eigenvectors of a finite
Jacobi matrix. In this sense, the Christoffel function provides
a bridge between approximation theory, orthogonal
polynomial theory and the spectral theory of Hermitian operators.

\subsection*{Concluding remarks}

Let's briefly reflect on what we have established in this lecture. Our starting point was a positive
measure on the real line, which endowed the vector space of polynomials with an inner product. From this relatively elementary construction, an entire
mathematical structure has emerged.\\

\noindent
In particular, we have seen that orthogonality gives rise to a
three-term recurrence relation, that positivity
constrains the locations and multiplicities of
polynomial zeros, and that the zeros of successive
polynomials enjoy a remarkable interlacing property.
For certain distinguished measures, the associated polynomials also diagonalise a second-order differential operator. Furthermore, by considering projections onto
finite-dimensional polynomial subspaces, we have encountered reproducing kernels, the
Christoffel--Darboux identity and a natural variational problem in approximation theory.\\

\noindent
A recurring theme throughout the lecture has been
the importance of the multiplication operator
$\mathsf X$. Its symmetry and its action on the degree of a polynomial are responsible for much
of the structure that we have uncovered. In particular, its matrix representation in the
orthonormal polynomial basis is completely
specified by the recurrence coefficients $\{a_n,b_n\}$.
Until now, however, we have proceeded in a
particular direction; we have started from a
measure and extracted its associated mathematical
structures,
\begin{equation}
    \text{Measure}
    \longrightarrow
    \text{Orthogonal polynomials}
    \longrightarrow
    \text{Recurrence coefficients}.
\end{equation}
In the next lecture, we will reverse this direction. Suppose that we are given the moments
of a measure, or equivalently an admissible sequence of recurrence coefficients. Can we reconstruct the underlying measure? Does such
a measure necessarily exist? And if it exists, is it unique?\\

\noindent
As we will discover, these seemingly innocent questions lead naturally to the classical moment
problem, the theory of self-adjoint Jacobi operators and the analytic properties of their resolvents.
It is through these connections that the theory of orthogonal polynomials becomes particularly
powerful as a mathematical framework for understanding quantum dynamics and Krylov
complexity.

\newpage
\section{Lecture II: The spectral theory of orthogonal polynomials}
\label{sec:lecture_spectral}

\subsection{Introduction: the inverse problem}

In the previous lecture, our starting point was a positive
measure $\dd\mu(x)$ on the real line. This measure endowed
the vector space of polynomials with an inner product,
allowing us to construct a sequence of orthogonal polynomials
through Gram--Schmidt orthogonalisation. We subsequently
discovered that these polynomials satisfy a three-term
recurrence relation, whose coefficients are determined by
the underlying measure.\\

\noindent
There is, however, another natural way of characterising
the measure, namely through its moments,
\begin{equation}
    \mu_k=\int_{\R}x^k\,\dd\mu(x),
    \qquad k=0,1,2,\ldots.
\end{equation}
Indeed, as we saw in the previous lecture, the first few
orthogonal polynomials can be constructed explicitly in
terms of these moments.
In this lecture, we would like to reverse the direction
of our investigation. Suppose that, rather than being
given the measure itself, we are given its moments or
the recurrence coefficients of its associated orthogonal
polynomials. \textit{Under what circumstances can we reconstruct
the underlying measure?}\\

\noindent
To appreciate the nature of the problem, suppose that
we are given a probability measure whose first few moments
are
\begin{equation}
    \mu_0=1,\qquad \mu_1=0,\qquad
    \mu_2=1,\qquad \mu_3=0,\qquad \mu_4=3.
\end{equation}
Which probability measure has these moments? A natural first guess might be the standard Gaussian distribution. However, there are infinitely many other measures that
share these first five moments. For example, the discrete
probability measure
\begin{equation}
    \dd\nu(x)=
    \left[
        \frac16\delta(x+\sqrt3)
        +\frac23\delta(x)
        +\frac16\delta(x-\sqrt3)
    \right]\dd x
\end{equation}
has precisely the same moments through degree four,
despite being very different from a Gaussian. It should therefore come as little surprise that a finite
collection of moments does not, in general, uniquely
determine a measure. What is considerably more surprising
is that even complete knowledge of \emph{all} the moments
need not uniquely determine it!
There are consequently two logically distinct questions
that we must address. First, given a sequence of real
numbers, does there necessarily exist a positive measure
having these numbers as its moments? Second, if such a
measure exists, under what conditions is it unique?
These questions constitute the classical moment problem.\\

\noindent
As we will discover, the moment problem is intimately
related to the spectral theory of a particular class
of tridiagonal operators known as \textbf{Jacobi operators}.
This connection will provide us with a single framework
for understanding orthogonal polynomials, spectral
measures, Green's functions and polynomial approximations.
Throughout this lecture, unless stated otherwise, we
will assume that the measure is normalised, $\mu_0=1$, has
infinite support and possesses finite moments of all orders.

\subsection{The moment problem and Hankel determinants}
\label{sec:moment_problem}

Let's now formulate the moment problem a little more precisely.

\subsubsection{Existence of an orthogonality measure}

Suppose that we are given a sequence of real numbers
\begin{equation}
    \mu_0=1,\quad \mu_1,\quad \mu_2,\quad
    \ldots.
\end{equation}
We are looking for a positive Borel measure $\mu$ satisfying
\begin{equation}
    \mu_n=\int x^n\,\dd\mu(x),
    \qquad n=0,1,2,\ldots.
\end{equation}
Depending on the prescribed support of the measure,
we can distinguish three classical versions of the moment problem:
\begin{itemize}
    \item The \emph{Hausdorff moment problem}, in which
    the measure is supported on a compact interval,
    conventionally taken to be $[0,1]$.

    \item The \emph{Stieltjes moment problem}, in which
    the measure is supported on the positive half-line
    $[0,\infty)$.

    \item The \emph{Hamburger moment problem}, in which
    the measure is supported on the real line $\R$.
\end{itemize}
We will focus primarily on the Hamburger moment problem, since this is the natural setting for
many spectral measures encountered in quantum mechanics and quantum complexity. At first sight, it is not obvious how we should decide
whether an arbitrary sequence of real numbers can be the moment sequence of a positive measure. However, positivity of the measure imposes a particularly useful
set of constraints.\\

\noindent
Consider an arbitrary polynomial of degree at most $N-1$,
\begin{equation}
    Q(x)=\sum_{j=0}^{N-1}c_jx^j,
    \qquad c_j\in\mathbb C.
\end{equation}
If a positive measure with the prescribed moments exists,
then the squared norm of $Q$ with respect to that measure
must be nonnegative:
\begin{equation}
    \ip{Q}{Q}_\mu
    =\int_{\R}|Q(x)|^2\,\dd\mu(x)\geq0.
\end{equation}
Expanding the polynomial in the monomial basis, we find
\begin{align}
    \ip{Q}{Q}_\mu
    &=
    \int_{\R}
    \left(\sum_{i=0}^{N-1}\bar c_i x^i\right)
    \left(\sum_{j=0}^{N-1}c_j x^j\right)
    \dd\mu(x)
    \nonumber\\
    &=
    \sum_{i,j=0}^{N-1}\bar c_i c_j
    \int_{\R}x^{i+j}\,\dd\mu(x)
    \nonumber\\
    &=
    \sum_{i,j=0}^{N-1}\bar c_i c_j\mu_{i+j}.
\end{align}
This can be put into a more compact form by introducing the $N\times N$ matrix
\begin{equation}
    M_N=
    \begin{pmatrix}
        \mu_0&\mu_1&\mu_2&\cdots&\mu_{N-1}\\
        \mu_1&\mu_2&\mu_3&\cdots&\mu_N\\
        \mu_2&\mu_3&\mu_4&\cdots&\mu_{N+1}\\
        \vdots&\vdots&\vdots&\ddots&\vdots\\
        \mu_{N-1}&\mu_N&\mu_{N+1}&\cdots&\mu_{2N-2}
    \end{pmatrix},
    \label{eq:moment_Hankel_matrix}
\end{equation}
whose entries are constant along its anti-diagonals.
Such a matrix is known as a \textbf{Hankel matrix}. In terms of the coefficient vector
$\bm c=(c_0,c_1,\ldots,c_{N-1})^T$, the positivity
condition becomes
\begin{equation}
    \ip{Q}{Q}_\mu
    =\bm c^\dagger M_N\bm c\geq0.
    \label{eq:Hankel_positivity}
\end{equation}
There is a useful geometric interpretation of this
matrix. Its entries are precisely the inner products
of the monomials,
\begin{equation}
    (M_N)_{ij}=\ip{x^i}{x^j}_\mu,
    \qquad i,j=0,\ldots,N-1.
\end{equation}
In other words, $M_N$ is just the Gram matrix of the monomial basis
$\{1,x,\ldots,x^{N-1}\}$. Positivity of the measure therefore translates into
positive semidefiniteness of the corresponding Gram
matrix. If the measure has infinite support, the inequality in \eqref{eq:Hankel_positivity} is strict for every nonzero polynomial, since a nonzero polynomial cannot vanish on an infinite set. In this case, $M_N$
is positive definite for every $N$.
Let's examine what these conditions mean in a few simple cases.\\

\noindent
For $N=2$, we have
\begin{equation}
    M_2=
    \begin{pmatrix}
        1&\mu_1\\
        \mu_1&\mu_2
    \end{pmatrix}.
\end{equation}
Positive semidefiniteness requires
\begin{equation}
    \det M_2=\mu_2-\mu_1^2\geq0.
\end{equation}
But this is simply the familiar statement that the
variance of a probability distribution is nonnegative,
\begin{equation}
    \operatorname{Var}_\mu(x)
    =\int_{\R}(x-\mu_1)^2\,\dd\mu(x)
    =\mu_2-\mu_1^2.
\end{equation}
For a symmetric measure, the odd moments vanish, and
the next Hankel matrix takes the particularly simple
form
\begin{equation}
    M_3=
    \begin{pmatrix}
        1&0&\mu_2\\
        0&\mu_2&0\\
        \mu_2&0&\mu_4
    \end{pmatrix}.
\end{equation}
Its determinant is
\begin{equation}
    \det M_3=\mu_2(\mu_4-\mu_2^2).
\end{equation}
Assuming $\mu_2>0$, positivity therefore requires
\begin{equation}
    \mu_4\geq\mu_2^2.
\end{equation}
This inequality is also familiar from the
Cauchy--Schwarz inequality, applied to the functions
$1$ and $x^2$. In this way, the successive Hankel matrices encode
an entire hierarchy of increasingly restrictive conditions on the moments. What is remarkable is that, for the Hamburger moment
problem, these positivity conditions are not just
necessary; they are also sufficient.

\medskip
\noindent
\textbf{Theorem (Hamburger).}
\textit{A sequence of real numbers $\{\mu_n\}_{n\geq0}$ with
$\mu_0=1$ is the moment sequence of a positive Borel
probability measure on $\R$ if and only if}
\begin{equation}
    M_N\succeq0
    \qquad \text{for every }N\geq1.
\end{equation}
\textit{If all these matrices are positive definite, the
representing measure has infinite support}
\cite{schmudgen}.

\medskip
\noindent
We will not prove the full existence theorem here.
Nevertheless, its significance should be clear;
the question of whether a sequence of numbers can
be realised as the moments of a positive measure can
be formulated entirely in terms of the positivity of
a sequence of finite-dimensional matrices. Notice, however, that the theorem guarantees existence,
not uniqueness. We will return to the question of
uniqueness shortly.

\subsubsection{The determinantal representation of
orthogonal polynomials}

Having established the relationship between the moments and the Gram matrix of the monomial basis, let's return to the problem of constructing the orthogonal polynomials.\\

\noindent
In the previous lecture, we carried out this construction
recursively using Gram--Schmidt orthogonalisation. We will now obtain an alternative representation in which the polynomial of degree $n$ is expressed directly
in terms of the moments of the measure. To do this, we define the Hankel determinants
\begin{equation}
    D_N=\det M_N,\qquad D_0=1.
\end{equation}
For a positive measure with infinite support, all
$D_N$ are strictly positive.
Let $P_n(x)$ be the monic orthogonal polynomial of
degree $n$. By monicity, we may write
\begin{equation}
    P_n(x)=x^n+\sum_{j=0}^{n-1}c_jx^j,
\end{equation}
where the $n$ coefficients $c_j$ are to be determined. Rather than imposing orthogonality to the preceding orthogonal polynomials, we can equivalently impose
orthogonality to the monomial basis,
\begin{equation}
    \ip{x^k}{P_n}_\mu=0,
    \qquad k=0,\ldots,n-1.
\end{equation}
Substituting the expansion of $P_n$, we get
\begin{align}
    0
    &=
    \int_{\R}x^k
    \left(x^n+\sum_{j=0}^{n-1}c_jx^j\right)
    \dd\mu(x)
    \nonumber\\
    &=
    \mu_{n+k}+\sum_{j=0}^{n-1}c_j\mu_{j+k}.
\end{align}
These are $n$ linear equations for the $n$ unknown
coefficients. Written in matrix form, they become
\begin{equation}
    \begin{pmatrix}
        \mu_0&\mu_1&\cdots&\mu_{n-1}\\
        \mu_1&\mu_2&\cdots&\mu_n\\
        \vdots&\vdots&\ddots&\vdots\\
        \mu_{n-1}&\mu_n&\cdots&\mu_{2n-2}
    \end{pmatrix}
    \begin{pmatrix}
        c_0\\c_1\\\vdots\\c_{n-1}
    \end{pmatrix}
    =
    -
    \begin{pmatrix}
        \mu_n\\\mu_{n+1}\\\vdots\\\mu_{2n-1}
    \end{pmatrix}.
\end{equation}
You should recognise the coefficient matrix as the Hankel
matrix $M_n$. Since $D_n>0$, this linear system has
a unique solution,
\begin{equation}
    \bm c=-M_n^{-1}\bm v_n,
\end{equation}
where
\begin{equation}
    \bm v_n=
    (\mu_n,\mu_{n+1},\ldots,\mu_{2n-1})^T.
\end{equation}
Using Cramer's rule, the resulting polynomial can be
expressed in the compact determinantal form
\begin{equation}
    P_n(x)=\frac{1}{D_n}
    \begin{vmatrix}
        \mu_0&\mu_1&\cdots&\mu_n\\
        \mu_1&\mu_2&\cdots&\mu_{n+1}\\
        \vdots&\vdots&\ddots&\vdots\\
        \mu_{n-1}&\mu_n&\cdots&\mu_{2n-1}\\
        1&x&\cdots&x^n
    \end{vmatrix}.
    \label{eq:OP_determinantal_representation}
\end{equation}
It is instructive to verify this formula directly. First, expanding the determinant along its final row,
the coefficient of $x^n$ is the determinant of the upper-left $n\times n$ block, divided by $D_n$.
Consequently,
\begin{equation}
    [x^n]P_n(x)=\frac{D_n}{D_n}=1,
\end{equation}
establishing that the polynomial is monic. Second, multiply \eqref{eq:OP_determinantal_representation}
by $x^k$ and integrate with respect to the measure.
Since the determinant is linear in its final row,
we obtain
\begin{equation}
    \int_{\R}x^kP_n(x)\,\dd\mu(x)
    =
    \frac{1}{D_n}
    \begin{vmatrix}
        \mu_0&\mu_1&\cdots&\mu_n\\
        \mu_1&\mu_2&\cdots&\mu_{n+1}\\
        \vdots&\vdots&\ddots&\vdots\\
        \mu_{n-1}&\mu_n&\cdots&\mu_{2n-1}\\
        \mu_k&\mu_{k+1}&\cdots&\mu_{k+n}
    \end{vmatrix}.
\end{equation}
For $k<n$, the final row is identical to one of the
preceding rows. The determinant therefore vanishes,
and hence
\begin{equation}
    \ip{x^k}{P_n}_\mu=0,
    \qquad k<n.
\end{equation}
The polynomial defined by
\eqref{eq:OP_determinantal_representation}
is thus both monic and orthogonal to all polynomials
of lower degree. By uniqueness, it must be the monic
orthogonal polynomial $P_n(x)$.
This provides us with a second construction of the
orthogonal polynomials, equivalent to Gram--Schmidt,
but expressed entirely in terms of the moments of
the underlying measure.

\subsubsection{Polynomial norms and recurrence coefficients}

The determinantal representation becomes particularly
useful when we wish to calculate the recurrence
coefficients without explicitly constructing the
orthogonal polynomials themselves.
Recall that the squared norm of the monic polynomial
$P_n$ is
\begin{equation}
    h_n=\ip{P_n}{P_n}_\mu
    =\int_{\R}P_n(x)^2\,\dd\mu(x).
\end{equation}
Since $P_n$ is monic, we may write
\begin{equation}
    x^n=P_n(x)+Q_{n-1}(x),
\end{equation}
where $Q_{n-1}$ has degree at most $n-1$. Multiplying by $P_n(x)$ and integrating, we find
\begin{align}
    \int_{\R}x^nP_n(x)\,\dd\mu(x)
    &=
    \int_{\R}P_n(x)^2\,\dd\mu(x)
    \nonumber\\
    &\quad+
    \int_{\R}Q_{n-1}(x)P_n(x)\,\dd\mu(x)
    \nonumber\\
    &=h_n,
\end{align}
where the second term vanishes by orthogonality. We may now evaluate the integral using the determinantal
representation. As before, integration replaces the
final row by a row of moments. This time, however, the resulting determinant has no repeated rows, with
\begin{equation}
    h_n=
    \frac{1}{D_n}
    \begin{vmatrix}
        \mu_0&\mu_1&\cdots&\mu_n\\
        \mu_1&\mu_2&\cdots&\mu_{n+1}\\
        \vdots&\vdots&\ddots&\vdots\\
        \mu_n&\mu_{n+1}&\cdots&\mu_{2n}
    \end{vmatrix}.
\end{equation}
Recognising the numerator as the Hankel determinant
$D_{n+1}$, we obtain
\begin{equation}
    h_n=\frac{D_{n+1}}{D_n}.
    \label{eq:norm_Hankel_ratio}
\end{equation}
There is a useful geometric interpretation of this
identity. Since $M_N$ is the Gram matrix of the monomial
basis, its determinant measures the squared volume
spanned by these vectors.\\

\noindent
The transformation from the monomial basis to the
monic orthogonal polynomial basis is triangular with
unit diagonal entries. It therefore preserves this
Gram determinant. In the orthogonal basis, the Gram
matrix is diagonal, with entries $h_0,\ldots,h_{N-1}$.
Consequently,
\begin{equation}
    D_N=\prod_{k=0}^{N-1}h_k.
    \label{eq:Hankel_product_norms}
\end{equation}
Taking the ratio of two successive determinants
immediately reproduces \eqref{eq:norm_Hankel_ratio}.
Recall now from Lecture I that the off-diagonal
recurrence coefficient satisfies
\begin{equation}
    b_n^2=\frac{h_n}{h_{n-1}}.
\end{equation}
Substituting \eqref{eq:norm_Hankel_ratio}, we arrive
at one of the central results of this lecture,
\begin{equation}
    \boxed{
        b_n^2=\frac{D_{n+1}D_{n-1}}{D_n^2}.
    }
    \label{eq:recurrence_Hankel_ratio}
\end{equation}
The diagonal recurrence coefficients can similarly
be obtained from the moments. To see this, we can write
\begin{equation}
    P_n(x)=x^n+\gamma_nx^{n-1}+\cdots.
\end{equation}
Comparing the coefficients of $x^n$ in the monic
three-term recurrence relation,
\begin{equation}
    xP_n(x)=P_{n+1}(x)+a_nP_n(x)
    +b_n^2P_{n-1}(x),
\end{equation}
we find
\begin{equation}
    a_n=\gamma_n-\gamma_{n+1},
    \label{eq:diagonal_recurrence_gamma}
\end{equation}
where $\gamma_0=0$ by convention.
The coefficients $\gamma_n$ are determined by the
linear system above, or equivalently by expanding
\eqref{eq:OP_determinantal_representation}. Thus, both sequences of recurrence coefficients can
be recovered from the moment sequence alone.\\

\noindent
The off-diagonal formula
\eqref{eq:recurrence_Hankel_ratio} has another
interesting interpretation. Taking its logarithm gives
\begin{equation}
    \log b_n^2
    =\log D_{n+1}-2\log D_n+\log D_{n-1}.
    \label{eq:discrete_Hankel_derivative}
\end{equation}
The logarithm of the recurrence coefficient is therefore
a discrete second derivative of the logarithm of the
Hankel determinant. In Lecture III, we will discover that the Hankel
determinant admits an interpretation as the partition
function of an auxiliary random matrix ensemble.
From that perspective,
\eqref{eq:discrete_Hankel_derivative} relates the
recurrence coefficients to discrete derivatives of
a statistical mechanical free energy. This observation will provide one of our entry points
into the asymptotic theory of orthogonal polynomials.

\begin{workedexample}{Recurrence coefficients from the moments}

Consider a symmetric, normalised measure on $\R$.
Since all odd moments vanish, the first few Hankel
determinants are particularly simple:
\begin{align}
    D_0&=1,\\
    D_1&=1,\\
    D_2&=
    \begin{vmatrix}
        1&0\\
        0&\mu_2
    \end{vmatrix}
    =\mu_2.
\end{align}
For the next determinant, we have
\begin{equation}
    D_3=
    \begin{vmatrix}
        1&0&\mu_2\\
        0&\mu_2&0\\
        \mu_2&0&\mu_4
    \end{vmatrix}
    =\mu_2(\mu_4-\mu_2^2).
\end{equation}

The fourth Hankel determinant is
\begin{equation}
    D_4=
    \begin{vmatrix}
        1&0&\mu_2&0\\
        0&\mu_2&0&\mu_4\\
        \mu_2&0&\mu_4&0\\
        0&\mu_4&0&\mu_6
    \end{vmatrix}.
\end{equation}

Notice that the vanishing of the odd moments separates
the matrix into even and odd sectors. By simultaneously
permuting its rows and columns, we may bring it into
block-diagonal form:
\begin{align}
    D_4
    &=
    \begin{vmatrix}
        1&\mu_2&0&0\\
        \mu_2&\mu_4&0&0\\
        0&0&\mu_2&\mu_4\\
        0&0&\mu_4&\mu_6
    \end{vmatrix}
    \nonumber\\
    &=
    \begin{vmatrix}
        1&\mu_2\\
        \mu_2&\mu_4
    \end{vmatrix}
    \begin{vmatrix}
        \mu_2&\mu_4\\
        \mu_4&\mu_6
    \end{vmatrix}
    \nonumber\\
    &=(\mu_4-\mu_2^2)
    (\mu_2\mu_6-\mu_4^2).
\end{align}

Using \eqref{eq:recurrence_Hankel_ratio}, we therefore
obtain
\begin{align}
    b_1^2&=\mu_2,\\
    b_2^2&=\frac{\mu_4}{\mu_2}-\mu_2,\\
    b_3^2&=
    \frac{\mu_2\mu_6-\mu_4^2}
    {\mu_2(\mu_4-\mu_2^2)}.
    \label{eq:first_three_Lanczos_moments}
\end{align}

Let us apply these expressions to the standard Gaussian
measure,
\begin{equation}
    \dd\mu(x)=\frac{1}{\sqrt{2\pi}}
    e^{-x^2/2}\,\dd x.
\end{equation}
Its even moments are
\begin{equation}
    \mu_{2k}=(2k-1)!!,
\end{equation}
so that
\begin{equation}
    \mu_2=1,\qquad\mu_4=3,\qquad\mu_6=15.
\end{equation}
Substituting, we find
\begin{align}
    b_1^2&=1,\\
    b_2^2&=3-1=2,\\
    b_3^2&=\frac{15-9}{3-1}=3.
\end{align}
These are precisely the first three recurrence
coefficients of the probabilists' Hermite polynomials,
for which the exact result is $b_n=\sqrt n$. Notice that we have obtained these coefficients without
explicitly constructing any of the corresponding
orthogonal polynomials.

\end{workedexample}
\noindent
Although the Hankel determinant formulae are particularly
elegant from an analytical point of view, a word of caution
is necessary concerning their numerical implementation.
The Hankel matrices constructed from raw moments can
become severely ill-conditioned as their dimension increases. Small errors in the moments may then produce large errors in the recurrence coefficients. Thus, the existence of an exact determinantal formula
does not necessarily imply that it is the most stable
numerical method for calculating high-order recurrence
coefficients. We will see in Lecture III that complex
analysis provides an alternative approach to extracting
their large-degree behaviour.

\subsection{Determinacy of the moment problem}
\label{sec:moment_determinacy}

We have now established that a positive measure gives rise
to a positive semidefinite sequence of Hankel matrices, and that, conversely, such positivity is sufficient for the existence of a representing measure. Furthermore, provided that the Hankel matrices are positive definite, the moments determine a unique sequence of monic orthogonal polynomials and hence a unique sequence of recurrence coefficients. There is, however, a subtle point in this argument.
Although the moments uniquely determine the orthogonal
polynomials, we still have not established that they uniquely
determine the underlying measure.
A moment problem is said to be \emph{determinate} if
there exists a unique positive measure having the
prescribed moments, and \emph{indeterminate} if there
is more than one such measure.
Let's first consider a situation in which uniqueness
can be established using relatively elementary methods.

\subsubsection{Compactly supported measures}

Suppose that $\mu$ and $\nu$ are two finite positive
measures supported on a compact interval $[a,b]$, and
that their moments agree:
\begin{equation}
    \int_a^b x^n\,\dd\mu(x)
    =
    \int_a^b x^n\,\dd\nu(x),
    \qquad n=0,1,2,\ldots.
    \label{eq:equal_moment_sequences}
\end{equation}
By linearity, their integrals must agree not only for
the monomials, but for every polynomial $P(x)$,
\begin{equation}
    \int_a^b P(x)\,\dd\mu(x)
    =
    \int_a^b P(x)\,\dd\nu(x).
\end{equation}
The question is whether equality on this relatively
restricted class of functions is sufficient to establish
equality of the measures themselves. The crucial mathematical ingredient is the Weierstrass approximation theorem, which states that every continuous
function on a compact interval can be approximated
uniformly by polynomials. More precisely, given any continuous function
$f\in C([a,b])$, there exists a sequence of polynomials
$\{Q_n\}$ satisfying
\begin{equation}
    \lim_{n\to\infty}\|f-Q_n\|_\infty=0,
\end{equation}
where
\begin{equation}
    \|f-Q_n\|_\infty
    =\sup_{x\in[a,b]}|f(x)-Q_n(x)|.
\end{equation}
Consider now the difference between the integrals of
$f$ with respect to the two measures. Adding and
subtracting $Q_n$, we obtain
\begin{align}
    \int_a^b f\,\dd\mu-\int_a^b f\,\dd\nu
    &=
    \int_a^b(f-Q_n)\,\dd\mu
    -\int_a^b(f-Q_n)\,\dd\nu
    \nonumber\\
    &\quad+
    \int_a^b Q_n\,\dd\mu
    -\int_a^b Q_n\,\dd\nu.
\end{align}
The last two terms cancel because the moments of the
two measures agree. Taking the absolute value of the remaining terms gives
\begin{align}
    \left|
        \int_a^b f\,\dd\mu-\int_a^b f\,\dd\nu
    \right|
    &\leq
    \int_a^b|f-Q_n|\,\dd\mu
    +\int_a^b|f-Q_n|\,\dd\nu
    \nonumber\\
    &\leq
    \|f-Q_n\|_\infty
    \left[\mu([a,b])+\nu([a,b])\right].
\end{align}
Since the measures are finite and the approximation
error tends to zero, we conclude that
\begin{equation}
    \int_a^b f\,\dd\mu=\int_a^b f\,\dd\nu
    \qquad \text{for every }f\in C([a,b]).
\end{equation}
By the uniqueness statement in the Riesz representation
theorem, a finite positive Borel measure on a compact
interval is uniquely determined by its integrals against
continuous functions. It follows that
\begin{equation}
    \mu=\nu.
\end{equation}
The essential idea behind the proof is that polynomials
are sufficiently rich to approximate every continuous
function on the compact interval. Knowledge of the
moments therefore provides information about a much
larger class of functions than the monomials themselves. In fact, we can establish a slightly stronger result.
A compactly supported measure is determinate even if
we do not impose compact support on competing measures.\\

\noindent
To see this, suppose that $\mu$ is a probability measure
supported on $[-R,R]$, with $R>0$, and that $\nu$ is
any positive measure on $\R$ having the same moments.
Since
\begin{equation}
    \mu_{2n}=\int_{-R}^{R}x^{2n}\,\dd\mu(x)
    \leq R^{2n},
\end{equation}
we have, for any $\epsilon>0$,
\begin{align}
    \nu(\{|x|>R+\epsilon\})
    &\leq
    \int_{|x|>R+\epsilon}
    \left(\frac{|x|}{R+\epsilon}\right)^{2n}
    \dd\nu(x)
    \nonumber\\
    &\leq
    \frac{\mu_{2n}}{(R+\epsilon)^{2n}}
    \nonumber\\
    &\leq
    \left(\frac{R}{R+\epsilon}\right)^{2n}.
\end{align}
For every fixed $\epsilon>0$, the right-hand side
tends to zero as $n\to\infty$. Therefore,
\begin{equation}
    \nu(\{|x|>R+\epsilon\})=0
    \qquad \text{for every }\epsilon>0.
\end{equation}
It follows that $\nu$ must also be supported on
$[-R,R]$. We may therefore apply the preceding uniqueness
argument to draw the general conclusion that:
\begin{quote}
\textit{Every compactly supported positive measure is determinate
in the Hamburger moment problem.}
\end{quote}

\noindent
The compactness assumption plays an important role
here. On the entire real line, the corresponding
uniform approximation argument is no longer available,
and the behaviour of the measure at large $|x|$ becomes
essential.

\subsubsection{An indeterminate moment problem: the lognormal
distribution}

We will now demonstrate explicitly that the uniqueness
result established above cannot be extended to arbitrary measures with unbounded support. The example below is particularly striking because the
measures we will construct are perfectly regular
probability densities, rather than any pathological or
singular mathematical objects.

\begin{workedexample}{Distinct measures with identical moments}

Consider the lognormal probability density
\begin{equation}
    w(x)=\frac{1}{x\sqrt{2\pi}}
    \exp\left[-\frac{(\log x)^2}{2}\right],
    \qquad x>0.
    \label{eq:lognormal_weight}
\end{equation}
Although its support is restricted to the positive
half-line, it may also be regarded as a measure on
the entire real line by extending the density by zero.

Let us first determine its moments:
\begin{equation}
    \mu_n=
    \frac{1}{\sqrt{2\pi}}
    \int_0^\infty
    x^{n-1}
    \exp\left[-\frac{(\log x)^2}{2}\right]\dd x.
\end{equation}
The natural change of variables is
\begin{equation}
    y=\log x,\qquad x=e^y,\qquad
    \dd x=e^y\,\dd y.
\end{equation}
Consequently,
\begin{equation}
    \mu_n=
    \frac{1}{\sqrt{2\pi}}
    \int_{-\infty}^{\infty}
    e^{ny-y^2/2}\,\dd y.
\end{equation}
Completing the square in the exponent,
\begin{equation}
    ny-\frac{y^2}{2}
    =-\frac{(y-n)^2}{2}+\frac{n^2}{2},
\end{equation}
we obtain
\begin{align}
    \mu_n
    &=
    e^{n^2/2}
    \frac{1}{\sqrt{2\pi}}
    \int_{-\infty}^{\infty}
    e^{-(y-n)^2/2}\,\dd y
    \nonumber\\
    &=e^{n^2/2}.
    \label{eq:lognormal_moments}
\end{align}
Thus, all the moments exist, although they grow
extremely rapidly with $n$.
We will now construct a deformation of the lognormal
density that leaves every integer moment unchanged.
Define
\begin{equation}
    w_\epsilon(x)=w(x)
    \left[1+\epsilon\sin(2\pi\log x)\right],
    \qquad |\epsilon|\leq1.
    \label{eq:lognormal_deformed_weight}
\end{equation}

Since the sine function takes values between $-1$
and $1$, each of these densities is nonnegative.
For different values of $\epsilon$, however, the
densities are distinct.

The moment of order $n$ of the deformed density is
\begin{equation}
    \mu_n(\epsilon)=\mu_n(0)+\epsilon I_n,
\end{equation}
where
\begin{equation}
    I_n=
    \int_0^\infty
    x^nw(x)\sin(2\pi\log x)\,\dd x.
\end{equation}

To show that the deformation leaves the moments
unchanged, we must establish that $I_n=0$ for every
nonnegative integer $n$. Making the same change of variables as before, we find
\begin{equation}
    I_n=\frac{1}{\sqrt{2\pi}}
    \int_{\R}e^{ny-y^2/2}
    \sin(2\pi y)\,\dd y.
\end{equation}
Expressing the sine as the imaginary part of a
complex exponential gives
\begin{equation}
    I_n=
    \operatorname{Im}
    \left[
        \frac{1}{\sqrt{2\pi}}
        \int_{\R}
        e^{(n+2\pi i)y-y^2/2}\,\dd y
    \right].
\end{equation}
Using the Gaussian integral identity
\begin{equation}
    \frac{1}{\sqrt{2\pi}}
    \int_{\R}e^{zy-y^2/2}\,\dd y=e^{z^2/2},
    \qquad z\in\mathbb C,
\end{equation}
which follows by analytic continuation from real $z$,
we obtain
\begin{align}
    I_n
    &=
    \operatorname{Im}
    \exp\left[\frac{(n+2\pi i)^2}{2}\right]
    \nonumber\\
    &=
    \operatorname{Im}
    \exp\left[
        \frac{n^2}{2}-2\pi^2+2\pi in
    \right]
    \nonumber\\
    &=
    e^{n^2/2-2\pi^2}\sin(2\pi n).
\end{align}
For every integer $n$, the sine factor vanishes,
and hence
\begin{equation}
    I_n=0,\qquad n=0,1,2,\ldots.
\end{equation}
We have therefore established that
\begin{equation}
    \mu_n(\epsilon)=e^{n^2/2}
    \qquad \text{for every }n\geq0
    \text{ and }|\epsilon|\leq1.
\end{equation}
In particular, $\mu_0(\epsilon)=1$, so all the
deformed densities are properly normalised. The family \eqref{eq:lognormal_deformed_weight}
therefore consists of infinitely many distinct
probability measures with precisely the same
moment sequence.

\end{workedexample}

\begin{figure}[tbp]
    \centering
    \includegraphics[width=.8\linewidth]{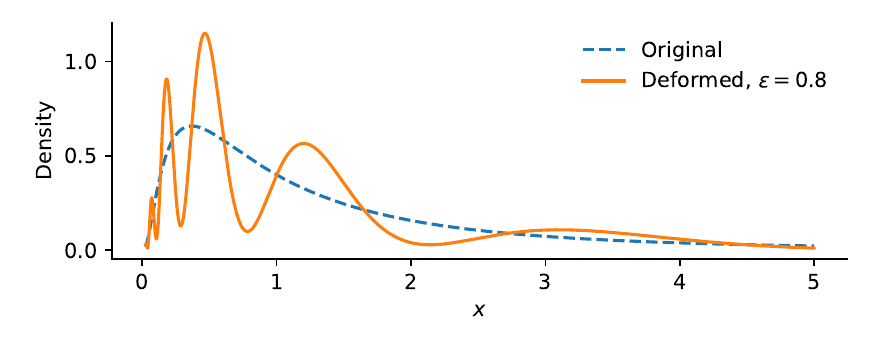}
    \caption{Members of the deformed lognormal family
    \eqref{eq:lognormal_deformed_weight}. Although the
    probability densities differ pointwise, all their
    nonnegative integer moments agree exactly.}
    \label{fig:lognormal}
\end{figure}
\noindent
It will be worth our while to  reflect briefly on the implications of this
example. Since the moments are identical, so are all the
Hankel matrices and Hankel determinants. Consequently,
the determinantal representation
\eqref{eq:OP_determinantal_representation} gives the
same monic orthogonal polynomials for every member
of the family. Their norms and recurrence coefficients
are likewise identical. In other words, distinct measures can give rise to exactly the same orthogonal polynomial system. This observation has an important consequence for
the inverse problem in that although the complete moment
sequence and the complete recurrence sequence contain
equivalent information for a normalised measure with
infinite support, neither necessarily contains enough
information to uniquely reconstruct that measure.\\

\noindent
There is also a useful Hilbert-space interpretation
of the preceding construction. Consider the bounded,
nonzero function
\begin{equation}
    f(x)=\sin(2\pi\log x).
\end{equation}
Our calculation shows that
\begin{equation}
    \ip{x^n}{f}_\mu=0,
    \qquad n=0,1,2,\ldots.
\end{equation}
Consequently, $f$ is orthogonal to every polynomial,
despite belonging to $L^2(\mu)$.
The polynomials therefore do not form a complete
basis of $L^2(\mu)$ for the lognormal measure.
This distinction between the polynomial space,
its Hilbert-space completion and the full space
$L^2(\mu)$ will become particularly important when
we discuss the spectral theory of Jacobi operators.

\subsubsection{Carleman's condition}

Having seen that moment indeterminacy is possible,
we would like to identify conditions under which
it can be excluded. One of the most useful sufficient conditions for determinacy is due to Carleman.

\medskip
\noindent
\textbf{Theorem (Carleman).}
\textit{Suppose that a positive measure on $\R$ possesses
finite moments of all orders. If}
\begin{equation}
        \sum_{n=1}^{\infty}
        \mu_{2n}^{-1/(2n)}=\infty,
    \label{eq:Carleman_moment_condition}
\end{equation}
\textit{then the associated Hamburger moment problem is
determinate.}

\medskip
\noindent
It is beyond these lectures to prove Carleman's theorem here. Instead, let's examine what it tells us about the relationship
between the growth of the moments and uniqueness of the underlying measure. The quantity
\begin{equation}
    \mu_{2n}^{1/(2n)}
    =
    \left(
        \int_{\R}|x|^{2n}\,\dd\mu(x)
    \right)^{1/(2n)}
\end{equation}
is the $L^{2n}$ norm of the random variable $x$.
As $n$ increases, it becomes increasingly sensitive
to the large-$|x|$ behaviour of the measure. Carleman's condition is therefore a restriction on
how rapidly these higher-order norms may grow.
Roughly speaking, if the moments grow sufficiently
slowly, they retain enough information to uniquely
determine the measure.

\begin{workedexample}{Carleman's criterion for three
different measures}

\paragraph{The Gaussian measure.}

For the standard Gaussian distribution,
\begin{equation}
    \dd\mu(x)=\frac{1}{\sqrt{2\pi}}
    e^{-x^2/2}\,\dd x,
\end{equation}
the even moments are
\begin{equation}
    \mu_{2n}=(2n-1)!!
    =\frac{(2n)!}{2^nn!}.
\end{equation}
Using Stirling's approximation,
\begin{equation}
    n!\sim\sqrt{2\pi n}\left(\frac ne\right)^n,
\end{equation}
we find
\begin{align}
    \mu_{2n}
    &\sim
    \frac{\sqrt{4\pi n}(2n/e)^{2n}}
    {2^n\sqrt{2\pi n}(n/e)^n}
    \nonumber\\
    &=\sqrt2\left(\frac{2n}{e}\right)^n.
\end{align}
Taking the $2n$th root gives
\begin{equation}
    \mu_{2n}^{1/(2n)}
    \sim\sqrt{\frac{2n}{e}}.
\end{equation}
The Carleman series therefore has the same convergence
properties as
\begin{equation}
    \sum_{n=1}^\infty\frac{1}{\sqrt n}.
\end{equation}
Since this series diverges, the Gaussian measure is
determinate.

\paragraph{An exponentially decaying measure.}

Consider instead the symmetric exponential density
\begin{equation}
    \dd\mu(x)=\frac12e^{-|x|}\,\dd x.
\end{equation}
Its even moments are
\begin{align}
    \mu_{2n}
    &=
    \int_0^\infty x^{2n}e^{-x}\,\dd x
    \nonumber\\
    &=\Gamma(2n+1)=(2n)!.
\end{align}
Using Stirling's approximation once more,
\begin{equation}
    \mu_{2n}^{1/(2n)}\sim\frac{2n}{e}.
\end{equation}
The Carleman series now behaves like the harmonic
series,
\begin{equation}
    \sum_{n=1}^\infty\frac1n,
\end{equation}
which also diverges. Thus, the exponential measure
is determinate.

\paragraph{The lognormal measure.}

For the lognormal distribution, we established that
\begin{equation}
    \mu_n=e^{n^2/2}.
\end{equation}
It follows that
\begin{equation}
    \mu_{2n}=e^{2n^2},
    \qquad
    \mu_{2n}^{1/(2n)}=e^n.
\end{equation}
The corresponding Carleman series is therefore
\begin{equation}
    \sum_{n=1}^\infty e^{-n},
\end{equation}
which converges. Carleman's sufficient condition for determinacy is
not satisfied in this case. Of course, we already
know from our explicit construction that the
lognormal moment problem is indeterminate.

\end{workedexample}
\noindent
It is important not to misinterpret Carleman's condition.
Divergence of the series guarantees determinacy, but
convergence does not, by itself, establish indeterminacy. In the lognormal example, indeterminacy was established by constructing an explicit family of distinct
representing measures, not simply by observing that the Carleman series converges.

\subsubsection{Moment growth and complex-time analyticity}

There is another way of understanding the moment
problem that is particularly natural from the
perspective of quantum dynamics.
Given a probability measure $\mu$, define its \textbf{characteristic function}
\begin{equation}
    C(t)=\int_{\R}e^{ixt}\,\dd\mu(x).
    \label{eq:characteristic_function}
\end{equation}
For a spectral measure associated with a quantum
state or operator, this function is the corresponding
autocorrelation function, with our chosen convention
for the sign of the time evolution.
If the measure possesses moments of all orders,
we may differentiate under the integral sign to obtain
\begin{equation}
    C^{(n)}(t)
    =
    \int_{\R}(ix)^ne^{ixt}\,\dd\mu(x).
\end{equation}
In particular,
\begin{equation}
    C^{(n)}(0)=i^n\mu_n.
    \label{eq:moments_correlation_derivatives}
\end{equation}
The moments are therefore precisely the short-time
derivatives of the characteristic function, up to
powers of $i$.
At this point, you might be tempted into concluding that complete knowledge
of the moments allows us to reconstruct the function
through its Taylor expansion,
\begin{equation}
    C(t)\stackrel{?}{=}
    \sum_{n=0}^\infty
    \frac{(it)^n}{n!}\mu_n.
    \label{eq:formal_correlation_Taylor}
\end{equation}
There is, however, a fundamental distinction between
a function being infinitely differentiable and being
analytic. The existence of derivatives of all orders
does not imply that the corresponding Taylor series
converges to the function! The lognormal measure is a particularly clear
illustration of this fact. Its formal Taylor series is
\begin{equation}
    \sum_{n=0}^\infty
    \frac{(it)^n}{n!}e^{n^2/2}.
\end{equation}
By the Cauchy--Hadamard formula, the radius of
convergence $\mathcal R$ satisfies
\begin{equation}
    \frac1{\mathcal R}
    =
    \limsup_{n\to\infty}
    \left(\frac{e^{n^2/2}}{n!}\right)^{1/n}.
\end{equation}
Using Stirling's approximation,
\begin{equation}
    \left(\frac{e^{n^2/2}}{n!}\right)^{1/n}
    \sim\frac{e^{n/2+1}}{n}
    \longrightarrow\infty.
\end{equation}
Consequently, the formal Taylor series has zero
radius of convergence.
Moreover, all the deformed lognormal measures constructed
above give rise to characteristic functions with exactly
the same derivatives at $t=0$. Nevertheless, these
characteristic functions cannot be identical, since
the Fourier transform uniquely determines a finite
measure. To put it another way; two distinct correlation functions may have identical
short-time derivatives to every order!

\paragraph{Exponential moments and analyticity.}

Let's now identify a sufficient condition that
excludes this possibility.
Suppose that the measure possesses a finite exponential
moment,
\begin{equation}
    \int_{\R}e^{s|x|}\,\dd\mu(x)<\infty
    \qquad \text{for some }s>0.
    \label{eq:exponential_moment_condition}
\end{equation}
Consider a complex time variable $z=t+i\tau$.
The magnitude of the Fourier factor is
\begin{equation}
    |e^{ixz}|=e^{-x\tau}
    \leq e^{|x||\tau|}.
\end{equation}
It follows from \eqref{eq:exponential_moment_condition}
that the integral
\begin{equation}
    C(z)=\int_{\R}e^{ixz}\,\dd\mu(x)
\end{equation}
is absolutely convergent whenever $|\tau|<s$. On compact subsets of this strip, the exponential
moment also provides an integrable dominating
function for the derivatives of the integrand.
As a result, $C(z)$ is analytic in the strip
\begin{equation}
    |\operatorname{Im}z|<s.
    \label{eq:correlation_analyticity_strip}
\end{equation}
The Taylor series about the origin therefore
converges to $C(z)$ at least within the disk $|z|<s$.
The identity theorem for analytic functions then
implies that this local information uniquely determines
the analytic continuation throughout the connected
strip. In fact, the exponential moment condition also implies
Carleman's condition. To see this, observe that
\begin{equation}
    e^{s|x|}\geq
    \frac{s^{2n}|x|^{2n}}{(2n)!}.
\end{equation}
Integrating with respect to $\mu$ gives
\begin{equation}
    \mu_{2n}\leq
    \frac{(2n)!}{s^{2n}}
    \int_{\R}e^{s|x|}\,\dd\mu(x).
\end{equation}
Defining the finite constant
\begin{equation}
    A_s=\int_{\R}e^{s|x|}\,\dd\mu(x),
\end{equation}
we obtain
\begin{equation}
    \mu_{2n}^{-1/(2n)}
    \geq
    \frac{s}{A_s^{1/(2n)}[(2n)!]^{1/(2n)}}.
\end{equation}
The right-hand side behaves asymptotically as
$es/(2n)$. Its sum therefore diverges, establishing
Carleman's condition. This establishes a direct relationship between three mathematical properties:
\begin{equation}
    \text{Finite exponential moment}
    \quad\Longrightarrow\quad
    \begin{cases}
        \text{Complex-time analyticity},\\
        \text{Moment determinacy}.
    \end{cases}
\end{equation}
This connection will become particularly relevant
in Lecture III, when we examine how the high-frequency
decay of spectral measures is related to the asymptotic
growth of their recurrence coefficients. For now, the important lesson is that reconstructing a correlation function from its short-time derivatives
requires more than the mere existence of those
derivatives. The growth of the moments and the analytic
properties of the correlation function are essential
parts of the problem.

\subsection{Jacobi matrices and the spectral theorem}
\label{sec:Jacobi_spectral_theory}

Up to now, we have approached the inverse problem primarily through the moments of the measure. We will
now develop a complementary approach based on the
spectral theory of linear operators. The connection between these two approaches is
provided by the three-term recurrence relation.
Recall that orthonormal polynomials satisfy
\begin{equation}
    xp_n(x)
    =
    b_{n+1}p_{n+1}(x)
    +a_np_n(x)+b_np_{n-1}(x).
    \label{eq:spectral_three_term_recurrence}
\end{equation}
Although we originally derived this expression as
a relation between polynomials, there is another
natural way of interpreting it. The left-hand side
represents the action of the multiplication operator
$\mathsf X$ on the polynomial $p_n$, while the
right-hand side expresses the resulting vector in
the orthonormal polynomial basis.
The recurrence relation can therefore be regarded
as the matrix representation of a linear operator.
The neat thing is that this, rather benign, observation will allow us to bring the whole
mathematical machinery of spectral theory to bear on the theory of orthogonal polynomials.

\subsubsection{The multiplication operator and its
matrix representation}

Let $\mu$ be a positive probability measure on the
real line and consider the associated Hilbert space
\begin{equation}
    \mathscr H_\mu=L^2(\R,\dd\mu).
\end{equation}
Its elements are square-integrable functions, with
inner product
\begin{equation}
    \ip{f}{g}_\mu
    =
    \int_{\R}\overline{f(x)}g(x)\,\dd\mu(x).
\end{equation}
We define the multiplication operator by
\begin{equation}
    (\mathsf Xf)(x)=xf(x).
\end{equation}
An important point, which is easily overlooked in
infinite-dimensional Hilbert spaces, is that $\mathsf X$
need not be defined on every element of $\mathscr H_\mu$.
Indeed, although $f(x)$ may be square-integrable with
respect to $\mu$, the function $xf(x)$ need not be.
The natural domain of the multiplication operator is
therefore
\begin{equation}
    \mathscr D(\mathsf X)
    =
    \left\{
        f\in L^2(\mu):
        \int_{\R}x^2|f(x)|^2\,\dd\mu(x)<\infty
    \right\}.
    \label{eq:multiplication_operator_domain}
\end{equation}
On this maximal domain, multiplication by the real
variable $x$ defines a self-adjoint operator. If the measure has compact support, the operator
is bounded. For example, if
$\operatorname{supp}\mu\subseteq[-R,R]$, then
\begin{align}
    \|\mathsf Xf\|_\mu^2
    &=
    \int_{\R}x^2|f(x)|^2\,\dd\mu(x)
    \nonumber\\
    &\leq R^2\|f\|_\mu^2.
\end{align}
Consequently,
\begin{equation}
    \|\mathsf X\|\leq R.
\end{equation}
For a measure with unbounded support, however,
$\mathsf X$ is generally unbounded, and its domain
becomes an essential part of its definition. Since we assume that all the moments of the measure
exist, every polynomial belongs to
$\mathscr D(\mathsf X)$. The action of the operator
on the orthonormal polynomial vectors is
\begin{equation}
    \mathsf X\opket{p_n}
    =
    b_{n+1}\opket{p_{n+1}}
    +a_n\opket{p_n}
    +b_n\opket{p_{n-1}}.
\end{equation}
Taking the inner product with $\opbra{p_m}$, we obtain
\begin{align}
    X_{mn}
    &=
    \opmel{p_m}{\mathsf X}{p_n}_\mu
    \nonumber\\
    &=
    b_{n+1}\delta_{m,n+1}
    +a_n\delta_{mn}
    +b_n\delta_{m,n-1}.
\end{align}
The matrix representation of the multiplication operator on the polynomial domain is therefore
tridiagonal,
\begin{equation}
    J=
    \begin{pmatrix}
        a_0&b_1&0&0&\cdots\\
        b_1&a_1&b_2&0&\cdots\\
        0&b_2&a_2&b_3&\ddots\\
        0&0&b_3&a_3&\ddots\\
        \vdots&\vdots&\ddots&\ddots&\ddots
    \end{pmatrix}.
    \label{eq:Jacobi_matrix}
\end{equation}
Such a matrix, with real diagonal entries $a_n$
and strictly positive off-diagonal entries $b_n$,
is known as a \textbf{Jacobi matrix}.\\

\noindent
For a physicist, this matrix has the familiar structure of a one-dimensional \textbf{tight-binding
Hamiltonian}. The coefficients $a_n$ play the role
of on-site potentials, while the coefficients $b_n$
describe nearest-neighbour hopping coefficients. The point of the present construction is that
this tridiagonal structure is not imposed as a
physical assumption. It emerges directly from the
orthogonality properties of the polynomial basis.

\subsubsection{The polynomial representation and sequence space}

We are noew in a position to make the correspondence between the
multiplication operator and the Jacobi matrix more precise. Toward that end, we introduce the Hilbert space of square-summable
sequences,
\begin{equation}
    \ell^2(\mathbb N_0)
    =
    \left\{
        \bm c=(c_0,c_1,\ldots):
        \sum_{n=0}^\infty|c_n|^2<\infty
    \right\},
\end{equation}
with its canonical orthonormal basis
\begin{equation}
    \opket{e_0},\opket{e_1},
    \opket{e_2},\ldots.
\end{equation}
We can also define a linear map $U$ by its action on these
basis vectors,
\begin{equation}
    U\opket{e_n}=\opket{p_n}.
    \label{eq:Jacobi_unitary_map}
\end{equation}
Initially, this map is defined on finite linear combinations of the basis vectors. Consider an arbitrary finite sequence
\begin{equation}
    \opket{v}=\sum_{n=0}^{N}c_n\opket{e_n}.
\end{equation}
Its image under $U$ is the polynomial
\begin{equation}
    U\opket{v}
    =\sum_{n=0}^{N}c_n\opket{p_n}.
\end{equation}
Using orthonormality, we obtain
\begin{align}
    \|Uv\|_\mu^2
    &=
    \sum_{m,n=0}^{N}
    \bar c_m c_n\ip{p_m}{p_n}_\mu
    \nonumber\\
    &=\sum_{n=0}^{N}|c_n|^2
    \nonumber\\
    &=\|v\|_{\ell^2}^2.
\end{align}
The map $U$ therefore preserves norms and extends
uniquely to an isometry from $\ell^2(\mathbb N_0)$
into $L^2(\mu)$. Its range is the closed polynomial subspace
\begin{equation}
    \mathscr H_{\rm pol}
    =
    \overline{\operatorname{span}
    \{p_0,p_1,p_2,\ldots\}}^{\,L^2(\mu)}.
\end{equation}
If the orthogonal polynomials are complete in
$L^2(\mu)$, then
\begin{equation}
    \mathscr H_{\rm pol}=L^2(\mu),
\end{equation}
and $U$ is unitary. Note that  completeness is an additional
property, rather than an automatic consequence of
orthogonality. The lognormal example discussed in
the previous section explicitly demonstrates that
$\mathscr H_{\rm pol}$ can be a proper subspace of $L^2(\mu)$.
Let's now examine how the operators transform
under $U$. On the canonical basis of sequence space, the Jacobi matrix acts as
\begin{equation}
    J\opket{e_n}
    =
    b_{n+1}\opket{e_{n+1}}
    +a_n\opket{e_n}
    +b_n\opket{e_{n-1}}.
\end{equation}
Applying $U$, we find
\begin{align}
    UJ\opket{e_n}
    &=
    b_{n+1}\opket{p_{n+1}}
    +a_n\opket{p_n}
    +b_n\opket{p_{n-1}}
    \nonumber\\
    &=\mathsf X\opket{p_n}
    \nonumber\\
    &=\mathsf XU\opket{e_n}.
\end{align}
Thus,
\begin{equation}
    UJ=\mathsf XU
\end{equation}
on the finite-sequence domain. If the polynomials are complete, we can use the unitary map $U$ to define a self-adjoint realisation
of the Jacobi matrix by
\begin{equation}
    J=U^{-1}\mathsf XU,
    \qquad
    \mathscr D(J)=U^{-1}\mathscr D(\mathsf X).
    \label{eq:Jacobi_unitary_equivalence}
\end{equation}
This is more than a formal similarity transformation.
With the appropriate operator domains, it establishes
a unitary equivalence between an operator acting on
a space of functions and an operator acting on a
space of sequences.\\

\noindent
The recurrence coefficients provide precisely the bridge
between these two representations.
As we will see shortly, the distinction between
the formal infinite matrix and its self-adjoint realisation is closely related to the distinction
between determinate and indeterminate moment
problems.

\subsubsection{Finite Jacobi matrices and polynomial zeros}

Before considering the spectral theory of the
infinite-dimensional Jacobi operator, it will be useful to build some intuition on its finite-dimensional truncations. Define the projection onto the first $N$ sequence-space basis vectors,
\begin{equation}
    \Pi_N^{(J)}
    =
    \sum_{n=0}^{N-1}
    \opket{e_n}\opbra{e_n}.
\end{equation}
The compression of the Jacobi matrix to this
subspace is represented by the $N\times N$ matrix
\begin{equation}
    J_N=
    \begin{pmatrix}
        a_0&b_1&0&\cdots&0\\
        b_1&a_1&b_2&\ddots&\vdots\\
        0&b_2&a_2&\ddots&0\\
        \vdots&\ddots&\ddots&\ddots&b_{N-1}\\
        0&\cdots&0&b_{N-1}&a_{N-1}
    \end{pmatrix}.
    \label{eq:finite_Jacobi_matrix}
\end{equation}
There is a remarkably simple relationship between
this finite matrix and the orthogonal polynomial
of degree $N$. To see this, let
\begin{equation}
    Q_N(z)=\det(zI_N-J_N)
\end{equation}
denote the characteristic polynomial of $J_N$. For $N=1$, we have
\begin{equation}
    Q_1(z)=z-a_0.
\end{equation}
For $N=2$,
\begin{align}
    Q_2(z)
    &=
    \begin{vmatrix}
        z-a_0&-b_1\\
        -b_1&z-a_1
    \end{vmatrix}
    \nonumber\\
    &=(z-a_1)(z-a_0)-b_1^2.
\end{align}
Introducing the convention $Q_0(z)=1$, we may
rewrite this as
\begin{equation}
    Q_2(z)=(z-a_1)Q_1(z)-b_1^2Q_0(z).
\end{equation}
The same structure persists at the next degree where
\begin{align}
    Q_3(z)
    &=
    \begin{vmatrix}
        z-a_0&-b_1&0\\
        -b_1&z-a_1&-b_2\\
        0&-b_2&z-a_2
    \end{vmatrix}
    \nonumber\\
    &=(z-a_2)Q_2(z)-b_2^2Q_1(z).
\end{align}
More generally, expansion of the tridiagonal determinant along its final row gives
\begin{equation}
    Q_{N+1}(z)
    =(z-a_N)Q_N(z)-b_N^2Q_{N-1}(z).
    \label{eq:characteristic_polynomial_recurrence}
\end{equation}
Now let's compare this expression with the, by now familiar, three-term recurrence relation for the monic orthogonal
polynomials,
\begin{equation}
    P_{N+1}(z)
    =(z-a_N)P_N(z)-b_N^2P_{N-1}(z).
\end{equation}
The two recurrences are identical, and their
initial conditions also agree,
\begin{equation}
    P_0(z)=Q_0(z)=1,
    \qquad
    P_1(z)=Q_1(z)=z-a_0.
\end{equation}
It follows by induction that
\begin{equation}
    \boxed{
        P_N(z)=\det(zI_N-J_N).
    }
    \label{eq:OP_Jacobi_characteristic}
\end{equation}
This fact that the zeros of the
polynomial $P_N$ are precisely the eigenvalues of the finite Jacobi matrix $J_N$ is one of the central results of the spectral
theory of orthogonal polynomials.
Several results that we established in Lecture I
now acquire simple spectral interpretations.

\paragraph{Reality of the zeros.}

Since $J_N$ is a real symmetric matrix, it is
Hermitian and all its eigenvalues are real.
Equation~\eqref{eq:OP_Jacobi_characteristic}
therefore immediately implies that all the zeros
of $P_N$ are real.

\paragraph{Simplicity of the zeros.}

To understand why the eigenvalues are nondegenerate,
consider the eigenvalue equation
\begin{equation}
    J_N\opket{v}=x\opket{v},
    \qquad
    \opket{v}=\sum_{n=0}^{N-1}v_n\opket{e_n}.
\end{equation}
The components of the eigenvector satisfy
\begin{equation}
    b_{n+1}v_{n+1}
    =(x-a_n)v_n-b_nv_{n-1},
\end{equation}
with the appropriate boundary conditions at $n=0$ and $n=N-1$.
In particular, the first component equation gives
\begin{equation}
    v_1=\frac{x-a_0}{b_1}v_0.
\end{equation}
Once $v_0$ is specified, the next component is
determined, and the recurrence then determines all
the remaining components. If $v_0=0$, the recurrence forces $v_1=0$,
then $v_2=0$, and so forth. The resulting vector
would be identically zero. Thus, every nonzero eigenvector has a nonzero first component, and the entire eigenvector is determined by that component, up to normalisation. Each eigenspace is therefore one-dimensional.
Since $J_N$ is Hermitian, its eigenvalues are
simple. The zeros of $P_N$ are consequently
simple as well.

\paragraph{Interlacing of the zeros.}

The matrix $J_N$ is a principal submatrix of
$J_{N+1}$. The Cauchy interlacing theorem for
Hermitian matrices therefore implies
\begin{equation}
    x_j^{(N+1)}
    \leq x_j^{(N)}
    \leq x_{j+1}^{(N+1)},
    \qquad j=1,\ldots,N,
\end{equation}
where the eigenvalues are ordered increasingly. We have already established in Lecture I that consecutive orthogonal polynomials cannot share a common zero. Thus equality cannot occur, and we recover the strict interlacing property,
\begin{equation}
    x_j^{(N+1)}
    <x_j^{(N)}
    <x_{j+1}^{(N+1)}.
\end{equation}

\paragraph{Location of the zeros.}

There is also a spectral interpretation of the
fact that the zeros lie within the convex hull of the support of the measure. Suppose that
$\operatorname{supp}\mu\subseteq[a,b]$.
For any normalised polynomial $Q$ of degree less
than $N$, we have
\begin{equation}
    a\leq
    \opmel{Q}{\mathsf X}{Q}_\mu
    =
    \int_{\R}x|Q(x)|^2\,\dd\mu(x)
    \leq b.
\end{equation}
The inequalities are strict for a nonzero polynomial when the measure has infinite support.
The eigenvalues of $J_N$, being Rayleigh quotients
of the compressed multiplication operator, must
therefore lie in $(a,b)$.\\

\noindent
We have thus recovered, from the spectral theory
of Hermitian matrices, the principal results
concerning polynomial zeros that we established in Lecture I using real analysis and polynomial
algebra. This is an excellent illustration of the value
of reformulating a mathematical problem in a
different language; statements that required nontrivial polynomial arguments in one formulation become familiar linear algebraic results in another.

\begin{workedexample}{Constant recurrence coefficients and
Chebyshev polynomials}

Consider the particularly simple recurrence
coefficients
\begin{equation}
    a_n=0,\qquad b_n=b>0.
\end{equation}
The associated Jacobi matrix describes a uniform
semi-infinite nearest-neighbour chain. The monic recurrence relation becomes
\begin{equation}
    P_{n+1}(x)=xP_n(x)-b^2P_{n-1}(x),
    \label{eq:constant_Jacobi_recurrence}
\end{equation}
with initial conditions $P_0(x)=1$ and $P_1(x)=x$.

Iterating the recurrence gives
\begin{align}
    P_0(x)&=1,\\
    P_1(x)&=x,\\
    P_2(x)&=x^2-b^2,\\
    P_3(x)&=x^3-2b^2x,\\
    P_4(x)&=x^4-3b^2x^2+b^4.
\end{align}

Although we could continue this procedure
indefinitely, the constant coefficients allow us
to solve the recurrence exactly.

Introduce the variable $\theta$ through
\begin{equation}
    x=2b\cos\theta,
\end{equation}
and write
\begin{equation}
    P_n(2b\cos\theta)=b^nQ_n(\theta).
\end{equation}
Substituting into
\eqref{eq:constant_Jacobi_recurrence} and dividing
by $b^{n+1}$, we obtain
\begin{equation}
    Q_{n+1}(\theta)
    =2\cos\theta\,Q_n(\theta)-Q_{n-1}(\theta).
\end{equation}
The corresponding initial conditions are
\begin{equation}
    Q_0(\theta)=1,
    \qquad Q_1(\theta)=2\cos\theta.
\end{equation}
Recall the trigonometric identity
\begin{equation}
    \sin((n+2)\theta)
    =
    2\cos\theta\sin((n+1)\theta)
    -\sin(n\theta).
\end{equation}
Dividing by $\sin\theta$, we recognise the solution
of our recurrence,
\begin{equation}
    Q_n(\theta)
    =
    \frac{\sin((n+1)\theta)}{\sin\theta}.
\end{equation}
These are the \textbf{Chebyshev polynomials} of the second
kind, defined by
\begin{equation}
    U_n(\cos\theta)
    =
    \frac{\sin((n+1)\theta)}{\sin\theta}.
\end{equation}
Consequently,
\begin{equation}
    P_n(x)=b^nU_n\left(\frac{x}{2b}\right).
    \label{eq:constant_Jacobi_Chebyshev}
\end{equation}
To determine the zeros of $P_n$, we require
\begin{equation}
    \sin((n+1)\theta)=0,
    \qquad 0<\theta<\pi.
\end{equation}
The admissible solutions are
\begin{equation}
    \theta_k=\frac{k\pi}{n+1},
    \qquad k=1,\ldots,n.
\end{equation}
The zeros are therefore
\begin{equation}
    x_k^{(n)}
    =2b\cos\left(\frac{k\pi}{n+1}\right),
    \qquad k=1,\ldots,n.
    \label{eq:constant_Jacobi_eigenvalues}
\end{equation}
By \eqref{eq:OP_Jacobi_characteristic}, these are
also precisely the eigenvalues of the finite
uniform Jacobi matrix.
In other words, solving the polynomial recurrence
has simultaneously diagonalised the finite uniform
tight-binding chain.
We have not yet determined the orthogonality
measure of these polynomials. In the next section,
we will reconstruct it directly from the recurrence
coefficients using the resolvent of the infinite
Jacobi operator.

\end{workedexample}

\subsubsection{Spectral measures and the spectral theorem}

We have seen that a measure gives rise to a multiplication operator whose matrix representation
in the polynomial basis is tridiagonal. Let's now reverse this construction. Suppose
that we are given a Jacobi matrix with recurrence
coefficients
\begin{equation}
    a_n\in\R,\qquad b_n>0,
\end{equation}
and that an appropriate self-adjoint realisation
of this matrix has been specified.
Can we recover the corresponding orthogonality measure directly from the spectral properties
of this operator?\\

\noindent
To answer this question, recall the spectral
decomposition of a finite-dimensional Hermitian
operator,
\begin{equation}
    J=\sum_j x_j\opket{v_j}\opbra{v_j},
\end{equation}
where the eigenvectors form an orthonormal basis.
For any function $f$ defined on its spectrum,
the corresponding function of the operator is
\begin{equation}
    f(J)=
    \sum_j f(x_j)\opket{v_j}\opbra{v_j}.
\end{equation}
Given a normalised reference vector $\opket{e_0}$,
the expectation value of $f(J)$ is therefore
\begin{equation}
    \opmel{e_0}{f(J)}{e_0}
    =
    \sum_j f(x_j)
    |\ip{e_0}{v_j}|^2.
\end{equation}
This expression may be thought of as an integral against the discrete probability measure
\begin{equation}
    \dd\mu(x)
    =
    \sum_j|\opbraket{e_0}{v_j}|^2
    \delta(x-x_j)\,\dd x.
\end{equation}
Notice that this measure depends not only on
the eigenvalues of $J$, but also on the choice
of reference vector. Different reference vectors
generally assign different weights to the same eigenvalues.
The \textbf{spectral theorem} generalises this construction
to self-adjoint operators on infinite-dimensional Hilbert spaces. In this setting, the discrete sum is replaced
by an operator-valued integral,
\begin{equation}
    J=\int_{\R}x\,\dd E_J(x),
\end{equation}
where $E_J$ is the projection-valued spectral
measure associated with $J$.
For every Borel set $B\subseteq\R$, the operator
$E_J(B)$ projects onto the spectral subspace
associated with $B$. We can therefore define
a scalar measure by
\begin{equation}
    \mu(B)=\opmel{e_0}{E_J(B)}{e_0}.
    \label{eq:scalar_spectral_measure}
\end{equation}
Since $E_J(B)$ is an orthogonal projection,
\begin{equation}
    \mu(B)=\|E_J(B)e_0\|^2\geq0.
\end{equation}
Moreover,
\begin{equation}
    \mu(\R)
    =\opmel{e_0}{I}{e_0}=1.
\end{equation}
Thus, the scalar spectral measure is a positive
probability measure. The functional calculus associated with the spectral
theorem gives
\begin{equation}
    f(J)=\int_{\R}f(x)\,\dd E_J(x),
\end{equation}
with appropriate domain qualifications for
unbounded functions $f$. Taking the matrix element
with respect to $\opket{e_0}$, we obtain
\begin{equation}
    \boxed{
        \opmel{e_0}{f(J)}{e_0}
        =
        \int_{\R}f(x)\,\dd\mu(x).
    }
    \label{eq:spectral_functional_calculus}
\end{equation}
In particular, choosing $f(x)=x^n$ gives
\begin{equation}
    \mu_n=\opmel{e_0}{J^n}{e_0}.
    \label{eq:Jacobi_spectral_moments}
\end{equation}
For a Jacobi operator, $\opket{e_0}$ belongs to
the domain of every power of $J$, since successive
applications of $J$ produce finite sequences. The corresponding spectral moments therefore
exist to every order. If we choose instead $f(x)=e^{ixt}$, we obtain
\begin{equation}
    \opmel{e_0}{e^{itJ}}{e_0}
    =
    \int_{\R}e^{ixt}\,\dd\mu(x).
\end{equation}
The characteristic function of the spectral measure is therefore precisely the return amplitude
of the reference vector under the unitary evolution generated by $J$.
The moments, correlation function and spectral measure are therefore different manifestations of the same operator-theoretic structure.

\subsubsection{Orthogonal polynomials as functions of the
Jacobi operator}

The spectral construction above allows us to establish
a particularly useful identity relating the orthogonal
polynomials directly to the Jacobi basis. Starting from the recurrence coefficients
$\{a_n,b_n\}$, we can define the polynomials recursively by
\begin{equation}
    p_{n+1}(x)
    =
    \frac{1}{b_{n+1}}
    \left[(x-a_n)p_n(x)-b_np_{n-1}(x)\right],
\end{equation}
with
\begin{equation}
    p_0(x)=1,\qquad p_{-1}(x)=0.
\end{equation}
Note that at this stage, we have defined the polynomials
algebraically through their recurrence relation, and without assuming any orthogonality measure.
Since $p_n(x)$ is a polynomial, we can replace its argument by the Jacobi operator $J$ and
consider the vector
\begin{equation}
    p_n(J)\opket{e_0}.
\end{equation}
For $n=0$, this gives $p_0(J)\opket{e_0}=\opket{e_0}$.
For $n=1$, the recurrence relation gives
\begin{equation}
    p_1(x)=\frac{x-a_0}{b_1}.
\end{equation}
Consequently,
\begin{align}
    p_1(J)\opket{e_0}
    &=
    \frac{1}{b_1}(J-a_0I)\opket{e_0}
    \nonumber\\
    &=
    \frac{1}{b_1}
    \left(
        a_0\opket{e_0}
        +b_1\opket{e_1}
        -a_0\opket{e_0}
    \right)
    \nonumber\\
    &=\opket{e_1}.
\end{align}
Suppose now, inductively, that
\begin{equation}
    p_n(J)\opket{e_0}=\opket{e_n},
    \qquad
    p_{n-1}(J)\opket{e_0}=\opket{e_{n-1}}.
\end{equation}
Replacing $x$ by $J$ in the recurrence relation
and acting on $\opket{e_0}$, we find
\begin{align}
    b_{n+1}p_{n+1}(J)\opket{e_0}
    &=
    (J-a_nI)p_n(J)\opket{e_0}
    \nonumber\\
    &\quad-b_np_{n-1}(J)\opket{e_0}
    \nonumber\\
    &=
    (J-a_nI)\opket{e_n}
    -b_n\opket{e_{n-1}}
    \nonumber\\
    &=b_{n+1}\opket{e_{n+1}}.
\end{align}
Dividing by $b_{n+1}$ completes the induction,
\begin{equation}
        p_n(J)\opket{e_0}=\opket{e_n},
        \qquad n=0,1,2,\ldots.
    \label{eq:polynomial_Jacobi_vectors}
\end{equation}
There are several important consequences of this
identity. First, every basis vector $\opket{e_n}$ can be
obtained by applying a polynomial in $J$ to the
single reference vector $\opket{e_0}$. Hence,
\begin{equation}
    \overline{\operatorname{span}
    \{\opket{e_0},J\opket{e_0},
    J^2\opket{e_0},\ldots\}}
    =
    \ell^2(\mathbb N_0).
\end{equation}
The vector $\opket{e_0}$ is therefore cyclic for
the Jacobi operator.
Second, applying the spectral theorem, we find
\begin{align}
    \int_{\R}p_n(x)p_m(x)\,\dd\mu(x)
    &=
    \opmel{e_0}{p_n(J)p_m(J)}{e_0}
    \nonumber\\
    &=
    \ip{e_n}{e_m}
    \nonumber\\
    &=\delta_{nm}.
\end{align}
The polynomials defined purely algebraically through their recurrence relation have now become orthonormal polynomials with respect to the spectral measure of $J$.\\

\noindent
This provides an operator-theoretic explanation
of Favard's theorem. Rather than beginning with
a positive measure and constructing the
recurrence coefficients, we may begin with an
admissible recurrence sequence, choose a
self-adjoint realisation of the associated
Jacobi operator, and obtain the orthogonality measure from its spectral resolution. For quantum complexity theorists,
\eqref{eq:polynomial_Jacobi_vectors} should have
a familiar interpretation. It is precisely the
mathematical structure underlying the construction
of Krylov vectors as orthogonalised powers of
the generator acting on an initial state or operator. In the present context, however, we have derived
this structure without making reference to any
particular quantum system.

\subsubsection{Self-adjointness and the uniqueness of the
spectral measure}
\label{sec:Jacobi_self_adjointness}

There is one important mathematical subtlety in
the preceding argument that we have so far postponed. We have frequently referred to the Jacobi matrix as a self-adjoint operator. However, an infinite
real symmetric matrix does not, by itself, specify a self-adjoint operator. In finite-dimensional quantum mechanics, a
Hermitian matrix defines a self-adjoint operator
on the entire Hilbert space. In infinite dimensions, the situation is more delicate because the domain of an operator forms part
of its definition.

\paragraph{Symmetric versus self-adjoint operators.}

Recall that a densely defined operator $\mathsf A$ is
symmetric if
\begin{equation}
    \ip{f}{\mathsf Ag}
    =
    \ip{\mathsf Af}{g}
    \qquad
    \text{for every }f,g\in\mathscr D(\mathsf A).
\end{equation}
Self-adjointness requires the stronger condition
\begin{equation}
    \mathsf A=\mathsf A^\dagger,
    \qquad
    \mathscr D(\mathsf A)=\mathscr D(\mathsf A^\dagger).
\end{equation}
The distinction is not merely technical. Self-adjointness is what permits us to apply
the spectral theorem and, through Stone's theorem, associate a strongly continuous unitary time
evolution with the operator. A symmetric operator may admit more than one
self-adjoint extension, in which case its formal
expression does not uniquely determine its
spectral properties or the corresponding unitary
dynamics. Now let's examine how this issue arises for Jacobi
matrices.

\paragraph{Minimal and maximal Jacobi operators.}

The formal action of the Jacobi matrix on a
sequence $\bm v$ is
\begin{equation}
    (J\bm v)_n
    =
    b_nv_{n-1}+a_nv_n+b_{n+1}v_{n+1},
    \qquad n\geq0,
    \label{eq:formal_Jacobi_action}
\end{equation}
with the convention $b_0=0$.
A natural initial domain is the space
$c_{00}$ of sequences with finite support. On this domain, the operator is densely defined
and symmetric. Then, let $J_{\min}$ denote the closure of this
initially defined operator. Its adjoint is
the maximal Jacobi operator $J_{\max}$,
whose domain consists of those square-summable
sequences for which the formal expression
\eqref{eq:formal_Jacobi_action} is also
square-summable,
\begin{equation}
    \mathscr D(J_{\max})
    =
    \left\{
        \bm v\in\ell^2(\mathbb N_0):
        J\bm v\in\ell^2(\mathbb N_0)
    \right\}.
\end{equation}
The minimal operator is self-adjoint precisely
when $ J_{\min}=J_{\max}$.
In this case, the original operator on $c_{00}$
is said to be \textbf{essentially self-adjoint}. If essential self-adjointness fails, additional
domain conditions are required to select a self-adjoint extension.
There is a useful analogy with differential
operators in quantum mechanics. The formal
differential expression
\begin{equation}
    -\frac{\dd^2}{\dd x^2}
\end{equation}
does not uniquely specify a Hamiltonian on
a finite interval. Dirichlet, Neumann and
other self-adjoint boundary conditions give
different spectral problems, despite the
differential expression being identical. The corresponding ambiguity for a semi-infinite
Jacobi operator may be interpreted as a choice of boundary condition at infinity.

\paragraph{The discrete boundary form.}

To understand the origin of such a boundary
condition, consider two sequences $\bm u$
and $\bm v$, and form the finite sum
\begin{equation}
    B_N(\bm u,\bm v)
    =
    \sum_{n=0}^{N}
    \left[
        \bar u_n(J\bm v)_n
        -\overline{(J\bm u)_n}v_n
    \right].
\end{equation}
Substituting \eqref{eq:formal_Jacobi_action},
the diagonal terms proportional to $a_n$ cancel.
The remaining terms give
\begin{align}
    B_N(\bm u,\bm v)
    &=
    \sum_{n=0}^{N}
    b_{n+1}
    \left(\bar u_nv_{n+1}
    -\bar u_{n+1}v_n\right)
    \nonumber\\
    &\quad-
    \sum_{n=0}^{N}
    b_n
    \left(\bar u_{n-1}v_n
    -\bar u_nv_{n-1}\right).
\end{align}
The sum telescopes, leaving only the contribution
at the upper boundary,
\begin{equation}
    B_N(\bm u,\bm v)
    =
    b_{N+1}
    \left(
        \bar u_Nv_{N+1}
        -\bar u_{N+1}v_N
    \right).
    \label{eq:Jacobi_discrete_boundary_form}
\end{equation}
This is the discrete analogue of the boundary
term that appears when integrating a differential
operator by parts.\\ 

\noindent
For finite sequences, the right-hand side vanishes
for sufficiently large $N$, establishing the
symmetry of the Jacobi operator on $c_{00}$. For general sequences in the maximal domain,
however, the limiting boundary form need not
vanish automatically. Self-adjoint extensions
are obtained by imposing appropriate conditions
on the asymptotic behaviour of the sequences. The appearance of a boundary form at infinity
is therefore a direct consequence of the nearest-neighbour structure of the Jacobi operator. Notice also the similarity between
\eqref{eq:Jacobi_discrete_boundary_form} and the
telescoping identity used to derive the
Christoffel--Darboux formula in Lecture I.
Both ultimately express the same discrete
integration-by-parts structure.

\paragraph{A sufficient condition for essential
self-adjointness.}

A useful criterion for establishing that no
additional boundary condition is necessary is the Jacobi-operator version of Carleman's
condition \cite{teschl}. Specifically, if
\begin{equation}
    \sum_{n=1}^{\infty}\frac{1}{b_n}=\infty,
    \label{eq:Jacobi_Carleman_condition}
\end{equation}
then the minimal Jacobi operator is essentially
self-adjoint. For completeness though, it is worth understanding
why the divergence of this series is relevant. Suppose that there exists a nonzero square-summable
solution of the formal eigenvalue equation
\begin{equation}
    J\bm v=z\bm v,
    \qquad z\in\mathbb C\setminus\R,
\end{equation}
satisfying the recurrence also at the left
endpoint $n=0$. Then, setting $\bm u=\bm v$ in
\eqref{eq:Jacobi_discrete_boundary_form}, we obtain
\begin{equation}
    (z-\bar z)\sum_{n=0}^{N}|v_n|^2
    =
    b_{N+1}
    \left(
        \bar v_Nv_{N+1}
        -\bar v_{N+1}v_N
    \right).
\end{equation}
Taking absolute values gives
\begin{equation}
    |\operatorname{Im}z|
    \sum_{n=0}^{N}|v_n|^2
    \leq b_{N+1}|v_N||v_{N+1}|.
\end{equation}
Since $\bm v$ is nonzero and square-summable,
the partial sums on the left approach a finite,
strictly positive limit. For sufficiently
large $N$ then, there exists a constant $c>0$ such that
\begin{equation}
    \frac{c}{b_{N+1}}
    \leq |v_N||v_{N+1}|.
\end{equation}
But
\begin{equation}
    |v_N||v_{N+1}|
    \leq\frac12
    \left(|v_N|^2+|v_{N+1}|^2\right).
\end{equation}
Summing over $N$ shows that
\begin{equation}
    \sum_{N}\frac1{b_{N+1}}<\infty.
\end{equation}
This contradicts \eqref{eq:Jacobi_Carleman_condition}.
Hence, under Carleman's condition, there can be no
nonzero square-summable solutions in the deficiency
spaces of the minimal Jacobi operator. The deficiency indices must therefore vanish, which
establishes essential self-adjointness. The condition is particularly transparent for
recurrence coefficients with power-law asymptotics. For example, 
suppose that
\begin{equation}
    b_n\sim\alpha n^\gamma,
    \qquad \alpha>0.
\end{equation}
Then
\begin{equation}
    \sum_{n=1}^\infty\frac1{b_n}
    \sim\frac1\alpha
    \sum_{n=1}^\infty n^{-\gamma}
\end{equation}
in the sense of asymptotic comparison of the summands.
The series diverges whenever $\gamma\leq1$. Evidently, the bounded, square-root-growing and linearly growing recurrence coefficients frequently encountered
in applications all satisfy this sufficient condition for essential self-adjointness. For $\gamma>1$, the criterion is inconclusive in that convergence of the series does not, by itself, establish a failure of essential self-adjointness.

\paragraph{The connection with moment determinacy.}

We are now in a position to understand the
operator-theoretic origin of the indeterminate
moment problem. For a normalised Hamburger moment problem with
positive definite Hankel matrices, the associated minimal Jacobi operator is essentially self-adjoint if and only if the moment problem is determinate
\cite{schmudgen,teschl}. To appreciate the meaning of this statement, suppose that the minimal Jacobi operator admits
several self-adjoint extensions.
All these extensions agree on finite sequences. Consequently, the moments
\begin{equation}
    \mu_n=\opmel{e_0}{J^n}{e_0}
\end{equation}
are the same for every extension since calculating $J^n\opket{e_0}$ requires only finitely many
applications of the formal Jacobi matrix. Nevertheless, the different extensions can
have different spectral measures and different
resolvents. The complete moment sequence can
therefore fail to uniquely determine the spectral
measure.\\

\noindent
More precisely, in the indeterminate Hamburger
case, the self-adjoint extensions in $\ell^2(\mathbb N_0)$ generate a distinguished family of representing measures for which the
polynomials are complete in $L^2(\mu)$. These are commonly referred to as the
$\bm N$\textbf{-extremal measures}. Not every representing
measure of an indeterminate moment problem belongs to this distinguished family.
The indeterminacy of the moment problem is therefore
the spectral manifestation of an ambiguity in the self-adjoint realisation of the underlying
Jacobi operator.\\

\noindent
This observation has a potentially important consequence for quantum dynamics. A complete
sequence of formal recurrence coefficients does
not necessarily specify a unique unitary time evolution. We must also ensure that the
corresponding self-adjoint realisation is unique,
or otherwise supply the additional information needed to select it.

\subsection{Stieltjes transforms and continued fractions}
\label{sec:Stieltjes_continued_fractions}

We have now established a relationship between
orthogonal polynomials and the spectral theory of
Jacobi operators. In particular, we have shown
that the spectral measure associated with the
reference vector $\opket{e_0}$ provides the orthogonality measure for the corresponding polynomial system. However, there remains an important practical
question. Given the recurrence coefficients, and hence the Jacobi matrix, how do we actually
recover the spectral measure?\\

\noindent
One possibility would be to diagonalise the Jacobi
operator explicitly. For a general infinite-dimensional
operator, however, this is unlikely to be a
particularly tractable problem.
We will instead approach the problem indirectly, by introducing a complex-valued function that
contains the complete spectral information associated with the measure. This will provide our first substantial connection
between orthogonal polynomial theory and complex
analysis.

\subsubsection{The Stieltjes transform}

Given a finite positive measure $\mu$ on the real line, its \textbf{Stieltjes transform} is defined by
\begin{equation}
    G(z)=
    \int_{\R}\frac{\dd\mu(x)}{z-x},
    \qquad z\in\mathbb C\setminus\R.
    \label{eq:Stieltjes_transform_definition}
\end{equation}
This function is also commonly referred to as
the Cauchy transform of the measure, although
different conventions concerning the overall sign and normalisation tend to be used in the literature.
To understand the operator-theoretic significance
of this definition, recall the spectral identity
\begin{equation}
    \opmel{e_0}{f(J)}{e_0}
    =
    \int_{\R}f(x)\,\dd\mu(x).
\end{equation}
So if we choose the function
\begin{equation}
    f_z(x)=\frac{1}{z-x},
\end{equation}
we obtain
\begin{equation}
    \boxed{
        G(z)
        =
        \opmel{e_0}{(zI-J)^{-1}}{e_0}
        =
        \int_{\R}\frac{\dd\mu(x)}{z-x}.
    }
    \label{eq:Stieltjes_resolvent}
\end{equation}
The operator
\begin{equation}
    \mathsf G(z)=(zI-J)^{-1}
\end{equation}
is of course just the resolvent of the Jacobi operator. The Stieltjes transform is therefore a particular
diagonal matrix element of the resolvent!\\

\noindent
In physics-speak, $G(z)$
is a local Green's function, evaluated at the first site of the Jacobi chain. For a finite-dimensional Jacobi matrix with
eigenvalues $x_j$ and normalised eigenvectors
$\opket{v_j}$, its spectral representation is
\begin{equation}
    G_N(z)=
    \sum_{j=1}^{N}
    \frac{|\opbraket{e_0}{v_j}|^2}{z-x_j}.
    \label{eq:finite_resolvent_spectral}
\end{equation}
In this case, the Green's function is a rational function with poles at the eigenvalues and 
residues, the corresponding spectral weights. When the spectrum becomes continuous, the
isolated poles may be replaced by a branch cut, and the spectral information is encoded in the discontinuity of the Green's function across that cut. This is precisely the structure that we will now exploit.

\subsubsection{Stieltjes transform as a moment generating function}

Let us first examine the behaviour of $G(z)$ as $|z|\to\infty$. For sufficiently large $|z|$, we may formally expand
\begin{equation}
    \frac1{z-x}
    =
    \frac1z\frac1{1-x/z}
    =
    \sum_{n=0}^\infty\frac{x^n}{z^{n+1}}.
\end{equation}
Substituting into the definition of the Stieltjes
transform suggests the expansion
\begin{align}
    G(z)
    &\sim
    \sum_{n=0}^\infty
    \frac{1}{z^{n+1}}
    \int_{\R}x^n\,\dd\mu(x)
    \nonumber\\
    &=
    \frac{\mu_0}{z}
    +\frac{\mu_1}{z^2}
    +\frac{\mu_2}{z^3}
    +\cdots.
    \label{eq:Stieltjes_moment_expansion}
\end{align}
Evidently, the moment sequence appears directly
in the large-$z$ expansion of the Stieltjes transform. If the measure has compact support, say
$|x|\leq R$, the geometric series converges uniformly on the support whenever $|z|>R$. In this case,
\eqref{eq:Stieltjes_moment_expansion} is a genuinely convergent Laurent series. For an unbounded measure, however, we cannot
assume that the geometric series converges for every point in the support. Nevertheless, the expansion remains valid asymptotically under suitable conditions. To see this, use the finite geometric-series
identity
\begin{equation}
    \frac1{z-x}
    =
    \sum_{n=0}^{M-1}\frac{x^n}{z^{n+1}}
    +\frac{x^M}{z^M(z-x)}.
\end{equation}
Integrating gives the exact relation
\begin{equation}
    G(z)
    =
    \sum_{n=0}^{M-1}\frac{\mu_n}{z^{n+1}}
    +\mathcal R_M(z),
\end{equation}
where
\begin{equation}
    \mathcal R_M(z)
    =
    \frac{1}{z^M}
    \int_{\R}\frac{x^M}{z-x}\,\dd\mu(x).
\end{equation}
Since $x$ is real, $|z-x|\geq|\operatorname{Im}z|$ and
\begin{equation}
    |\mathcal R_M(z)|
    \leq
    \frac{1}{|z|^M|\operatorname{Im}z|}
    \int_{\R}|x|^M\,\dd\mu(x).
\end{equation}
In any sector separated from the real axis,
$|\operatorname{Im}z|$ is bounded below by a positive constant times $|z|$. Hence, $\mathcal R_M(z)=O(|z|^{-M-1})$ as $|z|\to\infty$ in such a sector.
This establishes
\eqref{eq:Stieltjes_moment_expansion} as an asymptotic expansion, even when it does not define a convergent series. The distinction is important. As we learned
in our discussion of the indeterminate moment
problem, distinct measures can possess identical
moments. Their Stieltjes transforms must then
have identical formal asymptotic expansions at infinity, despite being different analytic
functions. Consequently, an asymptotic expansion at infinity does not necessarily determine an analytic function
uniquely.\\

\noindent
In Lecture III, we will encounter a particularly
interesting application of
\eqref{eq:Stieltjes_moment_expansion} when we will see that the
orthogonality conditions of a polynomial are actually encoded in the enhanced asymptotic decay of an associated Cauchy transform.

\subsubsection{Recovering the measure from its Stieltjes
transform}

Having seen how the measure determines the Stieltjes transform, let's now flip the scripts and examine the
inverse relationship. Suppose to this end, that we know the analytic function $G(z)$. How can we recover the measure
$\dd\mu(x)$ from it? Consider approaching the real axis from
the upper half-plane, $z=\omega+i\epsilon$, with $\epsilon>0$. Then
\begin{align}
    G(\omega+i\epsilon)
    &=
    \int_{\R}
    \frac{\dd\mu(x)}{\omega-x+i\epsilon}
    \nonumber\\
    &=
    \int_{\R}
    \frac{\omega-x-i\epsilon}
    {(\omega-x)^2+\epsilon^2}
    \,\dd\mu(x).
\end{align}
Taking the imaginary part, we find
\begin{equation}
    -\frac1\pi
    \operatorname{Im}G(\omega+i\epsilon)
    =
    \int_{\R}
    \frac1\pi
    \frac{\epsilon}{(\omega-x)^2+\epsilon^2}
    \,\dd\mu(x).
    \label{eq:Stieltjes_Poisson_kernel}
\end{equation}
The right-hand side involves the function
\begin{equation}
    P_\epsilon(y)
    :=
    \frac1\pi\frac{\epsilon}{y^2+\epsilon^2},
\end{equation}
known as the \textbf{Poisson kernel} of the upper
half-plane. Its integral is unity,
\begin{equation}
    \int_{\R}P_\epsilon(y)\,\dd y=1,
\end{equation}
and as $\epsilon\to0^+$, it becomes
increasingly concentrated around $y=0$. More precisely,
\begin{equation}
    P_\epsilon(y)\longrightarrow\delta(y)
\end{equation}
in the distributional sense. Suppose first that the measure is absolutely
continuous, with density
\begin{equation}
    \dd\mu(x)=\rho(x)\,\dd x.
\end{equation}
Equation~\eqref{eq:Stieltjes_Poisson_kernel}
then becomes
\begin{equation}
    -\frac1\pi
    \operatorname{Im}G(\omega+i\epsilon)
    =
    \int_{\R}
    P_\epsilon(\omega-x)\rho(x)\,\dd x.
\end{equation}
The right-hand side is a regularised version
of the density, obtained by convolving it
with the Poisson kernel. Taking $\epsilon\to0^+$, we obtain, at
continuity points of a sufficiently regular
density,
\begin{equation}
    \rho(\omega)=
    -\frac1\pi
    \lim_{\epsilon\to0^+}
    \operatorname{Im}G(\omega+i\epsilon).
    \label{eq:Stieltjes_density_inversion}
\end{equation}
This is the density form of the \textbf{Stieltjes
inversion formula}. There is an equivalent way of expressing
this result. Since the measure is real,
\begin{equation}
    G(\bar z)=\overline{G(z)}.
\end{equation}
Introducing the boundary values
\begin{equation}
    G_\pm(\omega)
    :=
    \lim_{\epsilon\to0^+}
    G(\omega\pm i\epsilon),
\end{equation}
we therefore have
\begin{equation}
    G_+(\omega)-G_-(\omega)
    =2i\operatorname{Im}G_+(\omega).
\end{equation}
Consequently,
\begin{equation}
    G_+(\omega)-G_-(\omega)
    =-2\pi i\rho(\omega).
    \label{eq:Stieltjes_jump_relation}
\end{equation}
The density of the measure is therefore encoded in the discontinuity of an analytic function across the real axis.
This observation is worth emphasising because
it provides a natural precursor to the Riemann--Hilbert formulation of orthogonal polynomials that is the subject of Lecture III.\\

\noindent
The pointwise inversion formula
\eqref{eq:Stieltjes_density_inversion} directly recovers the absolutely continuous part of
the measure. However, the Stieltjes transform
contains information about the entire measure,
including its singular components.
To recover the measure of an interval $(a,b)$,
we integrate \eqref{eq:Stieltjes_Poisson_kernel}
over that interval to get
\begin{equation}
    -\frac1\pi\int_a^b
    \operatorname{Im}G(\omega+i\epsilon)\,\dd\omega
    =
    \int_{\R}
    \left[
        \int_a^b P_\epsilon(\omega-x)\,\dd\omega
    \right]\dd\mu(x).
\end{equation}
In the limit $\epsilon\to0^+$, the quantity
in square brackets approaches unity for
$x\in(a,b)$, zero outside $[a,b]$, and
one half at the endpoints. In summary,
\begin{align}
    &-\frac1\pi\lim_{\epsilon\to0^+}
    \int_a^b\operatorname{Im}
    G(\omega+i\epsilon)\,\dd\omega
    \nonumber\\
    &\qquad=
    \mu((a,b))
    +\frac12\mu(\{a\})
    +\frac12\mu(\{b\}).
    \label{eq:Stieltjes_interval_inversion}
\end{align}
If neither endpoint carries a spectral atom, the right-hand side reduces simply to $\mu((a,b))$.
An individual spectral atom can also be recovered directly. Indeed, multiplying the imaginary
part of $G$ by $\epsilon$, we obtain
\begin{equation}
    -\epsilon\operatorname{Im}G(\omega+i\epsilon)
    =
    \int_{\R}
    \frac{\epsilon^2}
    {(\omega-x)^2+\epsilon^2}\,\dd\mu(x).
\end{equation}
The integrand approaches unity at $x=\omega$
and zero elsewhere. Since it is bounded by
unity, dominated convergence gives
\begin{equation}
    \mu(\{\omega\})
    =
    -\lim_{\epsilon\to0^+}
    \epsilon\operatorname{Im}
    G(\omega+i\epsilon).
    \label{eq:Stieltjes_atom}
\end{equation}
The Stieltjes transform then uniquely determines the full spectral measure, not merely its density. We should however distinguish this uniqueness statement from the determinacy of the moment problem. Even when the moment problem is indeterminate,
the Stieltjes transform of a specified representing measure uniquely determines that
measure. What fails in the indeterminate case is the uniqueness of the Stieltjes transform given only its moment expansion at infinity.

\subsubsection{The continued-fraction representation}
\label{sec:Jacobi_continued_fraction}

We now come to a particularly useful property
of the Stieltjes transform. Since the Jacobi
matrix is tridiagonal, its resolvent admits
a continued-fraction representation. This will allow us to reconstruct spectral
measures directly from recurrence coefficients,
without explicitly diagonalising the Jacobi operator.\\

\noindent
We begin this quest by recalling a standard result from block-matrix algebra. Suppose that a matrix $M$ has block form
\begin{equation}
    M=
    \begin{pmatrix}
        A&B\\
        C&D
    \end{pmatrix},
\end{equation}
and that the relevant inverses exist. To calculate the first block column of its
inverse, consider the equation
\begin{equation}
    \begin{pmatrix}
        A&B\\
        C&D
    \end{pmatrix}
    \begin{pmatrix}
        X\\Y
    \end{pmatrix}
    =
    \begin{pmatrix}
        I\\0
    \end{pmatrix}.
\end{equation}
The second block equation gives
\begin{equation}
    CX+DY=0,
\end{equation}
so that
\begin{equation}
    Y=-D^{-1}CX.
\end{equation}
Substituting into the first block equation,
we find
\begin{equation}
    (A-BD^{-1}C)X=I.
\end{equation}
Consequently, the upper-left block of
$M^{-1}$ is
\begin{equation}
    (M^{-1})_{11}
    =(A-BD^{-1}C)^{-1}.
    \label{eq:Schur_complement_identity}
\end{equation}
The expression $A-BD^{-1}C$ is known as the
\textbf{Schur complement} of $D$ in $M$. Now we apply this identity to the Jacobi operator. Separating the first basis vector from the remaining semi-infinite chain,
\begin{equation}
    \ell^2(\mathbb N_0)
    =
    \operatorname{span}\{\opket{e_0}\}
    \oplus
    \overline{\operatorname{span}
    \{\opket{e_1},\opket{e_2},\ldots\}}.
\end{equation}
In this decomposition, the Jacobi operator
takes the block form
\begin{equation}
    J=
    \begin{pmatrix}
        a_0&b_1\opbra{e_1}\\
        b_1\opket{e_1}&J^{(1)}
    \end{pmatrix},
    \label{eq:Jacobi_block_decomposition}
\end{equation}
where $J^{(1)}$ denotes the Jacobi operator obtained by removing the first site,
\begin{equation}
    J^{(1)}=
    \begin{pmatrix}
        a_1&b_2&0&\cdots\\
        b_2&a_2&b_3&\ddots\\
        0&b_3&a_3&\ddots\\
        \vdots&\ddots&\ddots&\ddots
    \end{pmatrix}.
\end{equation}
Here $\opket{e_1}$ is regarded as the first
basis vector of the tail space. We assume the compatible self-adjoint realisation of the tail operator.
The operator whose inverse we wish to calculate is therefore
\begin{equation}
    zI-J=
    \begin{pmatrix}
        z-a_0&-b_1\opbra{e_1}\\
        -b_1\opket{e_1}&zI-J^{(1)}
    \end{pmatrix}.
\end{equation}
Applying \eqref{eq:Schur_complement_identity},
we find
\begin{equation}
    G(z)=
    \frac{1}{
        z-a_0
        -b_1^2
        \opmel{e_1}{(zI-J^{(1)})^{-1}}{e_1}
    }.
\end{equation}
Next, define the Green's function of the tail by
\begin{equation}
    G_1(z)=
    \opmel{e_1}{(zI-J^{(1)})^{-1}}{e_1}.
\end{equation}
Then
\begin{equation}
    G(z)=\frac{1}{z-a_0-b_1^2G_1(z)}.
    \label{eq:first_resolvent_recursion}
\end{equation}
This relation has a natural physical interpretation. The quantity $z-a_0$ is
the inverse Green's function of an isolated first site. Coupling this site to the remainder of the chain introduces the \textbf{self-energy}
\begin{equation}
    \Sigma_0(z)=b_1^2G_1(z).
\end{equation}
The entire effect of the semi-infinite
tail is therefore encoded in a single scalar function. There is, however, nothing special about
the first site. Applying the same argument
to the tail gives
\begin{equation}
    G_1(z)=\frac{1}{z-a_1-b_2^2G_2(z)},
\end{equation}
where $G_2$ is the Green's function
associated with the chain beginning at
site two. More generally, if $J^{(n)}$ is the tail
operator beginning at site $n$, define
\begin{equation}
    G_n(z)=
    \opmel{e_n}{(zI-J^{(n)})^{-1}}{e_n}.
\end{equation}
Then
\begin{equation}
    G_n(z)
    =
    \frac{1}{z-a_n-b_{n+1}^2G_{n+1}(z)}.
    \label{eq:tail_resolvent_recursion}
\end{equation}
Repeated substitution into
\eqref{eq:first_resolvent_recursion}
produces the continued fraction
\begin{equation}
    \boxed{
        G(z)=
        \cfrac{1}{
            z-a_0-
            \cfrac{b_1^2}{
                z-a_1-
                \cfrac{b_2^2}{
                    z-a_2-
                    \cfrac{b_3^2}{\ddots}
                }
            }
        }.
    }
    \label{eq:Jacobi_continued_fraction}
\end{equation}
This is known as a Jacobi continued fraction, or a \textbf{J-fraction}.
For a finite Jacobi matrix, the continued
fraction terminates exactly. For an infinite Jacobi operator, however, the interpretation of the infinite continued fraction requires some care. When the moment problem is determinate, the
continued fractions associated with successive finite principal truncations converge to the
unique Stieltjes transform, locally uniformly away from the real axis.\\

\noindent
In the indeterminate case, the recurrence
\eqref{eq:tail_resolvent_recursion} remains valid for compatible tail operators, but additional information is required to select
the self-adjoint realisation and its resolvent. The unqualified infinite continued fraction should therefore not be assumed to determine
every possible representing measure.
The continued-fraction representation provides a particularly powerful connection between linear algebra and complex analysis. Starting from a sequence of recurrence coefficients, we obtain a complex analytic function whose boundary values determine the spectral measure.

\begin{workedexample}{Reconstructing the semicircle measure}

Cycling back to the uniform Jacobi operator considered in the previous section, for which
\begin{equation}
    a_n=0,\qquad b_n=b>0\,,
\end{equation}
the important simplification in this example is that removing the first site leaves a semi-infinite chain identical to the original one. Since the Jacobi operator is bounded,
there is no ambiguity concerning its
self-adjoint realisation. The tail Green's function therefore coincides
with the original Green's function,
\begin{equation}
    G_1(z)=G(z).
\end{equation}
The resolvent recursion
\eqref{eq:first_resolvent_recursion} consequently closes on itself,
\begin{equation}
    G(z)=\frac{1}{z-b^2G(z)}.
\end{equation}
Multiplying through by the denominator gives
\begin{equation}
    b^2G(z)^2-zG(z)+1=0.
\end{equation}
Solving this quadratic equation, we obtain
\begin{equation}
    G(z)=\frac{z\pm\sqrt{z^2-4b^2}}{2b^2}.
\end{equation}
Which of these two solutions should we choose? Recall that the normalisation of the spectral
measure requires $G(z)\sim\frac1z$ as $z\to\infty$. Choose the branch of the square root that is
analytic away from $[-2b,2b]$ and satisfies
\begin{equation}
    \sqrt{z^2-4b^2}\sim z
    \qquad \text{as }z\to\infty.
\end{equation}
On this branch,
\begin{equation}
    \sqrt{z^2-4b^2}
    =
    z\sqrt{1-\frac{4b^2}{z^2}}
    =
    z-\frac{2b^2}{z}+O(z^{-3}).
\end{equation}
This means that the solution with the plus sign grows linearly
with $z$ and cannot be the Stieltjes transform
of a finite measure. The solution with the minus sign has precisely the required normalisation. Consequently,
\begin{equation}
    G(z)=
    \frac{z-\sqrt{z^2-4b^2}}{2b^2}.
    \label{eq:semicircle_resolvent}
\end{equation}
What about the spectral density?
Well, the Green's function has a branch cut along the interval $[-2b,2b]$. Approaching this interval from the upper
half-plane gives
\begin{equation}
    \sqrt{(\omega+i0^+)^2-4b^2}
    =
    i\sqrt{4b^2-\omega^2},
    \qquad |\omega|<2b.
\end{equation}
Therefore,
\begin{equation}
    G_+(\omega)
    =
    \frac{\omega}{2b^2}
    -\frac{i}{2b^2}\sqrt{4b^2-\omega^2}.
\end{equation}
Using the Stieltjes inversion formula,
we obtain
\begin{equation}
    \rho(\omega)
    =
    \begin{cases}
        \dfrac{1}{2\pi b^2}
        \sqrt{4b^2-\omega^2},
        &|\omega|\leq2b,\\[7pt]
        0,&|\omega|>2b.
    \end{cases}
    \label{eq:semicircle_spectral_density}
\end{equation}
This is the semicircle distribution, already familiar from random matrix theory. We can verify its normalisation directly by computing
\begin{align}
    \int_{\R}\rho(\omega)\,\dd\omega
    &=
    \frac1{2\pi b^2}
    \int_{-2b}^{2b}
    \sqrt{4b^2-\omega^2}\,\dd\omega
    \nonumber\\
    &=1.
\end{align}
The integral is simply the area of a
semicircle of radius $2b$, multiplied by the normalisation factor. The Green's function has no additional poles,
and the absolutely continuous density already
has unit mass. There are therefore no
additional singular contributions to the spectral measure. We can also verify explicitly that this is
the orthogonality measure of the polynomials we constructed earlier.
Under the change of variables
$\omega=2b\cos\theta$, we have
\begin{equation}
    \rho(\omega)|\dd\omega|
    =
    \frac2\pi\sin^2\theta\,\dd\theta.
\end{equation}
Since the monic polynomials are
\begin{equation}
    P_n(\omega)
    =
    b^nU_n\left(\frac{\omega}{2b}\right),
\end{equation}
their squared norms are $h_n=b^{2n}$, as
follows from the constant recurrence coefficient
and $h_0=1$. Thus the orthonormal polynomials are
\begin{equation}
    p_n(\omega)
    =
    U_n\left(\frac{\omega}{2b}\right).
\end{equation}
Their inner products are
\begin{align}
    \ip{p_n}{p_m}_\mu
    &=
    \frac2\pi
    \int_0^\pi
    \frac{\sin((n+1)\theta)}{\sin\theta}
    \frac{\sin((m+1)\theta)}{\sin\theta}
    \sin^2\theta\,\dd\theta
    \nonumber\\
    &=
    \frac2\pi
    \int_0^\pi
    \sin((n+1)\theta)
    \sin((m+1)\theta)\,\dd\theta
    \nonumber\\
    &=\delta_{nm}.
\end{align}
We have therefore reconstructed the orthogonality
measure directly from the recurrence coefficients,
and independently verified that it reproduces
the expected orthogonal polynomial family.

\end{workedexample}

\subsubsection{The moments of the semicircle and Catalan numbers}

There is one further observation that illustrates the
connections between the different mathematical descriptions developed in this lecture. Expanding the semicircle resolvent
\eqref{eq:semicircle_resolvent} at infinity, we find
\begin{equation}
    G(z)
    =
    \frac1z+\frac{b^2}{z^3}
    +\frac{2b^4}{z^5}
    +\frac{5b^6}{z^7}
    +\frac{14b^8}{z^9}+\cdots.
\end{equation}
Comparing this with the moment expansion
\eqref{eq:Stieltjes_moment_expansion}, we identify
\begin{equation}
    \mu_0=1,\qquad
    \mu_2=b^2,\qquad
    \mu_4=2b^4,\qquad
    \mu_6=5b^6,\qquad
    \mu_8=14b^8.
\end{equation}
The integer coefficients appearing in this expansion are the \textbf{Catalan numbers}. To see this directly, we can introduce the generating function
\begin{equation}
    F(u)=\sum_{n=0}^\infty C_nu^n,
\end{equation}
where we write the even moments as
$\mu_{2n}=b^{2n}C_n$. In terms of this function, the resolvent can then
be expressed as
\begin{equation}
    G(z)=\frac1zF\left(\frac{b^2}{z^2}\right).
\end{equation}
Substituting back into the quadratic equation
\begin{equation}
    b^2G(z)^2-zG(z)+1=0,
\end{equation}
and defining $u=b^2/z^2$, we obtain
\begin{equation}
    F(u)=1+uF(u)^2.
\end{equation}
The solution analytic at $u=0$ is
\begin{equation}
    F(u)=\frac{1-\sqrt{1-4u}}{2u},
\end{equation}
which is the generating function of the
Catalan numbers,
\begin{equation}
    C_n=\frac1{n+1}\binom{2n}{n}.
\end{equation}
Consequently,
\begin{equation}
    \mu_{2n}
    =
    \frac{b^{2n}}{n+1}\binom{2n}{n}.
\end{equation}
This result also has a simple combinatorial
interpretation that the moment
\begin{equation}
    \mu_{2n}
    =\opmel{e_0}{J^{2n}}{e_0}
\end{equation}
can be regarded as a sum over all paths on
the semi-infinite Jacobi chain that begin and
end at site zero after $2n$ steps.
Since the diagonal coefficients vanish,
each step moves one site to the left or
right, and the path cannot enter the negative
half-line. Each admissible path carries
the weight $b^{2n}$.
Such paths are known as Dyck paths, and
there are precisely $C_n$ of them.
We have therefore arrived at the same
moment sequence through three different
descriptions; a continuous spectral density, a complex analytic resolvent and a combinatorial counting problem.

\subsubsection{Spectral measures and the density of states}

Before leaving the uniform Jacobi operator, there is one subtle but important distinction that we should make explicit. In the preceding example, we learnt that the spectral measure associated with the first basis vector $\opket{e_0}$ is the
semicircle distribution. You might therefore expect the eigenvalues
of a large finite uniform Jacobi matrix to become distributed according to the semicircle law.
Surprisingly, this is not the case.\\

\noindent
Recall from
\eqref{eq:constant_Jacobi_eigenvalues}
that the eigenvalues of $J_N$ are
\begin{equation}
    x_k=2b\cos\left(\frac{k\pi}{N+1}\right),
    \qquad k=1,\ldots,N.
\end{equation}
Define their normalised counting measure,
\begin{equation}
    \dd\nu_N(x)
    =
    \frac1N\sum_{k=1}^{N}
    \delta(x-x_k)\,\dd x.
    \label{eq:Jacobi_counting_measure}
\end{equation}
For any continuous test function $f$,
\begin{equation}
    \int_{\R}f(x)\,\dd\nu_N(x)
    =
    \frac1N\sum_{k=1}^{N}
    f\left(
        2b\cos\frac{k\pi}{N+1}
    \right).
\end{equation}
As $N\to\infty$, the angles
\begin{equation}
    \theta_k=\frac{k\pi}{N+1}
\end{equation}
become uniformly distributed on $[0,\pi]$.
The sum therefore approaches the integral
\begin{equation}
    \lim_{N\to\infty}
    \int_{\R}f(x)\,\dd\nu_N(x)
    =
    \frac1\pi\int_0^\pi
    f(2b\cos\theta)\,\dd\theta.
\end{equation}
Using the change of variables $ x=2b\cos\theta$, we have
\begin{equation}
    \left|\frac{\dd x}{\dd\theta}\right|
    =
    2b\sin\theta
    =
    \sqrt{4b^2-x^2}\,,
\end{equation}
so that
\begin{equation}
    \lim_{N\to\infty}
    \int_{\R}f(x)\,\dd\nu_N(x)
    =
    \int_{-2b}^{2b}
    \frac{f(x)}{\pi\sqrt{4b^2-x^2}}\,
    \dd x.
\end{equation}
The limiting eigenvalue counting density
is therefore
\begin{equation}
    \rho_{\rm DOS}(x)
    =
    \begin{cases}
        \dfrac{1}{\pi\sqrt{4b^2-x^2}},
        &|x|<2b,\\[7pt]
        0,&|x|>2b.
    \end{cases}
    \label{eq:arcsine_DOS}
\end{equation}
This is the arcsine distribution, rather than the semicircle distribution. Why have two different measures emerged from the same Jacobi operator? The answer lies in the way the eigenvalues
are weighted. The counting measure assigns the same weight, $1/N$, to every eigenvalue while the spectral measure associated with the first basis vector assigns weights
according to the corresponding eigenvector overlaps. We can see this explicitly by constructing
the eigenvectors of the finite uniform
Jacobi matrix. They have components
\begin{equation}
    \ip{e_n}{v_k}
    =
    \sqrt{\frac{2}{N+1}}
    \sin((n+1)\theta_k),
    \qquad n=0,\ldots,N-1.
\end{equation}
The spectral weight at the first site is therefore
\begin{equation}
    w_k=|\ip{e_0}{v_k}|^2
    =\frac{2}{N+1}\sin^2\theta_k.
\end{equation}
The corresponding finite spectral measure is
\begin{equation}
    \dd\mu_N(x)
    =
    \frac{2}{N+1}
    \sum_{k=1}^{N}
    \sin^2\theta_k\,
    \delta(x-x_k)\,\dd x.
\end{equation}
In the large-$N$ limit, its integral against
a continuous test function becomes
\begin{align}
    \lim_{N\to\infty}
    \int_{\R}f(x)\,\dd\mu_N(x)
    &=
    \frac2\pi\int_0^\pi
    \sin^2\theta\,f(2b\cos\theta)\,\dd\theta
    \nonumber\\
    &=
    \int_{-2b}^{2b}
    f(x)\frac{\sqrt{4b^2-x^2}}{2\pi b^2}
    \,\dd x.
\end{align}
In this way, we have recovered the semicircle distribution directly from the weighted eigenvalues of the finite Jacobi matrix.

\begin{figure}[tbp]
    \centering
    \includegraphics[width=.8\linewidth]{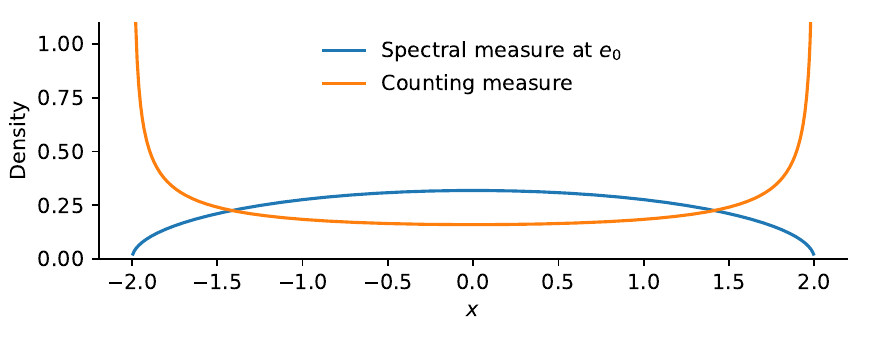}
    \caption{The semicircle spectral density associated
    with the first basis vector of a uniform
    semi-infinite Jacobi operator, compared with the
    arcsine density obtained from the normalised
    eigenvalue counting measure of its finite
    truncations. Both are shown for $b=1$. Although
    they share the same spectral support, the
    two measures assign very different weights
    to different regions of the spectrum.}
    \label{fig:spectral}
\end{figure}
\noindent
The mathematical distinction can be expressed particularly clearly in terms of the associated resolvents. The spectral measure at a chosen
reference vector is determined by the diagonal
matrix element
\begin{equation}
    G_{\rm loc}^{(N)}(z)
    =
    \opmel{e_0}{(zI_N-J_N)^{-1}}{e_0},
\end{equation}
whereas the eigenvalue counting measure is
determined by the normalised trace,
\begin{equation}
    G_{\rm DOS}^{(N)}(z)
    =
    \frac1N\operatorname{Tr}(zI_N-J_N)^{-1}\,,
\end{equation}
and these quantities generally contain different
spectral information. This distinction is particularly important in quantum complexity theory. The density of states of a quantum Hamiltonian describes the
distribution of its energy eigenvalues, while a spectral measure associated with a particular
state or operator contains additional information
about its overlaps with the corresponding spectral subspaces.
For example, if a Hamiltonian has the spectral decomposition
\begin{equation}
    H=\sum_jE_j\opket{E_j}\opbra{E_j},
\end{equation}
then the measure associated with a normalised
state $\opket{\psi}$ is
\begin{equation}
    \dd\mu_\psi(E)
    =
    \sum_j|\ip{E_j}{\psi}|^2
    \delta(E-E_j)\,\dd E.
\end{equation}
Knowledge of the energy eigenvalues alone does not determine these weights. Even two isospectral Hamiltonians can therefore generate different spectral measures relative to a fixed reference state, and consequently different associated
orthogonal polynomial systems. The distinction between spectral support,
eigenvalue counting measures and weighted spectral measures will become particularly important in Lecture III, when we introduce
the auxiliary equilibrium measures used in the asymptotic theory of orthogonal polynomials.

\subsection{Gaussian quadrature and spectral approximation}
\label{sec:Gaussian_quadrature}

We have so far approached the theory of orthogonal polynomials from several different perspectives. We have studied their zeros, recurrence coefficients, reproducing kernels, associated moment sequences and spectral measures. For the final part of this lecture, we want to bring these mathematical structures together in the context of a seemingly rather different problem: the approximation of integrals.\\

\noindent
Suppose that we wish to evaluate an integral of
the form
\begin{equation}
    I[f]=\int_{\R}f(x)\,\dd\mu(x).
    \label{eq:quadrature_integral}
\end{equation}
For a general function $f$ and measure $\mu$, this
integral may not be available in closed form. A common strategy in numerical analysis is to
replace the integral by a finite weighted sum,
\begin{equation}
    I_N[f]=\sum_{j=1}^{N}w_jf(x_j).
    \label{eq:quadrature_sum}
\end{equation}
Here the points $x_j$ are known as the \emph{quadrature nodes}, while the coefficients $w_j$ are known as the \emph{quadrature weights}.
The central question is how these nodes and weights should be chosen.
One possible approach would be to select equally spaced points and assign weights according to
some elementary integration prescription.
However, such a choice does not generally exploit
the mathematical structure of the underlying measure.\\

\noindent
Orthogonal polynomial theory provides a remarkably
elegant alternative. By choosing the quadrature nodes to coincide with the zeros of an orthogonal polynomial, we can construct an integration rule that is exact for a substantially larger class of functions than might initially be expected. The resulting integration prescription is known
as \textbf{Gaussian quadrature}.
For a change, the term ``Gaussian'' here refers to the construction introduced by Gauss and does not imply that the measure itself must be Gaussian.

\subsubsection{Constructing a quadrature rule}

We begin with a simple problem in polynomial interpolation. Suppose that we have $N$ distinct points,
\begin{equation}
    x_1,x_2,\ldots,x_N,
\end{equation}
and that we wish to reconstruct a polynomial of degree at most $N-1$ from its values at these points.
If we introduce the Lagrange interpolation polynomials
\begin{equation}
    \ell_j(x)
    =
    \prod_{\substack{k=1\\k\neq j}}^{N}
    \frac{x-x_k}{x_j-x_k}\,,
    \label{eq:Lagrange_basis}
\end{equation}
then each polynomial $\ell_j$ has degree $N-1$ and satisfies
\begin{equation}
    \ell_j(x_k)=\delta_{jk}.
\end{equation}
To see this, note that if $x=x_j$, every factor in the product is equal to unity. If instead $x=x_k$ with $k\neq j$, one of the numerator factors vanishes. Consequently, given a polynomial $R$ of degree
at most $N-1$, we may reconstruct it as
\begin{equation}
    R(x)=\sum_{j=1}^{N}R(x_j)\ell_j(x).
    \label{eq:Lagrange_interpolation}
\end{equation}
Indeed, the expression on the right has degree at most $N-1$ and agrees with $R$ at all $N$ interpolation nodes. The difference between the two sides would therefore be a polynomial of degree at most $N-1$
having $N$ distinct zeros. It must consequently vanish identically.
Integrating \eqref{eq:Lagrange_interpolation}
with respect to the measure gives
\begin{equation}
    \int_{\R}R(x)\,\dd\mu(x)
    =
    \sum_{j=1}^{N}R(x_j)
    \int_{\R}\ell_j(x)\,\dd\mu(x).
\end{equation}
If, in addition, we define the quadrature weights by
\begin{equation}
    w_j=\int_{\R}\ell_j(x)\,\dd\mu(x)\,,
    \label{eq:quadrature_weight_definition}
\end{equation}
we then obtain the exact integration formula
\begin{equation}
    \int_{\R}R(x)\,\dd\mu(x)
    =
    \sum_{j=1}^{N}w_jR(x_j),
    \qquad \deg R\leq N-1.
    \label{eq:interpolatory_quadrature}
\end{equation}
So far, there is nothing special about our
choice of interpolation nodes. Any collection
of $N$ distinct nodes gives rise to an
interpolatory quadrature rule that is exact
for polynomials of degree at most $N-1$. We would now like to ask whether a particularly clever choice of nodes could improve the degree of exactness.

\subsubsection{The role of orthogonality}

Let $P_N(x)$ denote the monic orthogonal polynomial of degree $N$ associated with the measure $\mu$.
From Lecture I, we know that $P_N(x)$ has precisely $N$ distinct real zeros, lying within the interior of the convex hull of the support of the measure. We choose these zeros as our interpolation nodes by setting
\begin{equation}
    P_N(x_j)=0,
    \qquad j=1,\ldots,N.
    \label{eq:Gaussian_quadrature_nodes}
\end{equation}
Since $P_N$ is monic, it can be factorised as
\begin{equation}
    P_N(x)=\prod_{k=1}^{N}(x-x_k).
\end{equation}
Differentiating and evaluating at $x=x_j$
gives
\begin{equation}
    P_N'(x_j)
    =
    \prod_{\substack{k=1\\k\neq j}}^{N}
    (x_j-x_k).
\end{equation}
The Lagrange interpolation polynomials\footnote{Recall that Lagrange interpolation polynomials are a basis of polynomials associated with a set of distinct nodes, each taking the value unity at its corresponding node and zero at all others, thereby enabling the reconstruction of a polynomial from its values at these nodes.} associated with these nodes may therefore be written in the particularly useful form
\begin{equation}
    \ell_j(x)=
    \frac{P_N(x)}
    {(x-x_j)P_N'(x_j)}.
    \label{eq:Lagrange_orthogonal_polynomials}
\end{equation}
The apparent singularity at $x=x_j$ is removable, since the numerator vanishes
linearly there. Indeed,
\begin{equation}
    \lim_{x\to x_j}
    \frac{P_N(x)}
    {(x-x_j)P_N'(x_j)}=1.
\end{equation}
Why is this choice of interpolation nodes particularly useful? Well, consider a polynomial $Q(x)$ of degree at most $2N-1$. By polynomial division, we can write
\begin{equation}
    Q(x)=P_N(x)S(x)+R(x),
    \label{eq:quadrature_polynomial_division}
\end{equation}
where the quotient and remainder satisfy
\begin{equation}
    \deg S\leq N-1,
    \qquad
    \deg R\leq N-1.
\end{equation}
Integrating
\eqref{eq:quadrature_polynomial_division},
we obtain
\begin{equation}
    \int_{\R}Q(x)\,\dd\mu(x)
    =
    \int_{\R}P_N(x)S(x)\,\dd\mu(x)
    +\int_{\R}R(x)\,\dd\mu(x).
\end{equation}
Here the orthogonality of $P_N$ becomes
essential. Since $S$ has degree less than $N$,
\begin{equation}
    \int_{\R}P_N(x)S(x)\,\dd\mu(x)=0.
\end{equation}
Consequently,
\begin{equation}
    \int_{\R}Q(x)\,\dd\mu(x)
    =
    \int_{\R}R(x)\,\dd\mu(x).
    \label{eq:quadrature_remainder_integral}
\end{equation}
However, we know also that $R$ has degree at most $N-1$, so we
can integrate it exactly using the
interpolatory quadrature formula,
\begin{equation}
    \int_{\R}R(x)\,\dd\mu(x)
    =
    \sum_{j=1}^{N}w_jR(x_j).
\end{equation}
Finally, evaluating
\eqref{eq:quadrature_polynomial_division}
at a quadrature node gives
\begin{equation}
    Q(x_j)=P_N(x_j)S(x_j)+R(x_j).
\end{equation}
Since $P_N(x_j)=0$, it follows that
\begin{equation}
    Q(x_j)=R(x_j).
\end{equation}
Combining these observations, we obtain the
Gaussian quadrature theorem:
\begin{equation}
    \boxed{
        \int_{\R}Q(x)\,\dd\mu(x)
        =
        \sum_{j=1}^{N}w_jQ(x_j),
        \qquad \deg Q\leq2N-1.
    }
    \label{eq:Gaussian_quadrature_theorem}
\end{equation}
This is a rather remarkable result.
With only $N$ quadrature nodes, we have
constructed an integration rule that is exact
for every polynomial in the $2N$-dimensional
space $\mathcal P_{2N-1}$.
The increase in the degree of exactness,
from $N-1$ to $2N-1$, is a direct consequence
of the orthogonality of the polynomial
whose zeros define the nodes.

\subsubsection{Optimality and positivity of Gaussian quadrature}

There are two important properties
of the Gaussian quadrature rule that deserve our attention.\\

\noindent
First, is it possible to construct an
$N$-point quadrature rule that is exact for all polynomials of degree greater than $2N-1$? Suppose that we have an arbitrary set of
$N$ distinct real quadrature nodes
$x_1,\ldots,x_N$. Consider the polynomial
\begin{equation}
    Q_*(x)=\prod_{j=1}^{N}(x-x_j)^2.
\end{equation}
This polynomial is nonnegative and has degree $2N$. Since it vanishes at every quadrature node, any quadrature rule supported on these nodes gives
\begin{equation}
    \sum_{j=1}^{N}w_jQ_*(x_j)=0.
\end{equation}
On the other hand, since the measure is positive and has infinite support,
\begin{equation}
    \int_{\R}Q_*(x)\,\dd\mu(x)>0.
\end{equation}
Thus, no such quadrature rule can integrate $Q_*$ exactly. It follows that $2N-1$ is the maximal
possible degree of exactness for an
$N$-point quadrature rule. In this precise sense, Gaussian quadrature
is optimal.\\

\noindent
Second, let's think about the signs of the quadrature weights. For a general interpolatory quadrature
rule, the weights defined by
\eqref{eq:quadrature_weight_definition} need not be positive. This is because the Lagrange interpolation polynomials themselves need not be nonnegative. For Gaussian quadrature, however, we can use its enhanced degree of exactness to
establish positivity. Consider the square of the $j$th Lagrange polynomial,
\begin{equation}
    \ell_j(x)^2.
\end{equation}
Since $\ell_j$ has degree $N-1$, its
square has degree $2N-2$. Gaussian
quadrature is therefore exact for this polynomial,
\begin{align}
    \int_{\R}\ell_j(x)^2\,\dd\mu(x)
    &=
    \sum_{k=1}^{N}w_k\ell_j(x_k)^2
    \nonumber\\
    &=
    \sum_{k=1}^{N}w_k\delta_{jk}
    \nonumber\\
    &=w_j.
\end{align}
Hence,
\begin{equation}
    w_j=
    \int_{\R}\ell_j(x)^2\,\dd\mu(x)>0.
    \label{eq:positive_quadrature_weights}
\end{equation}
The positivity of the quadrature weights allows us to interpret them as the masses of a discrete measure,
\begin{equation}
    \dd\mu_N(x)
    =
    \sum_{j=1}^{N}w_j
    \delta(x-x_j)\,\dd x.
    \label{eq:Gaussian_quadrature_measure}
\end{equation}
Since Gaussian quadrature is exact for
the constant polynomial,
\begin{equation}
    \sum_{j=1}^{N}w_j
    =
    \int_{\R}\dd\mu(x)=1.
\end{equation}
The discrete measure is therefore itself a probability measure. Moreover, by
\eqref{eq:Gaussian_quadrature_theorem},
\begin{equation}
    \int_{\R}x^k\,\dd\mu_N(x)
    =
    \int_{\R}x^k\,\dd\mu(x),
    \qquad k=0,1,\ldots,2N-1.
    \label{eq:quadrature_moment_matching}
\end{equation}
We have therefore constructed a positive discrete measure supported on precisely $N$ points, and which reproduces the first $2N$ moments of the original measure, counting the zeroth moment. From this perspective, Gaussian quadrature
is not just an approximation to an
integral. It is an optimal finite-dimensional approximation to a measure, where optimality
should be understood in the sense of polynomial exactness and moment matching. It is also instructive to ask whether this optimal discrete measure is unique. Suppose then that another $N$-point measure
\begin{equation}
    \dd\nu_N(x)=
    \sum_{j=1}^{N}\widetilde w_j
    \delta(x-y_j)\,\dd x
\end{equation}
reproduces the moments of $\mu$ through degree $2N-1$ and define the monic polynomial
\begin{equation}
    R_N(x)=\prod_{j=1}^{N}(x-y_j).
\end{equation}
For every polynomial $S$ of degree less than $N$, the product $R_NS$ has degree at most $2N-1$. Moment matching therefore implies
\begin{align}
    \int_{\R}R_N(x)S(x)\,\dd\mu(x)
    &=
    \int_{\R}R_N(x)S(x)\,\dd\nu_N(x)
    \nonumber\\
    &=
    \sum_{j=1}^{N}
    \widetilde w_jR_N(y_j)S(y_j)
    \nonumber\\
    &=0.
\end{align}
The polynomial $R_N$ is therefore monic, of degree $N$, and orthogonal to every polynomial of lower degree.
By uniqueness of the monic orthogonal
polynomial,
\begin{equation}
    R_N(x)=P_N(x).
\end{equation}
The nodes $y_j$ must consequently coincide with the zeros $x_j$ of $P_N$. Once the nodes are fixed, the weights are
uniquely determined by integration of
the corresponding Lagrange polynomials. Thus, Gaussian quadrature gives the
unique $N$-point quadrature measure
reproducing the moments through degree $2N-1$, up to a permutation of its nodes.

\subsubsection{Gaussian quadrature and the Christoffel function}

The preceding construction tells us how to obtain the quadrature nodes as the zeros of the orthogonal polynomial $P_N$. To calculate the quadrature weights, we
could use the definition
\begin{equation}
    w_j=\int_{\R}\ell_j(x)\,\dd\mu(x).
\end{equation}
However, there is a considerably more
elegant expression involving the reproducing kernel that we introduced in Lecture I. Recall that the Christoffel--Darboux kernel
is
\begin{equation}
    K_N(x,y)
    =
    \sum_{k=0}^{N-1}p_k(x)p_k(y),
\end{equation}
and satisfies the Christoffel--Darboux
identity,
\begin{equation}
    K_N(x,y)
    =
    b_N
    \frac{
        p_N(x)p_{N-1}(y)
        -p_{N-1}(x)p_N(y)
    }{x-y}.
    \label{eq:quadrature_CD_identity}
\end{equation}
Let $x_i$ and $x_j$ be two distinct zeros of $P_N$, and hence also of $p_N$. Evaluating \eqref{eq:quadrature_CD_identity}
at these points gives
\begin{equation}
    K_N(x_i,x_j)=0,
    \qquad i\neq j.
\end{equation}
On the diagonal, however,
\begin{equation}
    K_N(x_j,x_j)
    =
    \sum_{k=0}^{N-1}p_k(x_j)^2>0.
\end{equation}
Consider now the polynomial
\begin{equation}
    Q_j(x)=
    \frac{K_N(x,x_j)}{K_N(x_j,x_j)}.
\end{equation}
For fixed $x_j$, this is a polynomial
of degree at most $N-1$ in $x$. Moreover, its values at the quadrature
nodes satisfy
\begin{equation}
    Q_j(x_i)=\delta_{ij}.
\end{equation}
But these are precisely the interpolation
conditions defining the Lagrange polynomial
$\ell_j(x)$. By uniqueness of polynomial interpolation,
we therefore have
\begin{equation}
    \ell_j(x)=
    \frac{K_N(x,x_j)}{K_N(x_j,x_j)}.
    \label{eq:Lagrange_CD_kernel}
\end{equation}
Using
\eqref{eq:positive_quadrature_weights},
the quadrature weight becomes
\begin{align}
    w_j
    &=
    \int_{\R}\ell_j(x)^2\,\dd\mu(x)
    \nonumber\\
    &=
    \frac{1}{K_N(x_j,x_j)^2}
    \int_{\R}K_N(x,x_j)^2\,\dd\mu(x).
\end{align}
Recall from Lecture I that the reproducing
kernel satisfies the idempotence property
\begin{equation}
    \int_{\R}K_N(x,y)K_N(y,z)\,\dd\mu(y)
    =K_N(x,z).
\end{equation}
Since the kernel is symmetric, this implies
\begin{equation}
    \int_{\R}K_N(x,x_j)^2\,\dd\mu(x)
    =
    K_N(x_j,x_j).
\end{equation}
Consequently,
\begin{equation}
    w_j=
    \frac{1}{K_N(x_j,x_j)}
    =
    \frac{1}{
        \displaystyle\sum_{k=0}^{N-1}p_k(x_j)^2
    }.
    \label{eq:Gaussian_Christoffel_weights}
\end{equation}
In Lecture I, we defined the Christoffel
function by
\begin{equation}
    \lambda_N(x)=\frac1{K_N(x,x)}.
\end{equation}
We therefore obtain the particularly
simple relation
\begin{equation}
    w_j=\lambda_N(x_j).
\end{equation}
The weights of the Gaussian quadrature
rule are precisely the values of the
Christoffel function evaluated at the
zeros of the degree-$N$ orthogonal
polynomial. This identity also provides a variational
interpretation of the quadrature weights.
Recall that
\begin{equation}
    \lambda_N(x_j)
    =
    \min_{\substack{\deg Q<N\\Q(x_j)=1}}
    \int_{\R}|Q(x)|^2\,\dd\mu(x).
\end{equation}
Equation~\eqref{eq:Lagrange_CD_kernel}
shows that, at a Gaussian quadrature node,
the polynomial that solves this minimisation
problem is precisely the corresponding
Lagrange interpolation polynomial.
Thus, the quadrature weights simultaneously
characterise an interpolation problem, a
projection kernel and a variational problem
in polynomial approximation theory.

\begin{workedexample}{Two-point Gaussian quadrature for the
Legendre measure}

Consider the normalised uniform measure
\begin{equation}
    \dd\mu(x)=\frac12\,\dd x,
    \qquad -1\leq x\leq1\,,
\end{equation}
and suppose that we wish to approximate the integral of a function $f(x)$ over this interval using only two function evaluations.
Recall that the second monic Legendre
polynomial
\begin{equation}
    P_2(x)=x^2-\frac13\,,
\end{equation}
has zeros at
\begin{equation}
    x_1=-\frac1{\sqrt3},
    \qquad
    x_2=\frac1{\sqrt3}.
\end{equation}
These are the nodes of the two-point
Gaussian quadrature rule. By symmetry, the quadrature weights
must be equal, and normalisation gives
\begin{equation}
    w_1+w_2=1.
\end{equation}
Hence,
\begin{equation}
    w_1=w_2=\frac12.
\end{equation}
We can also recover these weights from the Christoffel function. The first two orthonormal Legendre polynomials are
\begin{equation}
    p_0(x)=1,\qquad p_1(x)=\sqrt3\,x.
\end{equation}
The corresponding diagonal reproducing kernel is
\begin{equation}
    K_2(x,x)=1+3x^2.
\end{equation}
Evaluating at either quadrature node,
we find
\begin{equation}
    K_2(x_j,x_j)=2.
\end{equation}
Consequently,
\begin{equation}
    w_j=\frac1{K_2(x_j,x_j)}=\frac12,
\end{equation}
in agreement with the symmetry argument. The resulting quadrature rule is
\begin{equation}
    \frac12\int_{-1}^{1}f(x)\,\dd x
    \approx
    \frac12\left[
        f\left(-\frac1{\sqrt3}\right)
        +f\left(\frac1{\sqrt3}\right)
    \right].
    \label{eq:two_point_Legendre_rule}
\end{equation}

According to the Gaussian quadrature
theorem, this expression should be
exact for every polynomial of degree
at most three. Let's verify this explicitly for the first few monomials.

\begin{center}
    \begin{tabular}{ccc}
        \toprule
        $f(x)$ & Exact integral & Quadrature approximation\\
        \midrule
        $1$   & $1$   & $1$\\[2pt]
        $x$   & $0$   & $0$\\[2pt]
        $x^2$ & $1/3$ & $1/3$\\[2pt]
        $x^3$ & $0$   & $0$\\[2pt]
        $x^4$ & $1/5$ & $1/9$\\
        \bottomrule
    \end{tabular}
\end{center}
As expected, the first discrepancy
occurs at degree four, and it is worth appreciating what this
construction has achieved. The original
measure is continuous and uniformly
distributed over an interval, whereas
its Gaussian quadrature approximation
consists of just two discrete atoms,
\begin{equation}
    \dd\mu_2(x)
    =
    \frac12\left[
        \delta\left(x+\frac1{\sqrt3}\right)
        +\delta\left(x-\frac1{\sqrt3}\right)
    \right]\dd x.
\end{equation}
Nevertheless, the two measures have
identical moments through degree three.

\end{workedexample}

\subsubsection{Gaussian quadrature as a finite spectral problem}

We are now in a position to reinterpret Gaussian quadrature
in terms of the spectral theory of Jacobi matrices. Recall that the eigenvalues of the
$N\times N$ Jacobi matrix $J_N$ are
precisely the zeros of the orthogonal
polynomial $P_N$ and these are exactly the nodes of the Gaussian quadrature rule. The remaining question is whether the quadrature weights also admit a natural
spectral interpretation.\\

\noindent
To answer this question, let's write the spectral decomposition
of $J_N$ as
\begin{equation}
    J_N=
    \sum_{j=1}^{N}
    x_j\opket{v_j}\opbra{v_j},
\end{equation}
where the $\opket{v_j}$ are normalised eigenvectors. For any function $f$ defined on the
spectrum of $J_N$, the functional
calculus gives
\begin{equation}
    f(J_N)
    =
    \sum_{j=1}^{N}
    f(x_j)\opket{v_j}\opbra{v_j}.
\end{equation}
Taking the matrix element with respect
to the first basis vector, we obtain
\begin{equation}
    \opmel{e_0}{f(J_N)}{e_0}
    =
    \sum_{j=1}^{N}
    f(x_j)|\opbraket{e_0}{v_j}|^2.
    \label{eq:finite_spectral_quadrature}
\end{equation}
This expression already resembles the
Gaussian quadrature formula. We need only establish that the spectral weights
$|\ip{e_0}{v_j}|^2$ coincide with
the quadrature weights. To do so, consider the vector constructed
by evaluating the orthonormal polynomials at a quadrature node $x_j$,
\begin{equation}
    \widetilde{\bm v}_j=
    \begin{pmatrix}
        p_0(x_j)\\
        p_1(x_j)\\
        \vdots\\
        p_{N-1}(x_j)
    \end{pmatrix}.
    \label{eq:Jacobi_eigenvector_polynomials}
\end{equation}
Recall that the polynomial recurrence is
\begin{equation}
    xp_k(x)
    =
    b_{k+1}p_{k+1}(x)
    +a_kp_k(x)+b_kp_{k-1}(x).
\end{equation}
Evaluating this at $x=x_j$, we obtain
\begin{equation}
    x_jp_k(x_j)
    =
    b_{k+1}p_{k+1}(x_j)
    +a_kp_k(x_j)+b_kp_{k-1}(x_j).
\end{equation}
These are precisely the component
equations of the eigenvalue problem
for $J_N$, except possibly for the
last component. At $k=N-1$, the recurrence contains
the term $b_Np_N(x_j)$. However,
$x_j$ is a zero of $P_N$, and hence
\begin{equation}
    p_N(x_j)=0.
\end{equation}
The term outside the truncated
polynomial subspace vanishes. Consequently,
\begin{equation}
    J_N\widetilde{\bm v}_j
    =x_j\widetilde{\bm v}_j.
\end{equation}
In other words, the vector
\eqref{eq:Jacobi_eigenvector_polynomials} is an eigenvector of the finite
Jacobi matrix. Its squared norm is
\begin{equation}
    \|\widetilde{\bm v}_j\|^2
    =
    \sum_{k=0}^{N-1}p_k(x_j)^2
    =
    K_N(x_j,x_j).
\end{equation}
We can therefore choose the normalised eigenvector to be
\begin{equation}
    \bm v_j
    =
    \frac{1}{\sqrt{K_N(x_j,x_j)}}
    \begin{pmatrix}
        p_0(x_j)\\
        p_1(x_j)\\
        \vdots\\
        p_{N-1}(x_j)
    \end{pmatrix}.
    \label{eq:normalised_Jacobi_eigenvector}
\end{equation}
Since the original measure is normalised,
$p_0(x)=1$, and hence
\begin{equation}
    |\ip{e_0}{v_j}|^2
    =
    \frac{1}{K_N(x_j,x_j)}.
\end{equation}
Comparing with
\eqref{eq:Gaussian_Christoffel_weights}, we obtain
\begin{equation}
    w_j=|\ip{e_0}{v_j}|^2.
    \label{eq:quadrature_spectral_weights}
\end{equation}
Substituting this into
\eqref{eq:finite_spectral_quadrature}, we arrive at the spectral interpretation of Gaussian quadrature,
\begin{equation}
    \boxed{
        I_N[f]
        =
        \sum_{j=1}^{N}w_jf(x_j)
        =
        \opmel{e_0}{f(J_N)}{e_0}.
    }
    \label{eq:Gaussian_quadrature_spectral}
\end{equation}
This result is the mathematical basis
of the \textbf{Golub--Welsch algorithm} for computing Gaussian quadrature rules \cite{gautschi}. Rather than separately finding the zeros of a high-degree polynomial and calculating the associated
integration weights, we diagonalise
a real symmetric tridiagonal matrix.
Its eigenvalues give the quadrature
nodes, while the squares of the first
components of its normalised eigenvectors give the quadrature weights.\\

\noindent
To summarise, we have now established the equivalence
of three apparently different mathematical objects:
\begin{itemize}
    \item The $N$-point Gaussian quadrature rule
    associated with a positive measure.

    \item The scalar spectral measure associated
    with $\opket{e_0}$ for the $N\times N$
    Jacobi matrix $J_N$.

    \item The unique positive $N$-point measure
    reproducing the moments of the original
    measure through degree $2N-1$.
\end{itemize}
The finite Jacobi matrix is therefore
a mathematically distinguished spectral
approximation to the original infinite
Jacobi operator.

\subsubsection{Continued fractions and Pad\'e approximants}

There is one further connection worth making before returning to quantum dynamics. Recall the Stieltjes transform of the original
measure,
\begin{equation}
    G(z)=\int_{\R}\frac{\dd\mu(x)}{z-x},
\end{equation}
and consider the Stieltjes transform of its Gaussian quadrature approximation,
\begin{equation}
    G_N(z)
    =
    \sum_{j=1}^{N}\frac{w_j}{z-x_j}.
    \label{eq:quadrature_Stieltjes_transform}
\end{equation}
By \eqref{eq:Gaussian_quadrature_spectral}, this is precisely the first diagonal matrix element of the finite Jacobi resolvent,
\begin{equation}
    G_N(z)
    =
    \opmel{e_0}{(zI_N-J_N)^{-1}}{e_0}.
\end{equation}
It is also the continued fraction obtained
by terminating
\eqref{eq:Jacobi_continued_fraction}
after $N$ sites. Since its poles occur at the zeros of $P_N$, we may combine the fractions in
\eqref{eq:quadrature_Stieltjes_transform} to write
\begin{equation}
    G_N(z)=\frac{Q_{N-1}(z)}{P_N(z)},
    \label{eq:rational_Stieltjes_approximant}
\end{equation}
where $Q_{N-1}$ is a polynomial of
degree at most $N-1$. On the other hand, moment matching implies
that the large-$z$ expansions of $G$ and $G_N$ agree through the term of order $z^{-2N}$,
\begin{equation}
    G(z)-G_N(z)=O(z^{-2N-1}).
    \label{eq:Stieltjes_matching_order}
\end{equation}
For unbounded support, this statement is understood asymptotically in sectors away from the real axis. Thus, the rational approximation
\eqref{eq:rational_Stieltjes_approximant} matches the maximal number of coefficients of the moment expansion that one would expect from a rational function with numerator degree $N-1$ and denominator degree $N$. Such an approximation is known as a \textbf{Pad\'e approximant}.
We can make this connection more explicit. Define the polynomial
\begin{equation}
    Q_{N-1}(z)
    =
    \int_{\R}
    \frac{P_N(z)-P_N(x)}{z-x}\,\dd\mu(x).
    \label{eq:second_kind_polynomial}
\end{equation}
Since the difference in the numerator
vanishes when $z=x$, the quotient is
a polynomial of degree at most $N-1$
in $z$. The product of the Stieltjes transform with $P_N(z)$ can be written as
\begin{align}
    P_N(z)G(z)
    &=
    \int_{\R}
    \frac{P_N(z)}{z-x}\,\dd\mu(x)
    \nonumber\\
    &=
    \int_{\R}
    \frac{P_N(z)-P_N(x)}{z-x}\,\dd\mu(x)
    \nonumber\\
    &\quad+
    \int_{\R}
    \frac{P_N(x)}{z-x}\,\dd\mu(x)
    \nonumber\\
    &=
    Q_{N-1}(z)
    +\int_{\R}
    \frac{P_N(x)}{z-x}\,\dd\mu(x).
\end{align}
Consequently,
\begin{equation}
    G(z)-\frac{Q_{N-1}(z)}{P_N(z)}
    =
    \frac{1}{P_N(z)}
    \int_{\R}\frac{P_N(x)}{z-x}\,\dd\mu(x).
    \label{eq:Pade_error_Cauchy}
\end{equation}
Expanding the integral at infinity gives
\begin{equation}
    \int_{\R}
    \frac{P_N(x)}{z-x}\,\dd\mu(x)
    \sim
    \sum_{k=0}^\infty
    \frac1{z^{k+1}}
    \int_{\R}x^kP_N(x)\,\dd\mu(x).
\end{equation}
By orthogonality, the first $N$ coefficients vanish. The first nonvanishing coefficient
is
\begin{equation}
    \int_{\R}x^NP_N(x)\,\dd\mu(x)=h_N.
\end{equation}
Therefore,
\begin{equation}
    \int_{\R}
    \frac{P_N(x)}{z-x}\,\dd\mu(x)
    =
    \frac{h_N}{z^{N+1}}
    +O(z^{-N-2}).
    \label{eq:orthogonality_Cauchy_decay}
\end{equation}
Since $P_N(z)=z^N+O(z^{N-1})$, we obtain
\begin{equation}
    G(z)-\frac{Q_{N-1}(z)}{P_N(z)}
    =
    \frac{h_N}{z^{2N+1}}
    +O(z^{-2N-2}).
\end{equation}
The rational function
$Q_{N-1}(z)/P_N(z)$ is therefore the
same rational approximant as $G_N(z)$.
Indeed, the difference between two
rational functions with the same denominator
$P_N$ and numerators of degree at most
$N-1$ cannot decay as $z^{-2N-1}$
unless their numerators agree.
There is also an exact expression for
the remainder that is particularly useful. Since the polynomial
\begin{equation}
    \frac{P_N(z)-P_N(x)}{z-x}
\end{equation}
has degree at most $N-1$ in $x$, orthogonality
implies
\begin{equation}
    \int_{\R}
    P_N(x)\frac{P_N(z)-P_N(x)}{z-x}
    \,\dd\mu(x)=0.
\end{equation}
It follows that
\begin{equation}
    P_N(z)
    \int_{\R}\frac{P_N(x)}{z-x}\,\dd\mu(x)
    =
    \int_{\R}\frac{P_N(x)^2}{z-x}\,\dd\mu(x).
\end{equation}
Substitution into \eqref{eq:Pade_error_Cauchy}
therefore gives
\begin{equation}
    G(z)-G_N(z)
    =
    \frac{1}{P_N(z)^2}
    \int_{\R}\frac{P_N(x)^2}{z-x}\,\dd\mu(x).
    \label{eq:exact_Stieltjes_approximation_error}
\end{equation}
This then establishes that Gaussian
quadrature, finite Jacobi resolvents and Pad\'e approximation of Stieltjes transforms are intimately related. There is a particularly important observation
hidden in \eqref{eq:orthogonality_Cauchy_decay}. The orthogonality conditions of $P_N$, which were originally expressed as $N$ independent real integrals, are encoded in the enhanced decay at infinity of
a single complex analytic function.
In Lecture III, this observation will
become the conceptual starting point
for the Riemann--Hilbert characterisation of orthogonal polynomials.

\subsubsection{Convergence of the discrete spectral measures}

The preceding results provide a sequence of discrete probability measures $\{\mu_N\}$, each of which reproduces an increasingly large number of moments of the original measure. It is natural to ask whether this sequence of discrete measures converges to the original measure as $N\to\infty$. For a determinate moment problem, the
answer is affirmative. Let us briefly understand the reason.
For sufficiently large $N$, the second moment of $\mu_N$ agrees exactly with
that of $\mu$. Consequently,
\begin{equation}
    \mu_N(\{|x|>R\})
    \leq\frac{\mu_2}{R^2}.
\end{equation}
Since the right-hand side tends to zero as $R\to\infty$, independently of $N$ for all sufficiently large $N$, the sequence of measures is tight. It follows that any subsequence admits a further weakly convergent subsequence. Suppose that one such subsequence converges
to a probability measure $\nu$.\\

\noindent
For any fixed integer $k$, the higher
even moments of $\mu_N$ also eventually agree with those of $\mu$. This gives uniform control over the tails of the integrals of $x^k$ and allows us to pass to the limit in the corresponding moment integrals. Consequently,
\begin{equation}
    \int_{\R}x^k\,\dd\nu(x)
    =
    \mu_k,
    \qquad k=0,1,2,\ldots.
\end{equation}
The limiting measure $\nu$ has exactly the same moments as $\mu$.
If the moment problem is determinate,
we must therefore have $\nu=\mu$.
Since every weakly convergent subsequence
has the same limit, the entire sequence converges weakly:
\begin{equation}
    \mu_N\rightharpoonup\mu.
    \label{eq:quadrature_weak_convergence}
\end{equation}
In particular, for every bounded
continuous function $f$,
\begin{equation}
    \lim_{N\to\infty}
    \opmel{e_0}{f(J_N)}{e_0}
    =
    \int_{\R}f(x)\,\dd\mu(x).
\end{equation}
This includes the resolvent functions
$f(x)=(z-x)^{-1}$ for nonreal $z$,
and establishes the convergence of
the finite continued-fraction approximants in the determinate case. Once again, moment determinacy emerges as the mathematical property that ensures the uniqueness of spectral reconstruction.

\subsubsection{Application to quantum dynamics: finite Krylov truncation}

Although our emphasis throughout these lectures has been on the mathematics of orthogonal polynomials, it is worthwhile concluding this section with a direct application to quantum
complexity theory. To that end, consider the autocorrelation function associated with a normalised spectral measure,
\begin{equation}
    C(t)=\int_{\R}e^{ixt}\,\dd\mu(x).
\end{equation}
By the spectral theorem, this can equivalently
be written as
\begin{equation}
    C(t)=\opmel{e_0}{e^{itJ}}{e_0}.
\end{equation}
In a numerical calculation, we will frequently replace the infinite Jacobi operator by its finite $N\times N$ truncation,
\begin{equation}
    C_N(t)=\opmel{e_0}{e^{itJ_N}}{e_0}.
    \label{eq:truncated_correlation_function}
\end{equation}
The question we want to answer here is \textit{what, precisely, does this truncation
do to the underlying spectral problem?}\\

\noindent
From the spectral interpretation of Gaussian quadrature, we now know that
\begin{equation}
    C_N(t)
    =
    \sum_{j=1}^{N}w_je^{ix_jt}
    =
    \int_{\R}e^{ixt}\,\dd\mu_N(x),
\end{equation}
where $\mu_N$ is the Gaussian quadrature measure. Truncating the Jacobi matrix is therefore
equivalent to replacing the original spectral measure by its moment matched discrete approximation.
In particular, since the moments agree through
degree $2N-1$, we have
\begin{equation}
    \frac{\dd^k C_N}{\dd t^k}(0)
    =
    \frac{\dd^k C}{\dd t^k}(0),
    \qquad k=0,1,\ldots,2N-1.
    \label{eq:truncated_correlation_moment_matching}
\end{equation}
In other words, the finite-dimensional approximation
preserves the first $2N$ short-time Taylor coefficients of the correlation function. We can actually go further and determine exactly the first coefficient that is \textit{not} preserved. Let
\begin{equation}
    \mu_k^{(N)}
    =
    \int_{\R}x^k\,\dd\mu_N(x)
\end{equation}
denote the moments of the quadrature measure. Since $P_N(x)$ is monic, its square is a monic polynomial of degree $2N$. The polynomial
\begin{equation}
    R(x)=x^{2N}-P_N(x)^2
\end{equation}
therefore has degree at most $2N-1$.
By Gaussian quadrature exactness,
\begin{equation}
    \int_{\R}R(x)\,\dd\mu(x)
    =
    \int_{\R}R(x)\,\dd\mu_N(x).
\end{equation}
Substituting the definition of $R$, we find
\begin{align}
    \mu_{2N}
    -\int_{\R}P_N(x)^2\,\dd\mu(x)
    &=
    \mu_{2N}^{(N)}
    -\int_{\R}P_N(x)^2\,\dd\mu_N(x).
\end{align}
The discrete measure $\mu_N$ is supported
entirely on the zeros of $P_N$. Consequently,
\begin{equation}
    \int_{\R}P_N(x)^2\,\dd\mu_N(x)=0.
\end{equation}
We therefore obtain the exact moment difference
\begin{equation}
    \mu_{2N}-\mu_{2N}^{(N)}
    =
    \int_{\R}P_N(x)^2\,\dd\mu(x)
    =h_N.
    \label{eq:first_unmatched_moment}
\end{equation}
Using the moment-derivative relation,
\begin{equation}
    C^{(k)}(0)=i^k\mu_k,
\end{equation}
the difference between the two correlation
functions consequently has the short-time
expansion
\begin{equation}
    C(t)-C_N(t)
    =
    \frac{(-1)^Nh_N}{(2N)!}\,t^{2N}
    +o(t^{2N}).
\end{equation}
Finally, recall that
\begin{equation}
    b_n^2=\frac{h_n}{h_{n-1}}.
\end{equation}
Iterating this relation and using $h_0=1$,
we obtain
\begin{equation}
    h_N=\prod_{k=1}^{N}b_k^2.
\end{equation}
Hence,
\begin{equation}
    C(t)-C_N(t)
    =
    \frac{(-1)^N}{(2N)!}
    \left(\prod_{k=1}^{N}b_k^2\right)
    t^{2N}
    +o(t^{2N}).
    \label{eq:Krylov_truncation_error}
\end{equation}
Notice that no assumption of complex-time analyticity is required for this finite-order expansion. The existence of the relevant
moments is sufficient. There is also a useful physical interpretation
of \eqref{eq:first_unmatched_moment} in terms of propagation on the Jacobi chain. The moment
\begin{equation}
    \mu_k=\opmel{e_0}{J^k}{e_0}
\end{equation}
can be understood as a sum over weighted paths of length $k$ that begin and end at site zero. Truncating the chain after site $N-1$
eliminates paths that visit site $N$ or beyond. However, a path beginning at site zero requires at least $N$ steps to reach site $N$, and a further $N$ steps to return to the origin. Consequently, no closed path of length less than $2N$ can detect the truncation. At order $2N$, exactly one such path is excluded:
\begin{equation}
    0\longrightarrow1\longrightarrow\cdots
    \longrightarrow N
    \longrightarrow\cdots
    \longrightarrow1\longrightarrow0.
\end{equation}
Its weight is
\begin{equation}
    b_1b_2\cdots b_N
    b_N\cdots b_2b_1
    =
    \prod_{k=1}^{N}b_k^2.
\end{equation}
This is nothing but the first unmatched moment found in
\eqref{eq:first_unmatched_moment}.
The approximation error of a finite
Jacobi truncation is therefore a direct consequence of the tridiagonal structure
of the multiplication operator.
Finally, assuming moment determinancy, weak convergence of the
quadrature measures implies
\begin{equation}
    C_N(t)\longrightarrow C(t)
\end{equation}
for each fixed real time $t$. In fact, the convergence is uniform on compact time intervals since the first absolute moments of the quadrature measures are uniformly bounded for sufficiently
large $N$. This, in turn, makes their
characteristic functions equicontinuous.\\

\noindent
This convergence should not, however,
be confused with uniform accuracy for
arbitrarily large times. A finite
Jacobi matrix has a discrete spectrum
and consequently generates a finite
sum of oscillatory exponentials. Its
long-time behaviour can be very
different from that associated with
a continuous spectral measure.
The simultaneous limits of large
truncation dimension and late time
therefore require additional analysis. The key lesson is that a finite Krylov truncation is not merely an arbitrary finite-dimensional approximation to the generator. It has a precise mathematical interpretation as a
Gaussian quadrature approximation,
preserving the maximal possible number of spectral moments for a discrete measure with $N$ support points.

\subsection*{Concluding remarks}

In this lecture, we have approached the theory of orthogonal polynomials from the perspective of an inverse spectral problem. Our starting point was the observation that a
positive measure determines a sequence of moments, which in turn determines its associated orthogonal polynomials and recurrence coefficients. We then asked whether these relationships could be reversed. The classical moment problem taught us that
the existence of a representing measure is governed by the positivity of its Hankel matrices. We also discovered that uniqueness
is a more subtle question, intimately related to the growth of the moments and the analytic
properties of the corresponding correlation functions. By interpreting the three-term recurrence as the matrix representation of the multiplication
operator, we were led naturally to the spectral theory of Jacobi operators. From this perspective, the orthogonal polynomial
of degree $N$ is the characteristic polynomial of a finite Jacobi matrix,
\begin{equation}
    P_N(z)=\det(zI_N-J_N),
\end{equation}
while its recurrence coefficients specify the matrix elements of the associated infinite operator.
The spectral theorem provided the inverse construction, allowing us to recover an orthogonality measure from the Jacobi operator and its distinguished cyclic vector.\\

\noindent
We also encountered a fundamental connection between moment determinacy and the essential
self-adjointness of the Jacobi operator, illustrating that questions about the uniqueness
of a measure are ultimately related to questions about operator domains and spectral theory. The introduction of the Stieltjes transform provided yet another formulation of the same mathematical structure. The moments appear in its asymptotic expansion at infinity,
the spectral density appears in its
discontinuity across the real axis, and the recurrence coefficients appear in its continued-fraction representation.\\

\noindent
Finally, Gaussian quadrature revealed that finite Jacobi matrices provide optimal discrete spectral approximations in the sense of polynomial exactness and moment
matching.  Despite the apparent diversity of the
mathematical objects we have encountered, they are all manifestations of the same
underlying spectral structure.
There is, however, one important question that we have not yet addressed. Suppose that we are given a spectral measure whose associated orthogonal polynomials do not belong to any of the familiar classical families. How can we determine the behaviour of the polynomials, their recurrence coefficients and their reproducing kernels as the
polynomial degree becomes large?
The determinantal formula
\begin{equation}
    b_n^2=\frac{D_{n+1}D_{n-1}}{D_n^2}
\end{equation}
provides an exact expression for the
recurrence coefficients, but extracting
its large-$n$ behaviour is generally
a difficult problem. Our discussion of Stieltjes transforms
and Pad\'e approximants has already
suggested a possible alternative.
In particular, we discovered that the
orthogonality conditions
\begin{equation}
    \int_{\R}x^kP_n(x)\,\dd\mu(x)=0,
    \qquad k=0,\ldots,n-1,
\end{equation}
can equivalently be encoded in the
asymptotic decay of the complex
analytic function
\begin{equation}
    \int_{\R}\frac{P_n(x)}{z-x}\,\dd\mu(x)
    =O(z^{-n-1}),
    \qquad z\to\infty.
\end{equation}
This observation suggests that orthogonality,
rather than being regarded exclusively as
a collection of integral constraints on the real line, might be formulated as a problem in complex analysis.\\

\noindent
In the final lecture, we will develop
precisely this idea. We will discover that an entire orthogonal
polynomial system can be encoded in a
matrix-valued analytic function satisfying prescribed discontinuity conditions across a contour. This construction, known as
the Riemann--Hilbert formulation, will provide us with a powerful framework for the asymptotic analysis of orthogonal
polynomials and their recurrence coefficients.

\newpage
\section{Lecture III: The
Riemann--Hilbert problem}
\label{sec:lecture_RH}

\subsection{Introduction: the large-degree problem}

In the preceding two lectures, we have encountered several
apparently distinct formulations of orthogonal polynomial
theory. Starting from a positive measure on the real line,
we constructed orthogonal polynomials through Gram--Schmidt
orthogonalisation, established their three-term recurrence
relations, and subsequently reformulated the construction
in terms of moment matrices, Hankel determinants and the
spectral theory of Jacobi operators.
Each of these formulations provides a different perspective
on the same underlying mathematical structure. In this
lecture, we will introduce yet another formulation, following closely the treatment given in \cite{Murugan:2026rfa}, which will take us deep into the realm of complex analysis.\\

\noindent
To motivate this development, let's consider a question of particular importance in the study of quantum complexity. Suppose that we are given a spectral measure
\begin{equation}
    \dd\mu(\omega)=w(\omega)\,\dd\omega,
\end{equation}
and wish to determine the large-order behaviour of its
associated recurrence coefficients,
\begin{equation}
    a_n,\qquad b_n,\qquad n\to\infty.
\end{equation}
Recall that the recurrence coefficients encode the matrix
representation of the multiplication operator,
\begin{equation}
    \mathsf X\opket{p_n}
    =b_{n+1}\opket{p_{n+1}}
    +a_n\opket{p_n}
    +b_n\opket{p_{n-1}}.
\end{equation}
In the context of Krylov complexity, these are precisely
the Lanczos coefficients that determine the dynamics
on the Krylov chain. For certain distinguished spectral measures, the associated orthogonal polynomials belong to known families, and their
recurrence coefficients can be obtained explicitly. However,
for a generic spectral measure, no such closed-form expressions are available. One possibility is to construct the recurrence coefficients
from the moments of the measure using the determinantal
formula
\begin{equation}
    b_n^2=\frac{D_{n+1}D_{n-1}}{D_n^2}.
\end{equation}
Although this is exact, this representation becomes increasingly
difficult to analyse as $n$ grows. In particular, extracting
the large-$n$ behaviour of a ratio of increasingly large
determinants is generally a nontrivial problem. We would therefore like to develop a formulation in which
the polynomial degree $n$ appears as a parameter of an
analytic problem, and for which systematic asymptotic
methods are available.\\

\noindent
Remarkably, such a formulation does actually exist. It was introduced
by Fokas, Its and Kitaev and is based on the observation
that an entire orthogonal polynomial system can be encoded
in a family of $2\times2$ matrix-valued functions satisfying
prescribed discontinuity conditions across the real axis
\cite{FokasItsKitaev1992,Deift1999}.
The resulting boundary value problem is known as a
\textbf{Riemann--Hilbert problem}.
Before developing this formulation, however, we must first understand what a Riemann--Hilbert problem is and how it arises naturally from elementary complex analysis.

\subsection{Scalar Riemann--Hilbert problems}
\label{sec:scalar_RH}

\subsubsection{Analytic functions and boundary values}

Recall from elementary complex analysis that an analytic
function is highly constrained by its values on a suitable
domain. In a Riemann--Hilbert problem, we consider a somewhat
different situation. Rather than prescribing the function
itself, we prescribe how its boundary values on opposite
sides of a contour are related.\\

\noindent
For simplicity, let us take the contour to be the real axis,
oriented from left to right. The complement of this contour
in the complex plane consists of two disconnected regions,
\begin{equation}
    \mathbb C_+=\{z\in\mathbb C:\operatorname{Im}z>0\},
    \qquad
    \mathbb C_-=\{z\in\mathbb C:\operatorname{Im}z<0\}.
\end{equation}
Suppose that $F(z)$ is analytic in both of these regions.
Its boundary values on the real axis are defined by
\begin{equation}
    F_\pm(x)=\lim_{\epsilon\to0^+}F(x\pm i\epsilon),
\end{equation}
whenever these limits exist. There is no requirement that the two boundary values agree. Indeed, the difference
\begin{equation}
    F_+(x)-F_-(x)
\end{equation}
measures the discontinuity of the function across the
contour. We may now pose the following problem: Given a function
$f(x)$ on the real axis, construct a function $F(z)$ such
that
\begin{enumerate}
    \item $F(z)$ is analytic in
    $\mathbb C\setminus\mathbb R$;
    \item its boundary values satisfy
    \begin{equation}
        F_+(x)-F_-(x)=f(x);
    \end{equation}
    \item $F(z)\to0$ as $|z|\to\infty$.
\end{enumerate}
This is an example of a scalar, additive Riemann--Hilbert problem.
The second condition is referred to as the
\emph{jump condition}, while the third is a
normalisation condition at infinity.
As we will see, the normalisation condition is essential
for the uniqueness of the solution.

\subsubsection{The Cauchy transform}

To solve the preceding boundary value problem, we introduce
the Cauchy transform
\begin{equation}
    \boxed{
        \mathcal C[f](z)
        =\frac{1}{2\pi i}
        \int_{\mathbb R}\frac{f(s)}{s-z}\,\dd s,
        \qquad z\notin\mathbb R.
    }
    \label{eq:RH_Cauchy_transform}
\end{equation}
Throughout this discussion, we will assume that $f$ is
sufficiently regular and decays sufficiently rapidly
for the relevant integrals and boundary values to exist. The Cauchy transform is closely related to the Stieltjes transform that we encountered in the previous lecture. With our conventions, if
\begin{equation}
    G(z)=\int_{\mathbb R}\frac{w(s)}{z-s}\,\dd s,
\end{equation}
then
\begin{equation}
    \mathcal C[w](z)=-\frac{1}{2\pi i}G(z).
\end{equation}
For $z$ away from the real axis, the denominator in
\eqref{eq:RH_Cauchy_transform} is nonzero, and the
Cauchy transform defines an analytic function. Our
task is to understand what happens as $z$ approaches
the integration contour. So, consider first the boundary value obtained by approaching
the real axis from the upper half-plane $ z=x+i\epsilon$, with $\epsilon>0$. We then have
\begin{align}
    \mathcal C[f](x+i\epsilon)
    &=
    \frac{1}{2\pi i}
    \int_{\mathbb R}
    \frac{f(s)}{s-x-i\epsilon}\,\dd s
    \nonumber\\
    &=
    \frac{1}{2\pi i}
    \int_{\mathbb R}
    \frac{(s-x)f(s)}
    {(s-x)^2+\epsilon^2}\,\dd s
    \nonumber\\
    &\quad+
    \frac{1}{2\pi}
    \int_{\mathbb R}
    \frac{\epsilon f(s)}
    {(s-x)^2+\epsilon^2}\,\dd s.
\end{align}
The first integral becomes singular as $\epsilon\to0^+$.
Its limiting value is understood in the sense of the
Cauchy principal value,
\begin{equation}
    \operatorname{PV}\int_{\mathbb R}
    \frac{f(s)}{s-x}\,\dd s.
\end{equation}
For the second integral, recall the distributional identity
\begin{equation}
    \lim_{\epsilon\to0^+}
    \frac{1}{\pi}\frac{\epsilon}
    {(s-x)^2+\epsilon^2}
    =\delta(s-x)\,,
\end{equation}
from which we deduce,
\begin{equation}
    \lim_{\epsilon\to0^+}
    \frac{1}{2\pi}
    \int_{\mathbb R}
    \frac{\epsilon f(s)}
    {(s-x)^2+\epsilon^2}\,\dd s
    =\frac12 f(x).
\end{equation}
Combining these results then gives
\begin{equation}
    \mathcal C_+[f](x)
    =
    \frac{1}{2\pi i}\operatorname{PV}
    \int_{\mathbb R}\frac{f(s)}{s-x}\,\dd s
    +\frac12f(x).
\end{equation}
Repeating the calculation for an approach from the lower
half-plane, $z=x-i\epsilon$, changes the sign of the
second contribution, giving
\begin{equation}
    \mathcal C_-[f](x)
    =
    \frac{1}{2\pi i}\operatorname{PV}
    \int_{\mathbb R}\frac{f(s)}{s-x}\,\dd s
    -\frac12f(x).
\end{equation}
We have thus derived the \textbf{Sokhotski--Plemelj} formulae,
\begin{equation}
    \boxed{
        \mathcal C_\pm[f](x)
        =
        \frac{1}{2\pi i}\operatorname{PV}
        \int_{\mathbb R}\frac{f(s)}{s-x}\,\dd s
        \pm\frac12 f(x).
    }
    \label{eq:Plemelj_formulae}
\end{equation}
Taking the difference between the two boundary values,
the principal value contributions cancel, leaving
\begin{equation}
        \mathcal C_+[f](x)-\mathcal C_-[f](x)=f(x).
    \label{eq:Plemelj_jump}
\end{equation}
This is the fundamental identity underlying the
Riemann--Hilbert formulation of orthogonal polynomials.
It tells us that the Cauchy transform constructs an
analytic function whose discontinuity across the
integration contour is precisely the function that appears in its numerator.

\subsubsection{Existence and uniqueness}

Returning now to the scalar Riemann--Hilbert problem posed at the beginning of this section, we are looking for an analytic
function $F(z)$ satisfying
\begin{align}
    F_+(x)-F_-(x)&=f(x),\\
    F(z)&\to0,\qquad |z|\to\infty.
\end{align}
The Sokhotski--Plemelj formulae immediately suggest the solution
\begin{equation}
    \boxed{
        F(z)=\mathcal C[f](z).
    }
\end{equation}
For sufficiently regular, rapidly decreasing $f$, this
function is analytic away from the contour, has the
required jump and satisfies the normalisation at infinity. We will now establish uniqueness.
Suppose that there exist two such solutions, $F_1(z)$ and
$F_2(z)$, satisfying the same analyticity, jump and
normalisation conditions. Define their difference,
\begin{equation}
    H(z)=F_1(z)-F_2(z).
\end{equation}
Its jump across the real axis is
\begin{align}
    H_+(x)-H_-(x)
    &=
    [F_{1,+}(x)-F_{1,-}(x)]
    \nonumber\\
    &\quad-
    [F_{2,+}(x)-F_{2,-}(x)]
    \nonumber\\
    &=f(x)-f(x)=0.
\end{align}
Equivalently,
\begin{equation}
    H_+(x)=H_-(x).
\end{equation}
Assuming sufficiently regular boundary values and no
additional singularities on the contour, the two analytic
pieces of $H$ can be continued across the real axis.
Consequently, $H$ extends to an entire function. Moreover, because both solutions vanish at infinity,
\begin{equation}
    H(z)\to0,\qquad |z|\to\infty.
\end{equation}
By Liouville's theorem, an entire function that is bounded
throughout the complex plane must be constant. Since $H$ vanishes at infinity, this constant must be zero, so $ H(z)=0$. Therefore,
\begin{equation}
    F_1(z)=F_2(z).
\end{equation}
This very elementary argument illustrates a general principle
that will recur throughout this lecture; the combination
of analyticity, prescribed jumps and asymptotic normalisation can completely determine a complex function. A Riemann--Hilbert problem is therefore an alternative way
of specifying an analytic function, without necessarily
giving an explicit formula for it.

\begin{workedexample}{A scalar Riemann--Hilbert problem}

Let's do an example to illustrate some of these ideas. Consider the contour $[-1,1]$ and prescribe the constant
jump
\begin{equation}
    F_+(x)-F_-(x)=1,
    \qquad -1<x<1.
\end{equation}
In addition, we will require that $F(z)\to0$ as $z\to\infty$,
and allow at most logarithmic singularities at the endpoints of the contour. The solution is given by the Cauchy transform,
\begin{equation}
    F(z)=\frac{1}{2\pi i}
    \int_{-1}^{1}\frac{\dd s}{s-z}.
\end{equation}
Evaluating the integral gives
\begin{equation}
    F(z)=\frac{1}{2\pi i}
    \log\left(\frac{z-1}{z+1}\right),
\end{equation}
where the branch of the logarithm is chosen to ensure that $F(z)\to0$ at infinity. For $x\in(-1,1)$, the ratio
\begin{equation}
    \frac{x-1}{x+1}
\end{equation}
is negative. Approaching the interval from above or
below therefore gives different boundary values of
the logarithm,
\begin{align}
    F_+(x)&=
    \frac{1}{2\pi i}
    \left[
        \log\left|\frac{x-1}{x+1}\right|+i\pi
    \right],\\
    F_-(x)&=
    \frac{1}{2\pi i}
    \left[
        \log\left|\frac{x-1}{x+1}\right|-i\pi
    \right].
\end{align}
Taking the difference gives
\begin{equation}
    F_+(x)-F_-(x)=1,
\end{equation}
as required. Finally, for large $z$,
\begin{equation}
    F(z)
    =
    -\frac{1}{\pi i z}
    +O(z^{-3}),
\end{equation}
so the normalisation condition is also satisfied. This example illustrates that a familiar analytic
structure, namely the branch cut of a logarithm, can
equivalently be described in terms of a prescribed
jump across a contour.

\end{workedexample}

\subsection{Matrix-valued Riemann--Hilbert problems}

The preceding example involved a scalar analytic function
whose boundary values were related by an additive jump. We're now going to generalise this construction to \textit{matrix-valued} functions.
Let $\Sigma$ be an oriented contour in the complex plane,
and let $Y(z)$ be a matrix-valued function analytic away
from $\Sigma$. A multiplicative Riemann--Hilbert problem
consists of finding $Y(z)$ subject to conditions of the form
\begin{align}
    &Y(z)\text{ is analytic in }\mathbb C\setminus\Sigma,
    \\
    &Y_+(z)=Y_-(z)J(z),\qquad z\in\Sigma,
    \\
    &Y(z)\to I,\qquad z\to\infty,
\end{align}
possibly together with prescribed behaviour at the
endpoints or singular points of the contour. The matrix $J(z)$ is known as the \emph{jump matrix}.
The subscripts $+$ and $-$ refer to boundary values on the left and right sides, respectively, of the oriented contour. Unlike the scalar case, multiplication of jump matrices
is generally noncommutative. Matrix-valued Riemann--Hilbert
problems are therefore considerably richer than their scalar counterparts. Nevertheless, the underlying philosophy remains the same; rather than prescribing the function $Y(z)$ explicitly,
we can characterise it through its analytic properties, discontinuities and asymptotic behaviour. The remarkable observation of Fokas, Its and Kitaev is
that orthogonal polynomials can be characterised by a particularly simple $2\times2$ matrix-valued
Riemann--Hilbert problem.

\subsection{The Fokas--Its--Kitaev formulation}
\label{sec:FIK}

\subsubsection{Encoding orthogonality in an analytic function}

Let's return again to our familiar setting of a positive measure on the real line,
\begin{equation}
    \dd\mu(x)=w(x)\,\dd x,
\end{equation}
where we assume for the moment that $w(x)$ is smooth, strictly positive and sufficiently rapidly decreasing,
with finite moments of all orders.
Let $P_n(x)$ denote the monic orthogonal polynomials,
satisfying
\begin{equation}
    \ip{P_n}{P_m}_\mu
    =\int_{\mathbb R}P_n(x)P_m(x)w(x)\,\dd x
    =h_n\delta_{nm}.
\end{equation}
In particular $P_n(x)=x^n+\cdots$,
with orthogonality implying that
\begin{equation}
    \int_{\mathbb R}x^kP_n(x)w(x)\,\dd x=0,
    \qquad k=0,\ldots,n-1.
    \label{eq:RH_orthogonality}
\end{equation}
We would like to encode these $n$ orthogonality conditions
in the analytic properties of a single function. Motivated by our preceding discussion, consider the
Cauchy transform
\begin{equation}
    F_n(z)
    =
    \mathcal C[P_nw](z)
    =
    \frac{1}{2\pi i}
    \int_{\mathbb R}
    \frac{P_n(x)w(x)}{x-z}\,\dd x.
    \label{eq:Fn_Cauchy}
\end{equation}
By the Sokhotski--Plemelj formulae, its boundary values satisfy
\begin{equation}
        F_{n,+}(x)-F_{n,-}(x)=P_n(x)w(x).
    \label{eq:Fn_jump}
\end{equation}
In other words, the discontinuity of $F_n(z)$ encodes both the
orthogonal polynomial and its underlying weight. There is, however, a second important property of $F_n(z)$ which emerges when we examine its behaviour at infinity.
For large $z$, we may expand
\begin{equation}
    \frac{1}{x-z}
    =
    -\frac{1}{z}\frac{1}{1-x/z}
    \sim
    -\sum_{k=0}^{\infty}\frac{x^k}{z^{k+1}}.
\end{equation}
For unbounded support this should be understood as an asymptotic
expansion in appropriate sectors away from the real axis,
rather than necessarily as a convergent series. Substituting this expansion into \eqref{eq:Fn_Cauchy},
we obtain
\begin{equation}
    F_n(z)
    \sim
    -\frac{1}{2\pi i}
    \sum_{k=0}^{\infty}
    \frac{1}{z^{k+1}}
    \int_{\mathbb R}x^kP_n(x)w(x)\,\dd x.
    \label{eq:Fn_asymptotic}
\end{equation}
Now comes the crucial observation. By orthogonality, every integral appearing in this expansion vanishes
for $k<n$. The first potentially nonvanishing term therefore occurs at $k=n$:
\begin{equation}
    F_n(z)
    =
    -\frac{1}{2\pi i z^{n+1}}
    \int_{\mathbb R}x^nP_n(x)w(x)\,\dd x
    +O(z^{-n-2}).
\end{equation}
Recall that, since $P_n$ is monic, we can write
\begin{equation}
    x^n=P_n(x)+Q_{n-1}(x),
\end{equation}
where $Q_{n-1}$ has degree at most $n-1$. It follows that
\begin{align}
    \int_{\mathbb R}x^nP_n(x)w(x)\,\dd x
    &=
    \int_{\mathbb R}P_n(x)^2w(x)\,\dd x
    \nonumber\\
    &\quad+
    \int_{\mathbb R}Q_{n-1}(x)P_n(x)w(x)\,\dd x
    \nonumber\\
    &=h_n.
\end{align}
Consequently,
\begin{equation}
        F_n(z)
        =
        -\frac{h_n}{2\pi i}z^{-n-1}
        +O(z^{-n-2}).
    \label{eq:Fn_leading_asymptotics}
\end{equation}
This is a rather remarkable observation. A generic Cauchy
transform of an integrable function behaves as $z^{-1}$
at infinity. In contrast, the Cauchy transform of
$P_n(x)w(x)$ behaves as $z^{-n-1}$.
This enhanced rate of decay is a direct consequence of the $n$ orthogonality conditions
\eqref{eq:RH_orthogonality}. Conversely, suppose that $P_n$ is a monic polynomial of
degree $n$, and its Cauchy transform satisfies
\begin{equation}
    \mathcal C[P_nw](z)=O(z^{-n-1}).
\end{equation}
Comparing with \eqref{eq:Fn_asymptotic}, we see that the
coefficients of $z^{-1},z^{-2},\ldots,z^{-n}$ must all
vanish. This implies
\begin{equation}
    \int_{\mathbb R}x^kP_n(x)w(x)\,\dd x=0,
    \qquad k<n.
\end{equation}
This then establishes an equivalence:
\begin{equation}
    \boxed{
    \begin{gathered}
        P_n\text{ is orthogonal to all lower-degree
        polynomials}
        \\[3pt]
        \Updownarrow
        \\[3pt]
        \mathcal C[P_nw](z)=O(z^{-n-1}).
    \end{gathered}
    }
    \label{eq:RH_orthogonality_equivalence}
\end{equation}
This is the conceptual heart of the Riemann--Hilbert
formulation. Orthogonality, which was originally expressed
as a collection of real integrals, can equivalently be
expressed as an asymptotic condition on an analytic function in the complex plane.

\subsubsection{Constructing the matrix-valued function}

Let us now collect the polynomial $P_n(z)$ and its Cauchy
transform into a row vector,
\begin{equation}
    \bm Y_n^{(1)}(z)
    =
    \begin{pmatrix}
        P_n(z)&F_n(z)
    \end{pmatrix}.
\end{equation}
The polynomial $P_n(z)$ is entire, so its boundary values
agree across the real axis. The Cauchy transform, on the
other hand, satisfies the jump condition \eqref{eq:Fn_jump}.
Consequently,
\begin{align}
    \bm Y_{n,+}^{(1)}(x)
    &=
    \begin{pmatrix}
        P_n(x)&F_{n,-}(x)+P_n(x)w(x)
    \end{pmatrix}
    \nonumber\\
    &=
    \begin{pmatrix}
        P_n(x)&F_{n,-}(x)
    \end{pmatrix}
    \begin{pmatrix}
        1&w(x)\\
        0&1
    \end{pmatrix}.
\end{align}
Thus, the additive jump condition of the scalar Cauchy
transform has become a multiplicative matrix jump
condition,
\begin{equation}
    \bm Y_{n,+}^{(1)}(x)
    =
    \bm Y_{n,-}^{(1)}(x)
    \begin{pmatrix}
        1&w(x)\\
        0&1
    \end{pmatrix}.
\end{equation}
We would like to complete this row vector to an invertible
$2\times2$ matrix-valued function satisfying the same
jump condition. A natural candidate for the second row is
provided by the preceding orthogonal polynomial,
$P_{n-1}(z)$, and its Cauchy transform.\\

\noindent
Let us therefore introduce the matrix
\begin{equation}
    Y_n(z)
    =
    \begin{pmatrix}
        P_n(z)&F_n(z)\\
        c_{n-1}P_{n-1}(z)&c_{n-1}F_{n-1}(z)
    \end{pmatrix},
    \label{eq:RH_matrix_ansatz}
\end{equation}
where $c_{n-1}$ is a normalisation constant to be determined. Since both rows satisfy the same jump relation, the entire matrix satisfies
\begin{equation}
        Y_{n,+}(x)
        =
        Y_{n,-}(x)
        \begin{pmatrix}
            1&w(x)\\
            0&1
        \end{pmatrix}.
    \label{eq:FIK_jump}
\end{equation}
To determine the constant $c_{n-1}$, we examine the large-$z$
behaviour of each matrix entry. Monicity implies
\begin{align}
    P_n(z)&=z^n+O(z^{n-1}),\\
    P_{n-1}(z)&=z^{n-1}+O(z^{n-2}),
\end{align}
while \eqref{eq:Fn_leading_asymptotics} gives
\begin{align}
    F_n(z)&=
    -\frac{h_n}{2\pi i}z^{-n-1}
    +O(z^{-n-2}),\\
    F_{n-1}(z)&=
    -\frac{h_{n-1}}{2\pi i}z^{-n}
    +O(z^{-n-1}),,
\end{align}
so that
\begin{equation}
    Y_n(z)\sim
    \begin{pmatrix}
        z^n&
        -\dfrac{h_n}{2\pi i}z^{-n-1}\\[5pt]
        c_{n-1}z^{n-1}&
        -\dfrac{c_{n-1}h_{n-1}}{2\pi i}z^{-n}
    \end{pmatrix}.
\end{equation}
We choose the normalisation of the second row so that
\begin{equation}
    -\frac{c_{n-1}h_{n-1}}{2\pi i}=1,
\end{equation}
or, equivalently
\begin{equation}
    c_{n-1}=-\frac{2\pi i}{h_{n-1}}.
\end{equation}
With this choice, the matrix can be written as
\begin{equation}
        Y_n(z)=
        \begin{pmatrix}
            P_n(z)&\mathcal C[P_nw](z)\\[4pt]
            -\dfrac{2\pi i}{h_{n-1}}P_{n-1}(z)&
            -\dfrac{2\pi i}{h_{n-1}}
            \mathcal C[P_{n-1}w](z)
        \end{pmatrix}.
    \label{eq:FIK_solution}
\end{equation}
Introducing the third Pauli matrix,
\begin{equation}
    \sigma_3=
    \begin{pmatrix}
        1&0\\
        0&-1
    \end{pmatrix},
\end{equation}
into the mix, we may express its asymptotic behaviour compactly as
\begin{equation}
        Y_n(z)=
        \left(
            I+\frac{Y_1^{(n)}}{z}
            +O(z^{-2})
        \right)z^{n\sigma_3},
    \label{eq:FIK_normalisation}
\end{equation}
where
\begin{equation}
    z^{n\sigma_3}
    =
    \begin{pmatrix}
        z^n&0\\
        0&z^{-n}
    \end{pmatrix}.
\end{equation}
The matrix-valued function constructed above therefore
satisfies an analyticity condition, a multiplicative
jump condition and an asymptotic normalisation condition, bringing us naturally to a matrix-valued
Riemann--Hilbert problem.

\subsubsection{The Riemann--Hilbert characterisation}

Now let's collect the preceding results into a precise mathematical statement.

\medskip
\noindent
\textbf{Theorem (Fokas--Its--Kitaev).}
\textit{Let $w(x)$ be a positive, sufficiently regular weight
on the real line with finite moments of all orders.
For each integer $n\geq1$, consider the following
Riemann--Hilbert problem:}

\begin{enumerate}
    \item \textbf{Analyticity:}
    \textit{$Y_n(z)$ is a $2\times2$ matrix-valued function
    analytic in $\mathbb C\setminus\mathbb R$}.

    \item \textbf{Jump condition:}
    \textit{Its boundary values satisfy}
    \begin{equation}
        Y_{n,+}(x)
        =
        Y_{n,-}(x)
        \begin{pmatrix}
            1&w(x)\\
            0&1
        \end{pmatrix}.
    \end{equation}

    \item \textbf{Normalisation:}
    \textit{As $z\to\infty$},
    \begin{equation}
        Y_n(z)
        =
        \left(I+O(z^{-1})\right)z^{n\sigma_3}.
    \end{equation}
\end{enumerate}
\textit{Under the appropriate regularity conditions on its boundary
values, this problem has a unique solution, given by
\eqref{eq:FIK_solution}}.

\medskip
\noindent
The existence of the solution has already been established
by our explicit construction. We will now show uniqueness
and explain why the converse statement is equally important.

\paragraph{The determinant of the solution.} Taking the determinant of the jump condition,
\begin{equation}
    \det Y_{n,+}(x)
    =
    \det Y_{n,-}(x)
    \det
    \begin{pmatrix}
        1&w(x)\\
        0&1
    \end{pmatrix}.
\end{equation}
Since the jump matrix has unit determinant,
\begin{equation}
    \det Y_{n,+}(x)=\det Y_{n,-}(x)\,,
\end{equation}
and $\det Y_n(z)$ has no jump across the real axis. With our assumed regularity conditions, it extends to
an entire function. Furthermore, the asymptotic normalisation implies
\begin{align}
    \det Y_n(z)
    &=
    \det\left(I+O(z^{-1})\right)
    \det z^{n\sigma_3}
    \nonumber\\
    &=1+O(z^{-1}),
\end{align}
because
\begin{equation}
    \det z^{n\sigma_3}=z^nz^{-n}=1.
\end{equation}
By Liouville's theorem then, we conclude that
\begin{equation}
    \det Y_n(z)=1.
    \label{eq:RH_unit_determinant}
\end{equation}
In particular, $Y_n(z)$ is invertible everywhere in
its domain of analyticity.

\paragraph{Uniqueness.} Suppose now that $Y_n(z)$ and $\widetilde Y_n(z)$ are two
solutions of the same Riemann--Hilbert problem. Consider
the matrix-valued function
\begin{equation}
    R(z)=\widetilde Y_n(z)Y_n(z)^{-1}.
\end{equation}
Denoting the jump matrix by $J(x)$, we have
\begin{align}
    R_+(x)
    &=
    \widetilde Y_{n,+}(x)Y_{n,+}(x)^{-1}
    \nonumber\\
    &=
    \widetilde Y_{n,-}(x)J(x)
    \left[Y_{n,-}(x)J(x)\right]^{-1}
    \nonumber\\
    &=
    \widetilde Y_{n,-}(x)J(x)J(x)^{-1}
    Y_{n,-}(x)^{-1}
    \nonumber\\
    &=
    \widetilde Y_{n,-}(x)Y_{n,-}(x)^{-1}
    \nonumber\\
    &=R_-(x).
\end{align}
The jump has therefore disappeared.
Consequently, subject to the prescribed contour regularity,
$R(z)$ extends to an entire matrix-valued function. Using the normalisation at infinity,
\begin{align}
    R(z)
    &=
    \left(I+O(z^{-1})\right)z^{n\sigma_3}
    \left[
        \left(I+O(z^{-1})\right)z^{n\sigma_3}
    \right]^{-1}
    \nonumber\\
    &=I+O(z^{-1}).
\end{align}

Applying Liouville's theorem to each matrix entry gives $R(z)= I$ and hence
\begin{equation}
    \widetilde Y_n(z)=Y_n(z).
\end{equation}
This establishes uniqueness.

\paragraph{Recovering orthogonality.}
Until now, we have constructed the matrix $Y_n(z)$ from a known orthogonal polynomial sequence. Let's see if we can reverse the logic. Suppose that we are given a solution of the Riemann--Hilbert problem, without any prior knowledge
of the corresponding orthogonal polynomials. Write
\begin{equation}
    Y_n(z)=
    \begin{pmatrix}
        Y_{11}(z)&Y_{12}(z)\\
        Y_{21}(z)&Y_{22}(z)
    \end{pmatrix}.
\end{equation}
The triangular jump matrix implies that the first column
has no discontinuity across the real axis so that $ Y_{11,+}(x)=Y_{11,-}(x)$. Therefore, $Y_{11}(z)$ extends to an entire function. The normalisation at infinity further implies that
\begin{equation}
    Y_{11}(z)=z^n+O(z^{n-1}).
\end{equation}
An entire function with this polynomial growth must itself be a polynomial. Consequently, $Y_{11}(z)$
is a monic polynomial of degree $n$.
Now let's examine the second entry in the first row. Its
jump condition is
\begin{equation}
    Y_{12,+}(x)-Y_{12,-}(x)
    =Y_{11}(x)w(x)\,,
\end{equation}
and its decay at infinity is
\begin{equation}
    Y_{12}(z)=O(z^{-n-1}).
\end{equation}
By uniqueness of the corresponding scalar additive
Riemann--Hilbert problem,
\begin{equation}
    Y_{12}(z)=\mathcal C[Y_{11}w](z).
\end{equation}
But we already established in
\eqref{eq:RH_orthogonality_equivalence} that the decay
condition $O(z^{-n-1})$ implies
\begin{equation}
    \int_{\mathbb R}x^kY_{11}(x)w(x)\,\dd x=0,
    \qquad k=0,\ldots,n-1.
\end{equation}
Thus, $Y_{11}(z)$ is a monic polynomial of degree $n$
orthogonal to every polynomial of lower degree. By uniqueness of the monic orthogonal polynomials then,
\begin{equation}
    Y_{11}(z)=P_n(z).
\end{equation}
The other matrix entries can be recovered in the same way. This establishes that orthogonal polynomial are more than just a spectator to the Riemann--Hilbert problem; it is in fact an independent and equivalent  characterisation of them.

\subsection{Extracting information from the
Riemann--Hilbert solution}
\label{sec:RH_extraction}

The preceding construction would be little more than an
elegant reformulation were it not for the fact that many
of the quantities of interest in orthogonal polynomial
theory can be extracted directly from the asymptotic
expansion of $Y_n(z)$. Recall that
\begin{equation}
    Y_n(z)=
    \left(
        I+\frac{Y_1^{(n)}}{z}
        +\frac{Y_2^{(n)}}{z^2}
        +\cdots
    \right)z^{n\sigma_3}.
    \label{eq:RH_full_expansion}
\end{equation}
Writing out the first correction explicitly, we find
\begin{equation}
    Y_n(z)
    =
    \begin{pmatrix}
        1+\dfrac{(Y_1^{(n)})_{11}}{z}+\cdots&
        \dfrac{(Y_1^{(n)})_{12}}{z}+\cdots\\[6pt]
        \dfrac{(Y_1^{(n)})_{21}}{z}+\cdots&
        1+\dfrac{(Y_1^{(n)})_{22}}{z}+\cdots
    \end{pmatrix}
    \begin{pmatrix}
        z^n&0\\
        0&z^{-n}
    \end{pmatrix}.
\end{equation}
Comparing the upper-right entry with the known
asymptotics of the Cauchy transform where,
\begin{equation}
    Y_{12}(z)
    =
    -\frac{h_n}{2\pi i}z^{-n-1}
    +O(z^{-n-2}),
\end{equation}
we find
\begin{equation}
        (Y_1^{(n)})_{12}
        =-\frac{h_n}{2\pi i}.
    \label{eq:Y12_norm}
\end{equation}
Similarly, the lower-left entry satisfies
\begin{align}
    Y_{21}(z)
    &=
    -\frac{2\pi i}{h_{n-1}}P_{n-1}(z)
    \nonumber\\
    &=
    -\frac{2\pi i}{h_{n-1}}z^{n-1}
    +O(z^{n-2}),
\end{align}
so that
\begin{equation}
        (Y_1^{(n)})_{21}
        =-\frac{2\pi i}{h_{n-1}}.
    \label{eq:Y21_norm}
\end{equation}
Multiplying \eqref{eq:Y12_norm} and \eqref{eq:Y21_norm},
we obtain
\begin{equation}
    (Y_1^{(n)})_{12}(Y_1^{(n)})_{21}
    =\frac{h_n}{h_{n-1}}.
\end{equation}
But we already know that
\begin{equation}
    b_n^2=\frac{h_n}{h_{n-1}}.
\end{equation}
Consequently,
\begin{equation}
    \boxed{
        b_n^2=
        (Y_1^{(n)})_{12}(Y_1^{(n)})_{21}.
    }
    \label{eq:RH_b_n}
\end{equation}
This is perhaps the most important equation of the lecture for applications to Krylov complexity. It tells us that the off-diagonal recurrence coefficient can be recovered from the first subleading term in the large-$z$ expansion of the Riemann--Hilbert solution. The diagonal recurrence coefficient can be extracted in a similarly direct manner. Write the monic orthogonal polynomial as
\begin{equation}
    P_n(z)=z^n+\gamma_nz^{n-1}+\cdots.
\end{equation}
Comparing with the upper-left entry of
\eqref{eq:RH_full_expansion}, we have
\begin{equation}
    \gamma_n=(Y_1^{(n)})_{11}.
\end{equation}
Now recall the, by now famous in these lectures, monic three-term recurrence,
\begin{equation}
    zP_n(z)
    =
    P_{n+1}(z)+a_nP_n(z)+b_n^2P_{n-1}(z).
\end{equation}
Comparing the coefficients of $z^n$ on both sides gives
\begin{equation}
    \gamma_n=\gamma_{n+1}+a_n.
\end{equation}
Therefore,
\begin{equation}
    \boxed{
        a_n=
        (Y_1^{(n)})_{11}
        -(Y_1^{(n+1)})_{11}.
    }
    \label{eq:RH_a_n}
\end{equation}
Together, \eqref{eq:RH_b_n} and \eqref{eq:RH_a_n}
establish that the Jacobi matrix associated with the
orthogonal polynomial sequence is encoded in the
large-$z$ expansion of the Riemann--Hilbert solution. In particular, if we can determine the asymptotic
behaviour of $Y_1^{(n)}$ as $n\to\infty$, we can
determine the large-degree behaviour of the
recurrence coefficients.

\begin{workedexample}{The Gaussian Riemann--Hilbert problem}

Consider the normalised Gaussian measure
\begin{equation}
    w(x)=\frac{1}{\sqrt{2\pi}}e^{-x^2/2}.
\end{equation}
The first two monic orthogonal polynomials are
\begin{equation}
    P_0(x)=1,\qquad P_1(x)=x,
\end{equation}
with squared norms
\begin{equation}
    h_0=h_1=1.
\end{equation}
The matrix associated with the degree-one
Riemann--Hilbert problem is therefore
\begin{equation}
    Y_1(z)=
    \begin{pmatrix}
        z&\mathcal C[xw](z)\\
        -2\pi i&-2\pi i\,\mathcal C[w](z)
    \end{pmatrix}.
\end{equation}
Using the Gaussian moments $\mu_0=1$, $\mu_1=0$,
$\mu_2=1$ and $\mu_3=0$, the relevant Cauchy transforms
have the asymptotic expansions
\begin{align}
    \mathcal C[w](z)
    &=
    -\frac{1}{2\pi i}
    \left[
        \frac1z+\frac1{z^3}+O(z^{-5})
    \right],\\
    \mathcal C[xw](z)
    &=
    -\frac{1}{2\pi i}
    \left[
        \frac1{z^2}+\frac3{z^4}+O(z^{-6})
    \right].
\end{align}
Consequently, writing
\begin{equation}
    Y_1(z)
    =
    \left(I+\frac{Y_1^{(1)}}{z}+\cdots\right)
    z^{\sigma_3},
\end{equation}
we identify
\begin{equation}
    Y_1^{(1)}
    =
    \begin{pmatrix}
        0&-\dfrac{1}{2\pi i}\\[4pt]
        -2\pi i&0
    \end{pmatrix}.
\end{equation}
The recurrence coefficient is therefore
\begin{align}
    b_1^2
    &=
    (Y_1^{(1)})_{12}(Y_1^{(1)})_{21}
    \nonumber\\
    &=
    \left(-\frac1{2\pi i}\right)(-2\pi i)
    \nonumber\\
    &=1.
\end{align}
Thus, $b_1=1$, in agreement with the recurrence
coefficient obtained by Gram--Schmidt orthogonalisation. More generally, for the monic probabilists' Hermite
polynomials, $h_n=n!$. Consequently,
\begin{equation}
    (Y_1^{(n)})_{12}=-\frac{n!}{2\pi i},
    \qquad
    (Y_1^{(n)})_{21}=-\frac{2\pi i}{(n-1)!}.
\end{equation}
Taking the product immediately yields
$b_n^2=n$. Although we have used the known Hermite norms in this
example, the purpose of the Riemann--Hilbert method is
precisely to extract the corresponding matrix coefficients
when the norms are not known explicitly.

\end{workedexample}

\subsubsection{The recurrence relation as a discrete
evolution equation}

There is actually another useful way to understand the three-term recurrence within the Riemann--Hilbert formulation. Consider the matrix
\begin{equation}
    A_n(z)=Y_{n+1}(z)Y_n(z)^{-1}.
\end{equation}
Notice that $Y_n$ and $Y_{n+1}$ satisfy precisely
the same jump condition. The jump matrix depends
on the weight $w(x)$, but not on the degree of the polynomial. Consequently,
\begin{align}
    A_{n,+}(x)
    &=
    Y_{n+1,-}(x)J(x)
    [Y_{n,-}(x)J(x)]^{-1}
    \nonumber\\
    &=Y_{n+1,-}(x)Y_{n,-}(x)^{-1}
    \nonumber\\
    &=A_{n,-}(x).
\end{align}
This means that, $A_n(z)$ has no jump across the real axis and
extends to an entire matrix-valued function. To determine its polynomial growth, we can use
\eqref{eq:RH_full_expansion},
\begin{align}
    A_n(z)
    &=
    \left(I+\frac{Y_1^{(n+1)}}{z}+\cdots\right)
    z^{\sigma_3}
    \left(I-\frac{Y_1^{(n)}}{z}+\cdots\right).
\end{align}
Introducing the orthogonal spectral projectors of $\sigma_3$,
\begin{eqnarray}
    E_{11}=\frac{I+\sigma_3}{2},
    \qquad
    E_{22}=\frac{I-\sigma_3}{2}.
\end{eqnarray}
we may write
\begin{equation}
    z^{\sigma_3}=zE_{11}+z^{-1}E_{22}.
\end{equation}
It then follows that
\begin{equation}
    A_n(z)
    =
    zE_{11}
    +Y_1^{(n+1)}E_{11}
    -E_{11}Y_1^{(n)}
    +O(z^{-1}).
\end{equation}
Since $A_n(z)$ is entire, the negative powers of
$z$ must vanish identically. Consequently,
\begin{equation}
    A_n(z)
    =
    \begin{pmatrix}
        z+(Y_1^{(n+1)})_{11}-(Y_1^{(n)})_{11}
        &-(Y_1^{(n)})_{12}\\
        (Y_1^{(n+1)})_{21}&0
    \end{pmatrix}.
\end{equation}
Using the extraction formulae obtained above,
we arrive at
\begin{equation}
        A_n(z)
        =
        \begin{pmatrix}
            z-a_n&\dfrac{h_n}{2\pi i}\\[5pt]
            -\dfrac{2\pi i}{h_n}&0
        \end{pmatrix}.
    \label{eq:RH_transfer_matrix}
\end{equation}
Thus, the sequence of Riemann--Hilbert solutions
obeys the discrete matrix evolution equation
\begin{equation}
    Y_{n+1}(z)=A_n(z)Y_n(z).
    \label{eq:RH_discrete_evolution}
\end{equation}
Let's examine the first entry of this matrix equation. Using the explicit first column of $Y_n$, we get
\begin{align}
    P_{n+1}(z)
    &=
    (z-a_n)P_n(z)
    +\frac{h_n}{2\pi i}
    \left(-\frac{2\pi i}{h_{n-1}}\right)
    P_{n-1}(z)
    \nonumber\\
    &=
    (z-a_n)P_n(z)
    -\frac{h_n}{h_{n-1}}P_{n-1}(z)
    \nonumber\\
    &=
    (z-a_n)P_n(z)-b_n^2P_{n-1}(z).
\end{align}
This recovers the three-term recurrence as a direct
consequence of the analytic structure of the Riemann--Hilbert problem. From this perspective, the polynomial degree $n$ plays
the role of a discrete evolution parameter, while
$A_n(z)$ acts as a transfer matrix.
This observation is also the starting point for deeper
connections between orthogonal polynomials and integrable
systems. If the weight depends on additional continuous
parameters, compatibility between the discrete evolution
in $n$ and the continuous parameter evolution can give rise to nonlinear integrable equations.

\subsubsection{The Christoffel--Darboux kernel revisited}

In Lecture I, we introduced the Christoffel--Darboux
kernel,
\begin{equation}
    K_n(x,y)
    =\sum_{k=0}^{n-1}p_k(x)p_k(y),
\end{equation}
and established the identity
\begin{equation}
    K_n(x,y)
    =
    \frac{
        P_n(x)P_{n-1}(y)-P_{n-1}(x)P_n(y)
    }{h_{n-1}(x-y)}.
    \label{eq:CD_monic_RH}
\end{equation}
We will now show that this kernel also has a particularly
compact representation in terms of the Riemann--Hilbert solution. Recall first that $\det Y_n(z)=1$. Consequently, its inverse
is given by
\begin{equation}
    Y_n(z)^{-1}
    =
    \begin{pmatrix}
        Y_{22}(z)&-Y_{12}(z)\\
        -Y_{21}(z)&Y_{11}(z)
    \end{pmatrix}.
\end{equation}
Consider the $(2,1)$ matrix element of the product
$Y_n(y)^{-1}Y_n(x)$,
\begin{align}
    \left[Y_n(y)^{-1}Y_n(x)\right]_{21}
    &=
    -Y_{21}(y)Y_{11}(x)
    +Y_{11}(y)Y_{21}(x).
\end{align}
Using
\begin{equation}
    Y_{11}(z)=P_n(z),
    \qquad
    Y_{21}(z)=-\frac{2\pi i}{h_{n-1}}P_{n-1}(z),
\end{equation}
we find
\begin{align}
    &\left[Y_n(y)^{-1}Y_n(x)\right]_{21}
    \nonumber\\
    &\qquad=
    \frac{2\pi i}{h_{n-1}}
    \left[
        P_n(x)P_{n-1}(y)
        -P_{n-1}(x)P_n(y)
    \right].
\end{align}

Comparing with \eqref{eq:CD_monic_RH}, we therefore
obtain
\begin{equation}
        K_n(x,y)=
        \frac{1}{2\pi i(x-y)}
        \begin{pmatrix}0&1\end{pmatrix}
        Y_{n,+}(y)^{-1}Y_{n,+}(x)
        \begin{pmatrix}1\\0\end{pmatrix}.
    \label{eq:RH_CD_kernel}
\end{equation}
Here the boundary values are taken consistently on the upper side of the real axis. The expression is unchanged if lower boundary values are used. It is also useful to introduce the weighted kernel
\begin{equation}
    \widehat K_n(x,y)
    =
    \sqrt{w(x)w(y)}K_n(x,y).
\end{equation}
Unlike $K_n$, which acts as an integral kernel with
respect to the measure $\dd\mu$, the weighted kernel
acts with respect to a Lebesgue measure. In random matrix theory, $\widehat K_n(x,y)$ governs
the eigenvalue correlation functions of the unitary
ensemble associated with the weight $w(x)$. The Riemann--Hilbert representation therefore provides
a common analytic framework for computing recurrence
coefficients, polynomial norms, projection kernels and
random matrix correlation functions.
All of these quantities are encoded in the same
$2\times2$ matrix-valued analytic function.

\subsection{Asymptotic
analysis}
\label{sec:RH_asymptotic_analysis}

The Riemann--Hilbert problem constructed above provides
an exact characterisation of orthogonal polynomials.
However, an exact reformulation of a problem does not necessarily make it easier to solve. To appreciate the power of the Riemann--Hilbert
formulation, we must examine what happens in the large-degree limit.
To this end, recall that the matrix $Y_n(z)$ satisfies the jump
condition
\begin{equation}
    Y_{n,+}(x)
    =
    Y_{n,-}(x)
    \begin{pmatrix}
        1&w(x)\\
        0&1
    \end{pmatrix},
\end{equation}
together with the asymptotic normalisation
\begin{equation}
    Y_n(z)=
    \left(I+O(z^{-1})\right)z^{n\sigma_3}.
\end{equation}
Notice also that the degree $n$ enters explicitly through the normalisation at infinity. As $n$ becomes large, the two diagonal entries of $z^{n\sigma_3}$ exhibit
very different behaviours. The problem is therefore not immediately amenable to
a straightforward expansion in powers of $1/n$.
We need to transform it into an equivalent problem in which the large parameter appears in a more
manageable form. The systematic procedure for accomplishing this is
known as the \emph{Deift--Zhou nonlinear steepest
descent method}
\cite{DeiftZhou1993,Deift1999,DeiftEtAl1999}. Before introducing this method, we must first understand
a mathematical object that plays a central role in the asymptotic analysis; the equilibrium measure.

\subsubsection{Fixed and varying weights}

For the remainder of this lecture, it will be convenient to consider orthogonal polynomials associated with weights of the form
\begin{equation}
    w_N(x)=e^{-NV(x)},
    \label{eq:RH_varying_weight}
\end{equation}
where $V(x)$ is a real confining potential and $N$ is a large positive integer. Notice that this weight depends explicitly on an
additional parameter $N$. In principle, we have two
independent parameters in the degree $n$ of the orthogonal polynomial and the parameter $N$ appearing
in the weight. For simplicity, much of our discussion will concern
the diagonal limit
\begin{equation}
    n=N\to\infty.
\end{equation}
At first sight, the introduction of a varying weight
may appear rather artificial. In applications to Krylov complexity, the spectral weight is generally fixed by the physical system and the choice of initial operator. Why, then, should we study a weight that depends on polynomial degree? The answer is that a varying weight arises naturally
when we rescale the spectral variable to follow the
large-degree behaviour of the orthogonal polynomials.\\

\noindent
Consider, for example, the fixed weight
\begin{equation}
    w(\omega)=e^{-c|\omega|^m},
    \qquad c>0,\quad m>0.
\end{equation}
The zeros of the corresponding orthogonal polynomials
typically explore progressively larger values of
$|\omega|$ as the polynomial degree increases. So now if we introduce the rescaled variable
\begin{equation}
    \omega=s_Nx,
    \qquad
    s_N=\left(\frac{N}{c}\right)^{1/m}\,,
\end{equation}
then
\begin{equation}
    w(s_Nx)
    =
    e^{-cs_N^m|x|^m}
    =
    e^{-N|x|^m}.
\end{equation}
So, after rescaling the spectral variable, the fixed-weight problem becomes a varying-weight problem with
\begin{equation}
    V(x)=|x|^m.
\end{equation}
The rescaling must, however, be taken into account
when we recover the original recurrence coefficients. To see how to do this, let $P_k(\omega)$ be the monic orthogonal polynomials associated with the original weight, and define
\begin{equation}
    \widetilde P_{k,N}(x)
    =s_N^{-k}P_k(s_Nx).
\end{equation}
For every fixed $N$, these are monic polynomials in
$x$, orthogonal with respect to the rescaled measure. Substituting $\omega=s_Nx$ into the original recurrence
relation,
\begin{equation}
    \omega P_k(\omega)
    =
    P_{k+1}(\omega)+a_kP_k(\omega)
    +b_k^2P_{k-1}(\omega),
\end{equation}
and dividing by $s_N^{k+1}$, we find
\begin{equation}
    x\widetilde P_{k,N}(x)
    =
    \widetilde P_{k+1,N}(x)
    +\frac{a_k}{s_N}\widetilde P_{k,N}(x)
    +\frac{b_k^2}{s_N^2}\widetilde P_{k-1,N}(x).
\end{equation}
The recurrence coefficients of the rescaled system
are therefore
\begin{equation}
        \widetilde a_{k,N}=\frac{a_k}{s_N},
        \qquad
        \widetilde b_{k,N}=\frac{b_k}{s_N}.
    \label{eq:RH_rescaled_coefficients}
\end{equation}
In particular, if the diagonal coefficient
$\widetilde b_{N,N}$ approaches a nonzero constant
as $N\to\infty$, then $ b_N\sim s_N\widetilde b_{N,N}$. For the exponential-power weight considered above, this immediately suggests the scaling
\begin{equation}
    b_N\propto N^{1/m}.
\end{equation}
Determining the proportionality constant, and establishing the conditions under which this asymptotic scaling is valid, will require a more careful analysis.
Nevertheless, we have already encountered an important principle; the large-degree growth of
the recurrence coefficients is closely related to the natural rescaling of the spectral variable.

\subsection{Equilibrium measures and logarithmic
potential theory}
\label{sec:RH_equilibrium_measure}

\subsubsection{Hankel determinants as partition functions}

Recall from Lecture II that the Hankel determinant associated with a measure $\dd\mu(x)=w(x)\dd x$ is
\begin{equation}
    D_n=\det[\mu_{j+k}]_{j,k=0}^{n-1},
\end{equation}
where
\begin{equation}
    \mu_k=\int_{\mathbb R}x^kw(x)\,\dd x.
\end{equation}
There is a useful integral representation of this
determinant. To derive it, recall the Vandermonde
determinant,
\begin{equation}
    \Delta(x_1,\ldots,x_n)
    =
    \det[x_i^{j-1}]_{i,j=1}^{n}
    =
    \prod_{i<j}(x_j-x_i).
\end{equation}
Consider the integral
\begin{equation}
    I_n=
    \int_{\mathbb R^n}
    \Delta(x_1,\ldots,x_n)^2
    \prod_{i=1}^{n}w(x_i)\,\dd x_i.
\end{equation}
Expanding each determinant as a sum over permutations,
\begin{equation}
    \Delta(x_1,\ldots,x_n)
    =
    \sum_{\pi\in S_n}\operatorname{sgn}(\pi)
    \prod_{i=1}^{n}x_i^{\pi(i)-1},
\end{equation}
we get
\begin{align}
    I_n
    &=
    \sum_{\pi,\rho\in S_n}
    \operatorname{sgn}(\pi)\operatorname{sgn}(\rho)
    \prod_{i=1}^{n}
    \int_{\mathbb R}
    x_i^{\pi(i)+\rho(i)-2}
    w(x_i)\,\dd x_i
    \nonumber\\
    &=
    \sum_{\pi,\rho\in S_n}
    \operatorname{sgn}(\pi)\operatorname{sgn}(\rho)
    \prod_{i=1}^{n}
    \mu_{\pi(i)+\rho(i)-2}.
\end{align}
For each fixed permutation $\pi$, relabel the product
using $j=\pi(i)$ and define the relative permutation $\sigma=\rho\circ\pi^{-1}$. Since
\begin{equation}
    \operatorname{sgn}(\pi)\operatorname{sgn}(\rho)
    =\operatorname{sgn}(\sigma),
\end{equation}
the sum becomes
\begin{align}
    I_n
    &=
    \sum_{\pi\in S_n}
    \sum_{\sigma\in S_n}
    \operatorname{sgn}(\sigma)
    \prod_{j=1}^{n}\mu_{j+\sigma(j)-2}
    \nonumber\\
    &=n!\det[\mu_{j+k}]_{j,k=0}^{n-1}\,,
\end{align}
and hence
\begin{equation}
    \boxed{
        D_n=
        \frac{1}{n!}
        \int_{\mathbb R^n}
        \prod_{i<j}(x_i-x_j)^2
        \prod_{i=1}^{n}w(x_i)\,\dd x_i.
    }
    \label{eq:RH_Hankel_integral}
\end{equation}
This identity is a special case of \textbf{Andr\'eief's
integration formula}. For a theoretical physicist, the expression on the right-hand side should look rather familiar. It is,
up to conventional normalisation factors, the eigenvalue partition function of a unitary invariant
random matrix ensemble! We have therefore established a remarkable
connection between orthogonal polynomial theory and statistical mechanics.

\subsubsection{The Coulomb gas interpretation}

Now let's specialise to the varying weight
\begin{equation}
    w_N(x)=e^{-NV(x)}
\end{equation}
and consider the diagonal limit $n=N$. The corresponding Hankel determinant can be written
as
\begin{equation}
    D_{N,N}
    =
    \frac{1}{N!}
    \int_{\mathbb R^N}
    e^{-N\sum_{i=1}^{N}V(x_i)}
    \prod_{i<j}(x_i-x_j)^2
    \prod_{i=1}^{N}\dd x_i.
\end{equation}
Using
\begin{equation}
    \prod_{i<j}(x_i-x_j)^2
    =
    \exp\left[
        2\sum_{i<j}\log|x_i-x_j|
    \right],
\end{equation}
we obtain
\begin{equation}
    D_{N,N}
    =
    \frac{1}{N!}
    \int_{\mathbb R^N}
    e^{-\mathcal E_N(x_1,\ldots,x_N)}
    \prod_{i=1}^{N}\dd x_i,
\end{equation}
where
\begin{equation}
        \mathcal E_N
        =
        N\sum_{i=1}^{N}V(x_i)
        -2\sum_{i<j}\log|x_i-x_j|.
    \label{eq:RH_coulomb_gas}
\end{equation}
This expression also admits a statistical mechanical
interpretation. The variables $x_i$ may be thought of as the positions of particles on the real line,
subject to two competing effects:
\begin{enumerate}
    \item an external confining potential $V(x)$,
    which tends to keep the particles in a bounded
    region;
    \item a logarithmically repulsive interaction,
    which prevents the particles from accumulating
    at the same point.
\end{enumerate}
As two particles approach one another,
\begin{equation}
    -\log|x_i-x_j|\to+\infty.
\end{equation}
The interaction therefore strongly suppresses
coincident configurations. To study the large-$N$ limit, we can introduce the empirical
probability measure
\begin{equation}
    \rho_N(x)=\frac1N\sum_{j=1}^{N}\delta(x-x_j).
\end{equation}
The first term in \eqref{eq:RH_coulomb_gas} can be
expressed exactly as
\begin{equation}
    N\sum_{i=1}^{N}V(x_i)
    =N^2\int V(x)\rho_N(x)\,\dd x.
\end{equation}
The interaction term can similarly be expressed as
a double integral, provided that the divergent
self-interaction terms $i=j$ are excluded. In the continuum limit, suppose that $\rho_N$
approaches a sufficiently regular density
$\rho(x)$. The leading-order energy per $N^2$
is then described by the functional
\begin{equation}
        \mathcal E[\rho]
        =
        \int_{\mathbb R}V(x)\rho(x)\,\dd x
        -
        \iint_{\mathbb R^2}
        \log|x-y|\rho(x)\rho(y)\,
        \dd x\,\dd y.
    \label{eq:RH_equilibrium_energy}
\end{equation}
The density must satisfy
\begin{equation}
    \rho(x)\geq0,
    \qquad
    \int_{\mathbb R}\rho(x)\,\dd x=1.
\end{equation}
At large $N$, the dominant configurations in the
partition function are those that minimise the
energy functional \eqref{eq:RH_equilibrium_energy}.
The minimising probability measure is known as the
\textit{equilibrium measure} associated with the
potential $V(x)$. More generally, the equilibrium problem may be
formulated directly over probability measures, without assuming in advance that they possess
densities. Under standard confinement assumptions, for example
\begin{equation}
    V(x)-2\log|x|\to+\infty,
    \qquad |x|\to\infty,
\end{equation}
the logarithmic equilibrium problem has a unique
minimiser. It is also important to distinguish the equilibrium
measure from the original orthogonality measure,
\begin{equation}
    \dd\mu_N(x)=e^{-NV(x)}\,\dd x,
\end{equation}
which defines the inner product and the orthogonal
polynomial system. The equilibrium measure,
\begin{equation}
    \dd\nu_V(x)=\rho_V(x)\,\dd x,
\end{equation}
describes the large-$N$ collective distribution associated with the logarithmically repelling auxiliary particles. In appropriate regular settings, it also describes the limiting zero distribution of the orthogonal polynomials. These two measures need not resemble one another. Indeed, the original weight may have support on the entire real line, while the equilibrium measure has compact support.

\subsubsection{The equilibrium conditions}

We can now go ahead and determine the equation satisfied by the
equilibrium density $\rho_V(x)$.
We start by imposing the normalisation constraint, which we can do by introducing
a Lagrange multiplier $\ell$ through
\begin{equation}
    \widetilde{\mathcal E}[\rho]
    =
    \mathcal E[\rho]
    -\ell\left(\int\rho(x)\,\dd x-1\right).
\end{equation}
Now consider a small variation
\begin{equation}
    \rho(x)\longrightarrow\rho(x)+\epsilon\eta(x)\,,
\end{equation}
under which the variation of the external potential contributes
\begin{equation}
    \delta\mathcal E_{\rm ext}
    =
    \epsilon\int V(x)\eta(x)\,\dd x.
\end{equation}
For the logarithmic interaction, we have
\begin{align}
    \delta\mathcal E_{\rm int}
    &=
    -\epsilon
    \iint\log|x-y|
    \big[
        \eta(x)\rho(y)+\rho(x)\eta(y)
    \big]\,\dd x\,\dd y
    \nonumber\\
    &=
    -2\epsilon\int\eta(x)
    \left[
        \int\log|x-y|\rho(y)\,\dd y
    \right]\dd x,
\end{align}
where we used the symmetry of the interaction kernel. Consequently,
\begin{align}
    \delta\widetilde{\mathcal E}
    =
    \epsilon\int
    \left[
        V(x)-2\int\log|x-y|\rho(y)\,\dd y-\ell
    \right]\eta(x)\,\dd x.
\end{align}
On the interior of the support, where the density
is positive and sufficiently small variations of
either sign are admissible, stationarity requires
\begin{equation}
        V(x)-2\int\log|x-y|\rho_V(y)\,\dd y
        =\ell.
    \label{eq:RH_Euler_Lagrange}
\end{equation}
Outside the support, the positivity constraint prevents us from making arbitrary variations. Nevertheless, transferring a small amount of mass
from the support to a point outside it cannot lower the energy. This gives the variational inequality
\begin{equation}
        V(x)-2\int\log|x-y|\rho_V(y)\,\dd y
        \geq\ell.
    \label{eq:RH_Euler_Lagrange_inequality}
\end{equation}
Equations \eqref{eq:RH_Euler_Lagrange} and
\eqref{eq:RH_Euler_Lagrange_inequality} constitute
the equilibrium conditions of logarithmic potential
theory, with the usual potential-theoretic qualifications
when the measures or potentials are less regular. There is also a neat  physical interpretation. Define
the effective potential
\begin{equation}
    V_{\rm eff}(x)
    =
    V(x)-2\int\log|x-y|\rho_V(y)\,\dd y.
\end{equation}
The effective potential is constant on the support
of the equilibrium measure and cannot be smaller
outside it. The particles therefore distribute themselves
until the external confining force is balanced by
the collective repulsive force. Differentiating \eqref{eq:RH_Euler_Lagrange}
with respect to $x$ in the interior of the support,
we obtain
\begin{equation}
        V'(x)
        =
        2\operatorname{PV}
        \int_{\mathbb R}
        \frac{\rho_V(y)}{x-y}\,\dd y.
    \label{eq:RH_singular_integral}
\end{equation}
This singular integral equation will be particularly useful in constructing equilibrium densities
explicitly.

\begin{workedexample}{The equilibrium measure of a
quadratic potential}

Consider the confining potential
\begin{equation}
    V(x)=\frac{x^2}{2}.
\end{equation}
The corresponding equilibrium equation is
\begin{equation}
    x=
    2\operatorname{PV}
    \int_{\mathbb R}\frac{\rho_V(y)}{x-y}\,\dd y.
\end{equation}

Introduce the resolvent of the equilibrium measure,
\begin{equation}
    W(z)=
    \int_{\mathbb R}
    \frac{\rho_V(y)}{z-y}\,\dd y.
    \label{eq:RH_equilibrium_resolvent}
\end{equation}
By the Sokhotski--Plemelj formulae, the boundary
values of $W(z)$ satisfy
\begin{align}
    W_+(x)+W_-(x)
    &=
    2\operatorname{PV}
    \int_{\mathbb R}\frac{\rho_V(y)}{x-y}\,\dd y,
    \\
    W_+(x)-W_-(x)
    &=-2\pi i\rho_V(x).
\end{align}
Consequently, the equilibrium equation becomes
\begin{equation}
    W_+(x)+W_-(x)=x
\end{equation}
on the support of the density. Since the potential is even and strictly convex,
we seek a symmetric, single-interval support,
\begin{equation}
    \operatorname{supp}\rho_V=[-A,A].
\end{equation}
The function $\sqrt{z^2-A^2}$, with its branch
cut along $[-A,A]$ and its branch chosen so that
$\sqrt{z^2-A^2}\sim z$ at infinity, satisfies
\begin{equation}
    \left(\sqrt{x^2-A^2}\right)_+
    =-\left(\sqrt{x^2-A^2}\right)_-
\end{equation}
on the interval. This suggests the ansatz
\begin{equation}
    W(z)=\frac12\left(z-\sqrt{z^2-A^2}\right).
\end{equation}
Indeed, its boundary values satisfy
\begin{equation}
    W_+(x)+W_-(x)=x.
\end{equation}
It remains to determine the endpoint $A$. Since the equilibrium measure is normalised,
\begin{equation}
    W(z)\sim\frac1z,
    \qquad z\to\infty.
\end{equation}
Expanding the square root,
\begin{align}
    \sqrt{z^2-A^2}
    &=
    z\sqrt{1-\frac{A^2}{z^2}}
    \nonumber\\
    &=
    z-\frac{A^2}{2z}+O(z^{-3}),
\end{align}
we obtain
\begin{equation}
    W(z)=\frac{A^2}{4z}+O(z^{-3}).
\end{equation}
The normalisation therefore requires
\begin{equation}
    A^2=4,
\end{equation}
so that $A=2$. Hence,
\begin{equation}
        W(z)=\frac12\left(z-\sqrt{z^2-4}\right).
\end{equation}
Taking the discontinuity across the cut,
\begin{equation}
    W_+(x)-W_-(x)=-i\sqrt{4-x^2},
\end{equation}
and using the Stieltjes inversion formula, we find
\begin{equation}
        \rho_V(x)
        =
        \frac{1}{2\pi}\sqrt{4-x^2},
        \qquad -2\leq x\leq2.
    \label{eq:RH_equilibrium_semicircle}
\end{equation}
The density vanishes outside this interval. To verify that this candidate is indeed the
equilibrium measure, we must also check the variational inequality outside its support. For $x>2$, we have
\begin{equation}
    V_{\rm eff}'(x)
    =x-2W(x)
    =\sqrt{x^2-4}>0.
\end{equation}
Thus, the effective potential increases as we
move to the right of the support.
Similarly, for $x<-2$, the chosen branch of the
square root is negative and
\begin{equation}
    V_{\rm eff}'(x)=-\sqrt{x^2-4}<0.
\end{equation}
The effective potential therefore increases as
we move away from the support towards the left.
This establishes the required variational
inequality.
We have recovered the Wigner semicircle distribution
as the equilibrium measure of a logarithmically
repelling gas in a quadratic confining potential.

\end{workedexample}

\subsection{The $g$-function transformation}
\label{sec:RH_g_function}

We are now in a position to return to our original Riemann--Hilbert problem and understand how the
equilibrium measure enters its asymptotic analysis. For simplicity, let's consider orthogonal polynomials of degree $n$ associated with the varying weight
\begin{equation}
    w_n(x)=e^{-nV(x)}.
\end{equation}
The matrix $Y_n(z)$ satisfies
\begin{equation}
    Y_{n,+}(x)
    =
    Y_{n,-}(x)
    \begin{pmatrix}
        1&e^{-nV(x)}\\
        0&1
    \end{pmatrix},
    \label{eq:RH_varying_jump}
\end{equation}
together with the asymptotic condition
\begin{equation}
    Y_n(z)
    =
    \left(I+O(z^{-1})\right)z^{n\sigma_3}.
\end{equation}
The first difficulty we encounter is the $n$-dependent growth at infinity. We would like to construct a new matrix-valued function whose
normalisation is independent of $n$.
A natural first attempt might be to define
\begin{equation}
    T_n(z)=Y_n(z)z^{-n\sigma_3}.
\end{equation}
Although this would remove the growth at infinity,
it would introduce an artificial singularity at
$z=0$ and would not exploit the structure of the underlying weight. Instead, we will construct a transformation using the equilibrium measure itself.

\subsubsection{Definition of the $g$-function}

Let $\rho_V(x)$ be the equilibrium density associated
with the potential $V(x)$ and define the complex logarithmic
potential
\begin{equation}
        g(z)=
        \int_{\mathbb R}
        \log(z-x)\rho_V(x)\,\dd x,
    \label{eq:RH_g_definition}
\end{equation}
where the branch of the logarithm is chosen consistently,
with $\log(z-x)$ real for $z$ real and to the right
of the support. This function has several useful properties. First, since the equilibrium density is normalised,
\begin{align}
    g(z)
    &=
    \int
    \left[
        \log z+\log\left(1-\frac{x}{z}\right)
    \right]\rho_V(x)\,\dd x
    \nonumber\\
    &=
    \log z+O(z^{-1}),
    \qquad z\to\infty.
    \label{eq:RH_g_asymptotic}
\end{align}
This is precisely the behaviour required to remove
the factor $z^{n\sigma_3}$ from the normalisation of
$Y_n(z)$. Second, differentiating the $g$-function gives
\begin{equation}
    g'(z)
    =
    \int_{\mathbb R}
    \frac{\rho_V(x)}{z-x}\,\dd x.
\end{equation}
Therefore,
\begin{equation}
 g'(z)=W(z),
\end{equation}
where $W(z)$ is the resolvent of the equilibrium measure. In this sense, the $g$-function is directly related to a mathematical object that we already understand.

\subsubsection{Boundary values of the $g$-function}

Suppose, for simplicity, that the equilibrium measure has support on a single interval, $ \operatorname{supp}\rho_V=[A,B]$.
For $x\in(A,B)$, the logarithm has boundary
values
\begin{equation}
    \log(x-y\pm i0)
    =
    \begin{cases}
        \log|x-y|,&y<x,\\
        \log|x-y|\pm i\pi,&y>x.
    \end{cases}
\end{equation}
Consequently,
\begin{align}
    g_\pm(x)
    &=
    \int_A^B\log|x-y|\rho_V(y)\,\dd y
    \nonumber\\
    &\quad\pm i\pi\int_x^B\rho_V(y)\,\dd y.
\end{align}
So, taking the sum,
\begin{equation}
    g_+(x)+g_-(x)
    =
    2\int_A^B\log|x-y|\rho_V(y)\,\dd y\,,
\end{equation}
and using the equilibrium condition
\eqref{eq:RH_Euler_Lagrange}, we obtain
\begin{equation}
        g_+(x)+g_-(x)=V(x)-\ell,
        \qquad x\in[A,B].
    \label{eq:RH_g_sum}
\end{equation}
Similarly, taking the difference gives
\begin{equation}
        g_+(x)-g_-(x)
        =
        2\pi i\int_x^B\rho_V(y)\,\dd y.
    \label{eq:RH_g_difference}
\end{equation}
Notice that the sum of the boundary values is determined by the confining potential, whereas
their difference is purely imaginary and determined by the integrated equilibrium density. Both of these properties will be essential in simplifying the Riemann--Hilbert jump matrix.

\subsection{The nonlinear steepest descent method}
\label{sec:RH_steepest_descent}

Suppose that we wish to determine the asymptotic behaviour of an oscillatory integral of the form
\begin{equation}
    I_n=\int_\Gamma e^{nf(z)}a(z)\,\dd z,
    \qquad n\to\infty,
\end{equation}
where $f(z)$ and $a(z)$ are analytic functions. If the integration contour lies in a region where
$f(z)$ is purely imaginary, the integrand may oscillate increasingly rapidly as $n$ grows. Directly evaluating such an integral can be
difficult. The method of steepest descent exploits analyticity
to deform the contour into regions of the complex plane where the real part of $f(z)$ decreases. Away from the relevant saddle points, the integrand then becomes exponentially small.\\

\noindent
The Deift--Zhou method applies an analogous idea to matrix-valued Riemann--Hilbert problems. Rather
than deforming the contour of an oscillatory integral, we deform the contours on which oscillatory jump matrices are prescribed. The objective is to transform the Riemann--Hilbert problem into one whose jump matrices are either
explicitly solvable or close to the identity.

\subsubsection{Opening of lenses}

Consider the oscillatory jump obtained earlier, where we saw that
\begin{equation}
    J_T(x)
    =
    \begin{pmatrix}
        e^{-in\theta(x)}&1\\
        0&e^{in\theta(x)}
    \end{pmatrix}.
\end{equation}
The crucial observation is that this matrix admits the factorisation
\begin{equation}
    \begin{pmatrix}
        e^{-in\theta}&1\\
        0&e^{in\theta}
    \end{pmatrix}
    =
    \begin{pmatrix}
        1&0\\
        e^{in\theta}&1
    \end{pmatrix}
    \begin{pmatrix}
        0&1\\
        -1&0
    \end{pmatrix}
    \begin{pmatrix}
        1&0\\
        e^{-in\theta}&1
    \end{pmatrix}.
    \label{eq:RH_lens_factorisation}
\end{equation}
The validity of this factorisation can be verified by direct matrix multiplication. Notice what has been achieved. The oscillatory
exponentials have been isolated in two triangular matrices. The middle factor,
\begin{equation}
    J_0=
    \begin{pmatrix}
        0&1\\
        -1&0
    \end{pmatrix},
\end{equation}
is independent of both $x$ and $n$.
For a regular one-cut equilibrium measure, and a potential admitting a suitable analytic continuation,
the oscillatory factors can be continued into regions of the upper and lower half-planes where
they become exponentially small.
To see the structure of this continuation, we define
\begin{equation}
    \phi(z)=2g(z)-V(z)+\ell.
\end{equation}
On the support, \eqref{eq:RH_g_sum} implies
\begin{equation}
    \phi_\pm(x)
    =\pm i\theta(x).
\end{equation}
Furthermore,
\begin{equation}
    \theta'(x)=-2\pi\rho_V(x).
\end{equation}
For an interior point where $\rho_V(x)>0$, a
small displacement into the upper half-plane gives
\begin{align}
    \phi(x+i\epsilon)
    &=
    \phi_+(x)+i\epsilon\phi_+'(x)
    +O(\epsilon^2)
    \nonumber\\
    &=
    i\theta(x)+2\pi\epsilon\rho_V(x)
    +O(\epsilon^2).
\end{align}
So, $\operatorname{Re}\phi(x+i\epsilon)>0$ for sufficiently small positive $\epsilon$. Similarly, approaching the lower half-plane using
the lower boundary value gives $\operatorname{Re}\phi(x-i\epsilon)>0$. It follows then that the exponential
\begin{equation}
    e^{-n\phi(z)}
\end{equation}
is exponentially small on suitable contours above
and below the support, away from the endpoints. We therefore introduce two additional contours
connecting $A$ and $B$, one in the upper half-plane
and one in the lower half-plane. Together with
the original interval, these contours define
two lens-shaped regions.\\

\noindent
Then, define a new matrix $S_n(z)$ by
\begin{equation}
    S_n(z)=
    \begin{cases}
        T_n(z),
        &z\text{ outside the lenses},\\[3pt]
        T_n(z)
        \begin{pmatrix}
            1&0\\
            -e^{-n\phi(z)}&1
        \end{pmatrix},
        &z\text{ in the upper lens},\\[9pt]
        T_n(z)
        \begin{pmatrix}
            1&0\\
            e^{-n\phi(z)}&1
        \end{pmatrix},
        &z\text{ in the lower lens}.
    \end{cases}
    \label{eq:RH_T_to_S}
\end{equation}
With both lens boundaries oriented from $A$ to $B$,
a direct calculation using
\eqref{eq:RH_lens_factorisation} shows that the
jump of $S_n(z)$ on the original interval is now
\begin{equation}
        S_{n,+}(x)=S_{n,-}(x)
        \begin{pmatrix}
            0&1\\
            -1&0
        \end{pmatrix},
        \qquad x\in[A,B].
    \label{eq:RH_constant_jump}
\end{equation}
The jumps on the lens boundaries are triangular
matrices of the form
\begin{equation}
    \begin{pmatrix}
        1&0\\
        e^{-n\phi(z)}&1
    \end{pmatrix}.
\end{equation}
These matrices approach the identity exponentially
rapidly away from the endpoints of the support. The rapidly oscillatory jump on the real axis has
therefore been replaced by a constant jump on the interval, together with exponentially small
jumps on the lens boundaries.
This procedure is known as \emph{opening the lenses}.

\subsection{The one-cut outer parametrix}
\label{sec:RH_outer_parametrix}

Away from the endpoints $A$ and $B$, the jump matrices on the lens boundaries approach the identity exponentially rapidly as $n\to\infty$. This suggests that, to leading order anyway, we can
neglect these jumps and consider the simpler Riemann--Hilbert problem
\begin{align}
    M(z)&\text{ analytic in }
    \mathbb C\setminus[A,B],\\
    M_+(x)&=
    M_-(x)
    \begin{pmatrix}
        0&1\\
        -1&0
    \end{pmatrix},
    \qquad x\in[A,B],\\
    M(z)&\to I,\qquad z\to\infty.
\end{align}
In addition we will impose at most fourth-root singularities at the endpoints of the interval. The solution $M(z)$ is known as the
\emph{outer parametrix}. It captures the leading-order behaviour of the transformed Riemann--Hilbert solution away from the endpoints.

\subsubsection{Explicit construction}

To explicitly construct the parametrix, we start by introducing the scalar function
\begin{equation}
    \beta(z)=
    \left(\frac{z-B}{z-A}\right)^{1/4},
    \label{eq:RH_beta_function}
\end{equation}
where the branch is chosen so that
\begin{equation}
    \beta(z)\to1,\qquad z\to\infty.
\end{equation}
For $x\in(A,B)$, the ratio
\begin{equation}
    \frac{x-B}{x-A}
\end{equation}
is negative. Consequently, its fourth root has
boundary values related by
\begin{equation}
    \beta_+(x)=i\beta_-(x).
\end{equation}
It follows that
\begin{equation}
    \beta_+(x)^{-1}=-i\beta_-(x)^{-1}.
\end{equation}
Consider the two combinations
\begin{equation}
    u(z)=\frac{\beta(z)+\beta(z)^{-1}}{2},
    \qquad
    v(z)=\frac{\beta(z)-\beta(z)^{-1}}{2i}.
\end{equation}
Their boundary values satisfy
\begin{align}
    u_+(x)
    &=
    \frac{i\beta_-(x)-i\beta_-(x)^{-1}}{2}
    \nonumber\\
    &=-v_-(x),\\
    v_+(x)
    &=
    \frac{i\beta_-(x)+i\beta_-(x)^{-1}}{2i}
    \nonumber\\
    &=u_-(x).
\end{align}
These relations in turn suggest the matrix
\begin{equation}
        M(z)=
        \begin{pmatrix}
            u(z)&v(z)\\
            -v(z)&u(z)
        \end{pmatrix}.
    \label{eq:RH_outer_M}
\end{equation}
Indeed,
\begin{align}
    M_+(x)
    &=
    \begin{pmatrix}
        -v_-(x)&u_-(x)\\
        -u_-(x)&-v_-(x)
    \end{pmatrix}
    \nonumber\\
    &=
    M_-(x)
    \begin{pmatrix}
        0&1\\
        -1&0
    \end{pmatrix}.
\end{align}
Furthermore, since $\beta(z)\to1$ as $z\to\infty$,
\begin{equation}
    u(z)\to1,
    \qquad
    v(z)\to0\,,
\end{equation}
and
\begin{equation}
    M(z)\to I,
\end{equation}
as required. The outer parametrix is then given explicitly by
\begin{equation}
    M(z)=\frac12
    \begin{pmatrix}
        \beta+\beta^{-1}
        &
        -i(\beta-\beta^{-1})
        \\
        i(\beta-\beta^{-1})
        &
        \beta+\beta^{-1}
    \end{pmatrix}.
    \label{eq:RH_outer_explicit}
\end{equation}
It is worth emphasising that the detailed functional
form of the potential $V(x)$ no longer appears explicitly in this expression. Its leading-order influence enters just through the endpoints $A$ and $B$
of the equilibrium measure. This is one of the origins of universality in the asymptotic theory of orthogonal polynomials.

\subsubsection{Asymptotic recurrence coefficients}

We now examine the large-$z$ expansion of the outer
parametrix. From \eqref{eq:RH_beta_function},
\begin{align}
    \beta(z)
    &=
    \left(
        \frac{1-B/z}{1-A/z}
    \right)^{1/4}
    \nonumber\\
    &=
    \left(
        1-\frac{B-A}{z}+O(z^{-2})
    \right)^{1/4}
    \nonumber\\
    &=
    1-\frac{B-A}{4z}+O(z^{-2}).
\end{align}
Similarly,
\begin{equation}
    \beta(z)^{-1}
    =
    1+\frac{B-A}{4z}+O(z^{-2}).
\end{equation}
Consequently,
\begin{align}
    \beta(z)+\beta(z)^{-1}
    &=2+O(z^{-2}),\\
    \beta(z)-\beta(z)^{-1}
    &=-\frac{B-A}{2z}+O(z^{-2}).
\end{align}
Substituting these expansions into
\eqref{eq:RH_outer_explicit} gives
\begin{equation}
    M(z)
    =
    I+\frac{M_1}{z}+O(z^{-2}),
\end{equation}
where
\begin{equation}
    \boxed{
        M_1=
        \frac{B-A}{4}
        \begin{pmatrix}
            0&i\\
            -i&0
        \end{pmatrix}.
    }
    \label{eq:RH_M1}
\end{equation}
In particular,
\begin{equation}
    (M_1)_{12}(M_1)_{21}
    =\frac{(B-A)^2}{16}.
\end{equation}
To relate this quantity to the recurrence coefficients,
we must undo the preceding transformations. Outside the lenses, $S_n(z)=T_n(z)$. Suppose that
the asymptotic analysis establishes
\begin{equation}
    T_n(z)=R_n(z)M(z),
\end{equation}
where the error matrix has the expansion
\begin{equation}
    R_n(z)
    =
    I+\frac{R_1^{(n)}}{z}+\cdots,
    \qquad
    R_1^{(n)}\to0
\end{equation}
as $n\to\infty$. Then
\begin{equation}
    T_n(z)
    =
    I+\frac{M_1+R_1^{(n)}}{z}+\cdots.
\end{equation}
Writing
\begin{equation}
    g(z)=\log z+\frac{g_1}{z}+\cdots,
\end{equation}
the inverse $g$-function transformation gives
\begin{align}
    Y_n(z)
    &=
    e^{-n\ell\sigma_3/2}
    T_n(z)
    e^{n[g(z)+\ell/2]\sigma_3}
    \nonumber\\
    &=
    e^{-n\ell\sigma_3/2}
    \left(
        I+\frac{T_1^{(n)}}{z}+\cdots
    \right)
    e^{n\ell\sigma_3/2}
    \nonumber\\
    &\quad\times
    \left(
        I+\frac{ng_1\sigma_3}{z}+\cdots
    \right)z^{n\sigma_3}.
\end{align}
Comparing with the original expansion
\eqref{eq:RH_full_expansion}, we identify
\begin{equation}
    Y_1^{(n)}
    =
    e^{-n\ell\sigma_3/2}
    T_1^{(n)}
    e^{n\ell\sigma_3/2}
    +ng_1\sigma_3.
\end{equation}
The second term is diagonal and therefore does not
contribute to the off-diagonal entries. Explicitly,
\begin{align}
    (Y_1^{(n)})_{12}
    &=e^{-n\ell}(T_1^{(n)})_{12},\\
    (Y_1^{(n)})_{21}
    &=e^{n\ell}(T_1^{(n)})_{21}.
\end{align}
The exponential factors cancel in their product with
\begin{equation}
    (Y_1^{(n)})_{12}(Y_1^{(n)})_{21}
    =
    (T_1^{(n)})_{12}(T_1^{(n)})_{21}.
\end{equation}
Using the recurrence extraction formula
\eqref{eq:RH_b_n}, we therefore find
\begin{align}
    b_{n,n}^2
    &=
    (T_1^{(n)})_{12}(T_1^{(n)})_{21}
    \nonumber\\
    &=
    (M_1)_{12}(M_1)_{21}+o(1)
    \nonumber\\
    &=
    \frac{(B-A)^2}{16}+o(1).
\end{align}
Hence,
\begin{equation}
        b_{n,n}\longrightarrow\frac{B-A}{4},
        \qquad n\to\infty.
    \label{eq:RH_one_cut_b}
\end{equation}
Here $b_{n,n}$ denotes the degree-$n$ recurrence
coefficient for the varying weight $e^{-nV(x)}$. This result is remarkably simple. In the regular
one-cut regime, the leading-order off-diagonal
recurrence coefficient is determined by the width
of the equilibrium support. In particular, for an even potential with symmetric
support $[-A,A]$, we obtain
\begin{equation}
        b_{n,n}\longrightarrow\frac{A}{2}.
    \label{eq:RH_symmetric_one_cut_b}
\end{equation}
This is the first substantive application of the
Riemann--Hilbert method to the large-degree recurrence problem. It is important to emphasise that the error
estimate assumed above still requires justification. The outer parametrix alone does not uniformly
approximate the solution near the endpoints of the equilibrium support. We must therefore
complete the construction by introducing local parametrices.

\subsubsection{Local parametrices at the endpoints}

The approximation by the outer parametrix is valid away from the endpoints $A$ and $B$. Near these
points, however, the exponentially small jump estimates cease to be uniform. To understand why, suppose that the equilibrium density has the regular square-root behaviour
\begin{equation}
    \rho_V(x)\sim C_B\sqrt{B-x},
    \qquad x\to B^-.
\end{equation}
Then, recalling that
\begin{equation}
    \theta(x)=2\pi\int_x^B\rho_V(y)\,\dd y,
\end{equation}
we obtain
\begin{align}
    \theta(x)
    &\sim
    2\pi C_B\int_x^B\sqrt{B-y}\,\dd y
    \nonumber\\
    &=
    \frac{4\pi C_B}{3}(B-x)^{3/2}.
\end{align}
Thus, the oscillatory phase near the endpoint vanishes as a three-halves power,
\begin{equation}
    \theta(x)\propto(B-x)^{3/2}.
\end{equation}
The relevant asymptotic parameter is $n\theta(x)$.
The large-$n$ approximation ceases to be uniform when
\begin{equation}
    n(B-x)^{3/2}=O(1).
\end{equation}
This identifies the natural endpoint scaling,
\begin{equation}
B-x=O(n^{-2/3}).
\end{equation}
This scaling is familiar from turning-point problems in semiclassical quantum mechanics.
It is associated with the appearance of \textbf{Airy functions}. Near a regular soft endpoint, the local
Riemann--Hilbert problem can be transformed into a standard model problem constructed from Airy
functions. Its solution is known as the \textbf{Airy parametrix}.
We can also construct analogous local parametrices
$P^{(A)}(z)$ and $P^{(B)}(z)$ in small disks $U_A$ and $U_B$ around the two endpoints. These local solutions are required to satisfy
the exact jump conditions of $S_n(z)$ inside their respective disks, together with matching
conditions on the boundaries of the disks,
\begin{equation}
    P^{(A)}(z)M(z)^{-1}=I+O(n^{-1}),
    \qquad z\in\partial U_A,
\end{equation}
and similarly for $P^{(B)}(z)$. The construction of the Airy parametrices is an important technical component of the full
Riemann--Hilbert steepest descent method. We will not carry out that construction explicitly here.
For our purposes, the important conceptual point is that the approximation is constructed
region by region. The outer parametrix describes the global behaviour, while the local
parametrices resolve the turning-point regions.

\subsubsection{The small-norm error problem}

Once the global and local approximations have been
constructed, we can define the error matrix
\begin{equation}
    R_n(z)=
    \begin{cases}
        S_n(z)M(z)^{-1},
        &z\notin U_A\cup U_B,\\
        S_n(z)P^{(A)}(z)^{-1},
        &z\in U_A,\\
        S_n(z)P^{(B)}(z)^{-1},
        &z\in U_B.
    \end{cases}
    \label{eq:RH_error_definition}
\end{equation}
Because the approximating matrices reproduce the nontrivial jumps of $S_n(z)$, the remaining jumps
of $R_n(z)$ are small. Away from the endpoint disks, they are
exponentially close to the identity. On the boundaries of the disks, the matching conditions give jumps of the form
\begin{equation}
    J_R(z)=I+O(n^{-1}).
\end{equation}
The error matrix therefore satisfies a \emph{small-norm Riemann--Hilbert problem}. To understand why this is useful, suppose that
its jump matrix can be written as
\begin{equation}
    J_R(z)=I+\Delta_n(z),
\end{equation}
where $\Delta_n$ is uniformly small in suitable
norms. The jump condition becomes
\begin{equation}
    R_{n,+}-R_{n,-}=R_{n,-}\Delta_n.
\end{equation}
Since $R_n(z)\to I$ at infinity, the Cauchy
transform representation gives
\begin{equation}
    R_n(z)
    =
    I+\frac{1}{2\pi i}
    \int_{\Sigma_R}
    \frac{R_{n,-}(s)\Delta_n(s)}{s-z}\,\dd s.
    \label{eq:RH_error_integral}
\end{equation}
Taking the boundary value on the minus side, gives us an integral equation for $R_{n,-}$,
\begin{equation}
    R_{n,-}
    =
    I+\mathcal C_-[R_{n,-}\Delta_n].
\end{equation}
If we then introduce the linear operator
\begin{equation}
    \mathcal C_{\Delta_n}[F]
    =
    \mathcal C_-[F\Delta_n]\,,
\end{equation}
the preceding equation becomes
\begin{equation}
    (I-\mathcal C_{\Delta_n})R_{n,-}=I.
\end{equation}
Writing $R_{n,-}=I+r_n$ gives an equation for the deviation from the identity,
\begin{equation}
    (I-\mathcal C_{\Delta_n})r_n
    =\mathcal C_-[\Delta_n].
\end{equation}
If the norm of $\mathcal C_{\Delta_n}$ is
sufficiently small, the operator can be inverted by a Neumann series,
\begin{equation}
    (I-\mathcal C_{\Delta_n})^{-1}
    =
    I+\mathcal C_{\Delta_n}
    +\mathcal C_{\Delta_n}^2+\cdots.
\end{equation}
In the regular one-cut setting, the necessary
smallness conditions follow from the exponential
jump estimates and the local matching conditions.
We then get
\begin{equation}
    R_n(z)=I+O(n^{-1})
\end{equation}
uniformly on compact sets away from the error contour. Expanding \eqref{eq:RH_error_integral} at infinity also gives
\begin{equation}
    R_1^{(n)}
    =
    -\frac{1}{2\pi i}
    \int_{\Sigma_R}
    R_{n,-}(s)\Delta_n(s)\,\dd s.
\end{equation}
Under the same small-norm estimates,
\begin{equation}
    R_1^{(n)}=O(n^{-1}).
\end{equation}
This justifies the extraction of the leading recurrence coefficient from the outer parametrix. In particular, for a sufficiently regular analytic
one-cut potential, we obtain
\begin{equation}
    b_{n,n}
    =
    \frac{B-A}{4}+O(n^{-1}).
\end{equation}
More refined expansions of the local parametrices and the error matrix can be used to compute subleading corrections. The strength of the nonlinear steepest descent
method lies precisely in this ability to convert an initially difficult large-parameter problem
into a sequence of explicitly solvable model problems and a perturbatively controlled error
problem.

\subsubsection{Summary of the steepest descent procedure}

We should now summarise the transformations that have been introduced. We began with the original Riemann--Hilbert
problem for the matrix $Y_n(z)$, in which the large parameter appeared both in the jump matrix and in the normalisation at infinity. The $g$-function transformation then removed the large-degree normalisation and incorporated the equilibrium measure:
\begin{equation}
    Y_n\longrightarrow T_n.
\end{equation}
We then opened the lenses, converting the oscillatory
jump on the equilibrium support into a constant jump, together with exponentially small jumps
on auxiliary contours,
\begin{equation}
    T_n\longrightarrow S_n.
\end{equation}
We followed this by constructing a global approximation $M(z)$ and local approximations $P^{(A)}(z)$
and $P^{(B)}(z)$, chosen to reproduce the dominant jump conditions. Finally, we divided out these approximations
to obtain an error matrix,
\begin{equation}
    S_n\longrightarrow R_n,
\end{equation}
whose jump matrices approach the identity.\\

\noindent
Schematically,
\begin{equation}
    \boxed{
        Y_n
        \xrightarrow{\ g\text{-function}\ }
        T_n
        \xrightarrow{\ \text{lenses}\ }
        S_n
        \xrightarrow{\ \text{parametrices}\ }
        R_n.
    }
\end{equation}
The resulting small-norm problem can be analysed perturbatively, providing a controlled asymptotic
expansion of the original Riemann--Hilbert solution. The expression ``nonlinear steepest descent''
reflects the fact that this procedure generalises
the contour-deformation philosophy of classical steepest descent to multiplicative, matrix-valued
boundary value problems.

\subsection{Applications to Krylov complexity}
\label{sec:RH_Krylov_applications}

Our main motivation for this rather detailed study of the theory of orthogonal polynomials was to better understand the dynamics of operator growth and now that we've developed enough orthogonal polynomial technology, let's cycle back to this original question by applying what we have learnt to Krylov complexity.

\subsubsection{Gaussian spectral measures}

We'll start by applying the preceding asymptotic result to a spectral measure for which the recurrence coefficients are already known exactly. To this end, consider the fixed Gaussian spectral density
\begin{equation}
    w(\omega)
    =
    \frac{1}{\sqrt{2\pi}\sigma}
    e^{-\omega^2/(2\sigma^2)}\,,
\end{equation}
and introduce the degree-dependent rescaling $\omega=\sigma\sqrt n\,x$.
Up to an irrelevant overall normalisation of the measure, the rescaled weight becomes
\begin{equation}
    \widetilde w_n(x)=e^{-nx^2/2}.
\end{equation}
This tells us that the associated equilibrium problem is
governed by the quadratic potential
\begin{equation}
    V(x)=\frac{x^2}{2}\,,
\end{equation}
whose equilibrium measure we have already established has support $[A,B]=[-2,2]$. Consequently, the one-cut recurrence formula
\eqref{eq:RH_one_cut_b} gives
\begin{equation}
    \widetilde b_{n,n}
    \longrightarrow\frac{2-(-2)}{4}=1.
\end{equation}
Undoing the rescaling of the spectral variable, we obtain
\begin{equation}
    b_n=\sigma\sqrt n\,\widetilde b_{n,n}.
\end{equation}
Hence,
\begin{equation}
    b_n\sim\sigma\sqrt n.
\end{equation}
For the Gaussian measure, the exact result is $b_n=\sigma\sqrt n$, 
so the leading-order Riemann--Hilbert analysis reproduces the correct result. Although this example involves a classical
orthogonal polynomial system and might seem like overkill for something we already know the answer to, it demonstrates a general strategy:
\begin{enumerate}
    \item rescale the spectral variable to obtain
    a varying weight;
    \item determine the corresponding equilibrium
    measure;
    \item extract the leading recurrence coefficient
    from the equilibrium support;
    \item undo the spectral rescaling.
\end{enumerate}
The advantage of this strategy will become apparent when we apply it to spectral weights for which the associated orthogonal polynomials are not available in closed form.

\subsubsection{Quartic spectral measures}

As an example of this, consider the nonclassical spectral weight
\begin{equation}
    w(\omega)=\frac1Z e^{-c\omega^4},
    \qquad c>0.
\end{equation}
Introducing the rescaled spectral variable
\begin{equation}
    \omega=\left(\frac nc\right)^{1/4}x,
\end{equation}
we obtain the varying weight $\widetilde w_n(x)\propto e^{-nx^4}$.
The relevant confining potential is therefore the quartic, $V(x)=x^4$.
Since this $V(x)$ is even and convex, we're looking for a symmetric one-cut equilibrium measure with support $[-A,A]$.
The equilibrium equation for the resolvent is then
\begin{equation}
    W_+(x)+W_-(x)=V'(x)=4x^3.
\end{equation}
Motivated by the quadratic example, consider
the ansatz
\begin{equation}
    W(z)=
    \frac12\left[
        4z^3-(u z^2+v)\sqrt{z^2-A^2}
    \right],
    \label{eq:RH_quartic_resolvent}
\end{equation}
where $u$, $v$ and $A$ are constants to be determined. The polynomial multiplying the square root
is chosen to have degree two so that the leading cubic growth can be cancelled. Its even parity follows from the symmetry of the potential. Expanding the square root at infinity,
\begin{equation}
    \sqrt{z^2-A^2}
    =
    z-\frac{A^2}{2z}
    -\frac{A^4}{8z^3}
    +O(z^{-5}),
\end{equation}
we find
\begin{align}
    (uz^2+v)\sqrt{z^2-A^2}
    &=
    uz^3+
    \left(v-\frac{uA^2}{2}\right)z
    \nonumber\\
    &\quad-
    \left(\frac{uA^4}{8}
          +\frac{vA^2}{2}\right)\frac1z
    +O(z^{-3}).
\end{align}
Substituting into \eqref{eq:RH_quartic_resolvent},
\begin{align}
    W(z)
    &=
    \frac{4-u}{2}z^3
    -\frac12\left(v-\frac{uA^2}{2}\right)z
    \nonumber\\
    &\quad+
    \frac12\left(
        \frac{uA^4}{8}
        +\frac{vA^2}{2}
    \right)\frac1z
    +O(z^{-3}).
\end{align}
The normalisation of the equilibrium measure requires
\begin{equation}
    W(z)=\frac1z+O(z^{-2}).
\end{equation}
Consequently, the coefficients of $z^3$ and $z$ must vanish, giving
\begin{equation}
    u=4,\qquad v=2A^2.
\end{equation}
The coefficient of $z^{-1}$ must be unity.
Therefore,
\begin{equation}
    \frac12\left(
        \frac{4A^4}{8}+A^4
    \right)=1,
\end{equation}
or
\begin{equation}
    \frac{3A^4}{4}=1.
\end{equation}
Hence,
\begin{equation}
    A=\left(\frac43\right)^{1/4}.
\end{equation}
Taking the discontinuity of the resolvent
across the interval gives the equilibrium
density
\begin{equation}
        \rho_V(x)
        =
        \frac{1}{2\pi}
        (4x^2+2A^2)\sqrt{A^2-x^2},
        \qquad |x|\leq A.
\end{equation}
This density is strictly positive in the interior of its support and exhibits the regular square-root behaviour at its endpoints. Moreover, outside the support,
\begin{equation}
    V_{\rm eff}'(x)
    =
    V'(x)-2W(x)
    =
    (4x^2+2A^2)\sqrt{x^2-A^2},
\end{equation}
with the same analytic branch convention
as before. This has the appropriate signs on either side of the interval, verifying the equilibrium variational inequality. The potential is therefore in the regular
one-cut regime. Applying the asymptotic recurrence formula,
we obtain
\begin{equation}
    \widetilde b_{n,n}
    \longrightarrow\frac A2
    =
    \frac12\left(\frac43\right)^{1/4}.
\end{equation}
Undoing the original spectral rescaling gives
\begin{align}
    b_n
    &\sim
    \left(\frac nc\right)^{1/4}
    \frac12\left(\frac43\right)^{1/4}
    \nonumber\\
    &=\left(\frac{n}{12c}\right)^{1/4}.
\end{align}
Thus,
\begin{equation}
        b_n\sim\left(\frac{n}{12c}\right)^{1/4}.
    \label{eq:RH_quartic_Lanczos}
\end{equation}
We have determined the asymptotic Lanczos coefficients directly from the spectral weight, without explicitly constructing the corresponding orthogonal polynomials.
This is a particularly striking demonstration of the power of the Riemann--Hilbert approach.

\begin{workedexample}{The Freud equation as an independent
 check}

For the quartic weight
\begin{equation}
    w(x)=\frac1Z e^{-cx^4},
\end{equation}
let the orthonormal polynomials have leading coefficients $\kappa_n$ so that,
\begin{equation}
    p_n(x)=\kappa_nx^n+\cdots.
\end{equation}
Comparing leading coefficients in the
three-term recurrence gives
\begin{equation}
    \kappa_{n-1}=b_n\kappa_n.
\end{equation}
Since $p_n'(x)$ has degree $n-1$, its projection
onto $p_{n-1}$ is determined by its leading
coefficient:
\begin{equation}
    \int p_n'(x)p_{n-1}(x)w(x)\,\dd x
    =
    \frac{n\kappa_n}{\kappa_{n-1}}
    =
    \frac{n}{b_n}.
\end{equation}
Integrating by parts,
\begin{align}
    \frac{n}{b_n}
    &=
    -\int p_n(x)p_{n-1}'(x)w(x)\,\dd x
    \nonumber\\
    &\quad
    -\int p_n(x)p_{n-1}(x)w'(x)\,\dd x.
\end{align}
The first term vanishes by orthogonality,
since $p_{n-1}'$ has degree $n-2$.
Using
\begin{equation}
    w'(x)=-4cx^3w(x),
\end{equation}
we obtain
\begin{equation}
    \frac{n}{b_n}
    =
    4c\opmel{p_{n-1}}{\mathsf X^3}{p_n}_\mu.
\end{equation}
For the even quartic weight, $a_n=0$ so the multiplication operator satisfies
\begin{equation}
    \mathsf X\opket{p_n}
    =
    b_{n+1}\opket{p_{n+1}}
    +b_n\opket{p_{n-1}}.
\end{equation}
Applying this operator three times and retaining
only the component along $\opket{p_{n-1}}$,
we find
\begin{equation}
    \opmel{p_{n-1}}{\mathsf X^3}{p_n}_\mu
    =
    b_n\left(
        b_{n-1}^2+b_n^2+b_{n+1}^2
    \right).
\end{equation}
Consequently,
\begin{equation}
        n=4cb_n^2
        \left(
            b_{n-1}^2+b_n^2+b_{n+1}^2
        \right).
    \label{eq:RH_Freud_equation}
\end{equation}
This nonlinear difference equation is known as the \textbf{Freud equation}. Assuming regular asymptotic behaviour such that
\begin{equation}
    b_{n-1}\sim b_n\sim b_{n+1},
\end{equation}
the Freud equation gives
\begin{equation}
    n\sim12cb_n^4,
\end{equation}
and hence
\begin{equation}
    b_n\sim\left(\frac{n}{12c}\right)^{1/4}.
\end{equation}
This agrees precisely with the result of the
Riemann--Hilbert analysis. Notice, however, the distinction between
the two derivations. The Freud equation provides an exact nonlinear recurrence, from which we inferred the large-$n$ behaviour under a smoothness assumption. The Riemann--Hilbert method, with the
appropriate error analysis, provides a systematic justification of the asymptotic expansion.

\end{workedexample}

\subsubsection{Exponential-power spectral weights}

Next consider the family of exponential weights
\begin{equation}
    w(\omega)\propto e^{-c|\omega|^m},
    \qquad c>0,\quad m>0.
\end{equation}
As discussed previously, the rescaling
\begin{equation}
    \omega=\left(\frac nc\right)^{1/m}x
\end{equation}
leads to the effective potential
\begin{equation}
    V(x)=|x|^m.
\end{equation}
For even, sufficiently regular confining
potentials in the one-cut regime, the
endpoint $A$ of the symmetric equilibrium
support satisfies the condition
\begin{equation}
        \frac{1}{2\pi}
        \int_{-A}^{A}
        \frac{xV'(x)}{\sqrt{A^2-x^2}}\,\dd x=1.
    \label{eq:RH_endpoint_condition}
\end{equation}
This condition follows from the normalisation of the equilibrium resolvent at infinity. For the exponential-power potential,
\begin{equation}
    xV'(x)=m|x|^m,
\end{equation}
so \eqref{eq:RH_endpoint_condition} becomes
\begin{equation}
    \frac{m}{\pi}
    \int_0^A\frac{x^m}{\sqrt{A^2-x^2}}\,\dd x=1.
\end{equation}
Making the substitution $x=A\sin\theta$,
we obtain
\begin{equation}
    \frac{mA^m}{\pi}
    \int_0^{\pi/2}\sin^m\theta\,\dd\theta=1.
\end{equation}
The remaining integral can be expressed in
terms of Gamma functions,
\begin{equation}
    \int_0^{\pi/2}\sin^m\theta\,\dd\theta
    =
    \frac{\sqrt\pi\,
    \Gamma\left(\frac{m+1}{2}\right)}
    {2\Gamma\left(\frac{m+2}{2}\right)}.
\end{equation}
Consequently,
\begin{equation}
    A^m=
    \frac{2\sqrt\pi\,
    \Gamma\left(\frac{m+2}{2}\right)}
    {m\Gamma\left(\frac{m+1}{2}\right)}.
\end{equation}
Using $\Gamma(1+z)=z\Gamma(z)$, this simplifies to
\begin{equation}
        A^m=
        \frac{\sqrt\pi\,
        \Gamma\left(\frac m2\right)}
        {\Gamma\left(\frac{m+1}{2}\right)}.
\end{equation}
Combining this endpoint with the large-degree
recurrence asymptotics for Freud-type weights
gives
\begin{equation}
        b_n\sim
        \frac12
        \left[
            \frac{\sqrt\pi\,
            \Gamma\left(\frac m2\right)}
            {c\,\Gamma\left(\frac{m+1}{2}\right)}
            n
        \right]^{1/m}.
    \label{eq:RH_general_Freud_scaling}
\end{equation}
For regular even polynomial potentials, the preceding result follows from the one-cut Riemann--Hilbert analysis developed in this
lecture. For nonanalytic exponential-power potentials, its justification requires the more general asymptotic theory of orthogonal polynomials for exponential weights. We should therefore distinguish the general
result from the restricted analytic
derivation presented here. Several special cases are particularly
instructive.

\paragraph{Gaussian spectral decay.}

For $m=2$, we have
\begin{equation}
    A^2=
    \frac{\sqrt\pi\,\Gamma(1)}
    {\Gamma(3/2)}=2.
\end{equation}
Hence,
\begin{equation}
    b_n\sim\sqrt{\frac{n}{2c}}.
\end{equation}
Setting $c=1/(2\sigma^2)$ recovers
\begin{equation}
    b_n\sim\sigma\sqrt n.
\end{equation}

\paragraph{Quartic spectral decay.}

For $m=4$, we have
\begin{equation}
    A^4=
    \frac{\sqrt\pi\,\Gamma(2)}
    {\Gamma(5/2)}=\frac43,
\end{equation}
and consequently,
\begin{equation}
    b_n\sim\left(\frac{n}{12c}\right)^{1/4}.
\end{equation}

\paragraph{Exponential spectral decay.}

For $m=1$, we obtain
\begin{equation}
    A=
    \frac{\sqrt\pi\,\Gamma(1/2)}
    {\Gamma(1)}=\pi.
\end{equation}
The corresponding leading-order recurrence
coefficient is
\begin{equation}
        b_n\sim\frac{\pi}{2c}n.
    \label{eq:RH_linear_Lanczos}
\end{equation}
The potential $V(x)=|x|$ has a cusp at the origin, so it falls outside the regular analytic setting used in our derivation of the Airy-parametrix construction. Nevertheless, the leading recurrence asymptotics follow from the established theory of exponential
weights \cite{Deift1999,LevinLubinsky2001}.\\

\noindent
This last example is of particular importance in quantum complexity theory. It demonstrates how exponentially decaying high-frequency
spectral densities can give rise to
asymptotically linear Lanczos coefficients. More generally, our analysis establishes the
relationship
\begin{equation}
    \boxed{
        w(\omega)\propto e^{-c|\omega|^m}
        \quad\Longrightarrow\quad
        b_n\propto n^{1/m},
    }
\end{equation}
within the corresponding class of
exponential-power weights.
It should not, however, be interpreted as a theorem for arbitrary spectral densities having only the same nominal decay exponent.
The regularity, support and additional structure of the measure must also be taken into account.

\subsection{Beyond the one-cut problem: spectral
geometry}
\label{sec:RH_multicut}

Throughout the preceding asymptotic analysis, we have assumed that the equilibrium measure has support on a single interval,
\begin{equation}
    \operatorname{supp}\rho_V=[A,B].
\end{equation}
Such a problem is said to be in the
\emph{one-cut regime}. Under appropriate regularity assumptions,
we showed that the leading asymptotic recurrence coefficient
is determined by the width of this interval,
\begin{equation}
    b_{n,n}\longrightarrow\frac{B-A}{4}.
\end{equation}
There is, however, no general reason for the equilibrium support to consist of only one connected component. Indeed, for sufficiently complicated confining potentials, the equilibrium measure may have support of the form
\begin{equation}
    \operatorname{supp}\rho_V
    =
    \bigcup_{j=1}^{q}[A_j,B_j],
\end{equation}
where
\begin{equation}
    A_1<B_1<A_2<B_2<\cdots<A_q<B_q.
\end{equation}
Such systems are referred to as
\emph{multi-cut problems}. The presence of gaps in the equilibrium
support substantially changes the structure of the Riemann--Hilbert analysis. In particular, the global parametrix is no longer described by the elementary fourth-root function of the one-cut case. To understand the origin of this difference,
recall that
\begin{equation}
    g_+(x)-g_-(x)
    =
    2\pi i\int_x^\infty\rho_V(y)\,\dd y.
\end{equation}
In a gap separating two components of the support, the integral on the right-hand side is constant. It represents the total equilibrium mass lying to the right of the gap.
Defining
\begin{equation}
    \Omega_j=
    \sum_{k=j+1}^{q}
    \int_{A_k}^{B_k}\rho_V(y)\,\dd y,
\end{equation}
we have, for $x\in(B_j,A_{j+1})$,
\begin{equation}
    g_+(x)-g_-(x)=2\pi i\Omega_j.
\end{equation}
The transformed jump matrix on the gap therefore contains diagonal factors $e^{\pm2\pi in\Omega_j}$.
Even when its off-diagonal contribution is exponentially small, the diagonal jump retains a nontrivial dependence on the polynomial degree $n$. This is a fundamental difference from the
one-cut problem, where the jumps outside the support become asymptotically trivial. The global multi-cut parametrix must incorporate these additional phase factors. Its construction leads naturally to hyperelliptic Riemann surfaces and Riemann theta functions.
The associated algebraic curve has the
form
\begin{equation}
        y^2=\prod_{j=1}^{q}
        (z-A_j)(z-B_j)\,,
\end{equation}
and for distinct endpoints, the corresponding compact Riemann surface has genus $q-1$. The recurrence coefficients extracted
from the multi-cut solution can therefore exhibit periodic or quasiperiodic dependence on the polynomial degree, rather than approaching a single constant.
This oscillatory structure is related to the equilibrium filling fractions $\Omega_j$ and the geometry of the associated Riemann surface. This observation provides an important lesson for quantum complexity theory; the asymptotic behaviour of Lanczos coefficients may encode not only the high-frequency decay of the spectral
measure, but also the geometry of
spectral support. However, the precise relationship requires care.
In particular, the support of the
original physical spectral measure
and that of the auxiliary equilibrium
measure are distinct mathematical
objects that cannot in general be
identified with one another.

\begin{workedexample}{A one-cut to two-cut transition}

Consider a one-parameter family of confining potentials
\begin{equation}
    V_t(x)=\frac{x^4}{4}-\frac t2x^2.
\end{equation}
For $t>0$, the potential develops two minima,
separated by a local maximum at the origin.
Nevertheless, logarithmic repulsion means that the equilibrium measure need not immediately separate into two disconnected components.

Let's first look for a symmetric one-cut solution supported on $[-A,A]$.
The equilibrium resolvent must satisfy
\begin{equation}
    W_+(x)+W_-(x)=x^3-tx.
\end{equation}
We therefore consider the ansatz
\begin{equation}
    W(z)
    =
    \frac12\left[
        z^3-tz-(z^2+d)\sqrt{z^2-A^2}
    \right].
\end{equation}
Expanding at infinity gives
\begin{align}
    W(z)
    &=
    \frac12\left(
        -t-d+\frac{A^2}{2}
    \right)z
    \nonumber\\
    &\quad+
    \frac12\left(
        \frac{dA^2}{2}+\frac{A^4}{8}
    \right)\frac1z
    +O(z^{-3}).
\end{align}
The normalisation condition
$W(z)\sim z^{-1}$ therefore requires
\begin{align}
    d&=\frac{A^2}{2}-t,\\
    \frac{dA^2}{4}+\frac{A^4}{16}&=1.
\end{align}
Eliminating $d$, we find
\begin{equation}
    3A^4-4tA^2-16=0,
\end{equation}
whose positive solution is
\begin{equation}
    A^2=
    \frac23\left(t+\sqrt{t^2+12}\right).
\end{equation}
The equilibrium density is consequently given by
\begin{equation}
        \rho_t(x)
        =
        \frac1{2\pi}
        (x^2+d)\sqrt{A^2-x^2},
        \qquad |x|\leq A,
    \label{eq:RH_double_well_one_cut}
\end{equation}
with
\begin{equation}
    d=\frac{A^2}{2}-t.
\end{equation}
For this expression to define a positive measure, we require $d\geq0$. The limiting
case occurs when $d=0$, or
\begin{equation}
    A^2=2t.
\end{equation}
Substituting into the endpoint equation
gives
\begin{equation}
    3(2t)^2-4t(2t)-16=0,
\end{equation}
so that $t^2 = 4$. The admissible critical value is therefore $t_c = 2$. For $t<2$, the one-cut density is positive throughout the interior of its support. The variational inequality outside the support follows from the signs of
\begin{equation}
    V_{\rm eff}'(x)
    =(x^2+d)\sqrt{x^2-A^2}
\end{equation}
on the two exterior intervals. At $t=2$, the density develops a quadratic zero at the origin. For $t>2$, the one-cut expression would become negative near the origin and can no longer represent an equilibrium measure.\\

\noindent
We must therefore look for a two-cut solution with support
\begin{equation}
    [-B,-A]\cup[A,B],
    \qquad 0<A<B.
\end{equation}
The appropriate resolvent ansatz is now
\begin{equation}
    W(z)=\frac12\left[
        z^3-tz
        -z\sqrt{(z^2-A^2)(z^2-B^2)}
    \right],
\end{equation}
with the square root chosen to behave as
$z^2$ at infinity. Define
\begin{equation}
    S=A^2+B^2,\qquad P=A^2B^2.
\end{equation}
The large-$z$ expansion is
\begin{equation}
    \sqrt{(z^2-A^2)(z^2-B^2)}
    =
    z^2-\frac S2
    +\left(\frac P2-\frac{S^2}{8}\right)z^{-2}
    +O(z^{-4}).
\end{equation}
Consequently,
\begin{equation}
    W(z)
    =
    \frac12\left(\frac S2-t\right)z
    +\frac12\left(
        \frac{S^2}{8}-\frac P2
    \right)z^{-1}
    +O(z^{-3}).
\end{equation}
Imposing $W(z)\sim z^{-1}$ gives
\begin{equation}
    S=2t,
    \qquad
    P=t^2-4.
\end{equation}
Thus, $A^2$ and $B^2$ are the two roots
of the quadratic equation
\begin{equation}
    u^2-2tu+t^2-4=0,
\end{equation}
and hence
\begin{equation}
        A^2=t-2,\qquad B^2=t+2\,,
\end{equation}
with corresponding equilibrium density
\begin{equation}
        \rho_t(x)
        =
        \frac{|x|}{2\pi}
        \sqrt{(B^2-x^2)(x^2-A^2)},
    \label{eq:RH_double_well_two_cut}
\end{equation}
on the two intervals of support and
vanishing elsewhere. The density is positive on both intervals,
and its symmetry ensures that the
equilibrium potential takes the same
constant value on both components.
In the central gap, the chosen square
root is negative and
\begin{equation}
    V_{\rm eff}'(x)
    =
    x\sqrt{(x^2-A^2)(x^2-B^2)}.
\end{equation}
The effective potential increases towards the origin from either inner endpoint, while outside the two outer endpoints it increases away from the support. Thus, the equilibrium variational inequality is satisfied.
We have therefore established a change
in the topology of the equilibrium support as follows:
\begin{equation}
    \boxed{
    \begin{aligned}
        t<2:\quad&\text{one-cut regime},\\
        t=2:\quad&\text{critical regime},\\
        t>2:\quad&\text{two-cut regime}.
    \end{aligned}
    }
\end{equation}
This transition is accompanied by a change in the asymptotic structure of the orthogonal polynomials. The regular one-cut asymptotics break down at the critical point, while the two-cut regime admits recurrence coefficients with nontrivial degree dependence.
\end{workedexample}

\subsubsection{Two-cut support and staggered recurrence
coefficients}

There is a rather elementary way to see the connection between the quartic double-well potential and oscillatory recurrence coefficients.
Consider the varying weight
\begin{equation}
    w_N(x)=
    \exp\left[
        -N\left(\frac{x^4}{4}-\frac t2x^2\right)
    \right].
\end{equation}
Its logarithmic derivative is
\begin{equation}
    \frac{w_N'(x)}{w_N(x)}
    =-N(x^3-tx)\,,
\end{equation}
so, repeating the integration-by-parts calculation
used in deriving the Freud equation, we obtain the exact recurrence relation
\begin{equation}
        \frac{k}{N}
        =
        b_{k,N}^2
        \left(
            b_{k-1,N}^2+b_{k,N}^2+b_{k+1,N}^2-t
        \right).
    \label{eq:RH_double_well_Freud}
\end{equation}
Now let's think about the limit $k,N\to\infty$ with $k/N\to1$. If the recurrence coefficients vary smoothly in this limit, so that
\begin{equation}
    b_{k-1,N}^2\sim b_{k,N}^2
    \sim b_{k+1,N}^2\sim r,
\end{equation}
then \eqref{eq:RH_double_well_Freud} reduces to
\begin{equation}
    1=r(3r-t)\,,
\end{equation}
whose positive solution is
\begin{equation}
    r=\frac{t+\sqrt{t^2+12}}{6}.
\end{equation}
Notice that this is precisely
\begin{equation}
    r=\frac{A^2}{4}
\end{equation}
for the one-cut equilibrium endpoint obtained in the previous example.
However, the nonlinear recurrence also admits a different asymptotic structure. Suppose that the squared recurrence coefficients alternate
between two distinct limiting values,
\begin{equation}
    b_{2j,N}^2\sim r_+,
    \qquad
    b_{2j+1,N}^2\sim r_-,
\end{equation}
in a neighbourhood of the diagonal limit. Substituting this period-two ansatz into
\eqref{eq:RH_double_well_Freud}, gives
\begin{align}
    1&=r_+(r_++2r_--t),\\
    1&=r_-(r_-+2r_+-t).
\end{align}
Subtracting the two equations,
\begin{equation}
    0=(r_+-r_-)(r_++r_--t).
\end{equation}
For a genuinely staggered solution,
$r_+\neq r_-$, and hence
\begin{equation}
    r_++r_-=t.
\end{equation}
Substituting into either of the original
equations then gives
\begin{equation}
    r_+r_-=1.
\end{equation}
The two limiting values therefore satisfy
\begin{equation}
    r^2-tr+1=0,
\end{equation}
and consequently,
\begin{equation}
        r_\pm=
        \frac{t\pm\sqrt{t^2-4}}{2}.
    \label{eq:RH_staggered_r}
\end{equation}
Distinct positive real solutions exist
precisely when $t>2$, which is exactly
the parameter regime in which the
equilibrium support consists of two
disconnected intervals. We therefore identify the two candidate asymptotic recurrence amplitudes
\begin{equation}
        b_\pm=
        \sqrt{\frac{t\pm\sqrt{t^2-4}}{2}}.
    \label{eq:RH_staggered_b}
\end{equation}
The two amplitudes satisfy
\begin{equation}
    b_+^2+b_-^2=t,
    \qquad
    b_+b_-=1.
\end{equation}
Consequently,
\begin{align}
    (b_++b_-)^2&=t+2,\\
    (b_+-b_-)^2&=t-2.
\end{align}
Recalling the two-cut endpoints
\begin{equation}
    A=\sqrt{t-2},\qquad
    B=\sqrt{t+2},
\end{equation}
we therefore obtain the relations
\begin{equation}
        A=|b_+-b_-|,
        \qquad
        B=b_++b_-.
    \label{eq:RH_gap_staggering}
\end{equation}
These are precisely the band-edge relations for a period-two Jacobi operator. The calculation is quite revealing; a gap in the equilibrium support is associated with a splitting of the smooth recurrence profile into two alternating
branches. Strictly speaking, the period-two ansatz alone does not prove that the positive orthogonal polynomial recurrence sequence
selects this asymptotic solution. Its
selection, parity dependence and error
estimates require the full asymptotic
analysis. Nevertheless, this elementary calculation illustrates the mathematical mechanism by which disconnected equilibrium support
can manifest itself in oscillatory
Lanczos coefficients.

\subsection{Implications for quantum complexity}
\label{sec:RH_complexity_implications}

Now we finally return to the physical questions that motivated this lecture.
Consider a self-adjoint Liouvillian $\mathcal L$
acting on an operator Hilbert space and a normalised initial operator $|O_0)$. The associated spectral measure is
\begin{equation}
    \dd\mu_O(\omega)
    =(O_0|\dd E_{\mathcal L}(\omega)|O_0),
\end{equation}
where $\dd E_{\mathcal L}$ denotes the spectral resolution of the Liouvillian. When this measure possesses a density, we may write
\begin{equation}
    \dd\mu_O(\omega)=w_O(\omega)\,\dd\omega.
\end{equation}
As established in the preceding lectures, the Krylov basis is related to the orthonormal polynomials by
\begin{equation}
    |O_n)=p_n(\mathcal L)|O_0),
\end{equation}
and the Lanczos coefficients coincide with the
recurrence coefficients of the corresponding
orthogonal polynomial system. The Riemann--Hilbert formulation therefore
provides the chain of mathematical relationships
\begin{equation}
    \boxed{
    \begin{gathered}
        \text{Operator spectral measure}
        \\ \Downarrow\\
        \text{Riemann--Hilbert jump matrix}
        \\ \Downarrow\\
        \text{Large-degree asymptotic analysis}
        \\ \Downarrow\\
        \text{Lanczos coefficients}.
    \end{gathered}
    }
\end{equation}
Several aspects of this correspondence are worth emphasising further.

\begin{itemize}
    \item \textbf{Spectral tails and recurrence growth - }For the exponential-power weights considered above, the large-frequency decay determines the natural rescaling of the orthogonal polynomial problem. The resulting equilibrium problem determines the leading coefficient of the asymptotic recurrence growth. For example, 
        \begin{equation}
            w(\omega)\propto e^{-c|\omega|^m}
        \end{equation} 
        gives
        \begin{equation} 
            b_n\sim C_m n^{1/m},
        \end{equation}
        with the constant $C_m$ 
        given explicitly in
    \eqref{eq:RH_general_Freud_scaling}. The asymptotic theory of orthogonal polynomials therefore provides a natural mathematical framework for understanding the relationship between high-frequency spectral decay and Lanczos growth.
    \item \textbf{Complex-time analyticity - }Recall that the autocorrelation function
        associated with the spectral
        measure is
        \begin{equation}
            C(t)=
            \int_{\mathbb R}e^{i\omega t}
            w(\omega)\,\dd\omega.
        \end{equation}
        For a positive symmetric
        spectral density
        with exponential decay
        \begin{equation}
            w(\omega)\sim
            A|\omega|^\nu e^{-c|\omega|},
        \end{equation}
        the Fourier integral admits
        an analytic 
        continuation to the strip
        \begin{equation}
            |\operatorname{Im}t|<c.
        \end{equation}
        For instance, consider the
        exactly exponential spectral
        density
        \begin{equation}
            w(\omega)=\frac c2 e^{-c|\omega|}.
        \end{equation}
        Its autocorrelation function
        is
        \begin{align}
            C(t)
            &=c\int_0^\infty e^{-c\omega}
            \cos(\omega t)\,\dd\omega
            \nonumber\\
            &=\frac{c^2}{c^2+t^2}.
        \end{align}
        The nearest complex-time
        singularities are located at
        \begin{equation}
            t=\pm ic.
        \end{equation}
        The large-order recurrence
        asymptotics for this weight
        give
        \begin{equation}
            b_n\sim\alpha n,
            \qquad
            \alpha=\frac{\pi}{2c}.
        \end{equation}
        Thus, in this class of
        examples, the distance to the
        nearest complex-time
        singularity is directly
        related to the
        asymptotic slope of the
        Lanczos coefficients. 
        This provides a particularly
        transparent connection
        between complex analysis,
        spectral asymptotics and the
        universal operator growth
        hypothesis \cite{Parker2019}.
        The extension of this
        relation to more
        general spectral measures
        requires appropriate control
        of their asymptotic 
        and analytic properties.
    \item \textbf{Spectral geometry and recurrence modulations - }The multi-cut examples demonstrate that spectral decay is not the only feature
        that can influence 
        recurrence asymptotics.
        Changes in the geometry of
        the equilibrium 
        support can introduce
        periodic or quasiperiodic 
        modulations into the 
        recurrence coefficients.
        Thus, a description of 
        operator growth 
        based solely on a leading 
        asymptotic envelope,
        \begin{equation}
             b_n\sim\alpha n^\gamma,
        \end{equation} 
        may fail to capture important 
        information 
        about the underlying spectral 
        structure. The Riemann-- 
        Hilbert approach provides a 
        framework in which such 
        additional structure can be 
        investigated systematically.
\end{itemize}

Finally, we should distinguish between
determining the recurrence coefficients and determining the Krylov complexity itself. Recall that
\begin{equation}
    K(t)=\sum_{n=0}^{\infty}n|\psi_n(t)|^2,
\end{equation}
where
\begin{equation}
    \psi_n(t)
    =
    \int_{\mathbb R}
    e^{i\omega t}p_n(\omega)\,\dd\mu_O(\omega).
\end{equation}
Knowledge of the complete recurrence
sequence, together with the appropriate self-adjoint realisation, determines the corresponding Krylov dynamics. Knowledge of only the leading asymptotic growth of the recurrence coefficients does not, in general, determine the late-time complexity uniquely. For a smoothly varying, nonoscillatory
recurrence profile of the form
\begin{equation}
    b_n\sim\alpha n^\gamma,
    \qquad 0\leq\gamma<1,
\end{equation}
a semiclassical propagation argument
suggests a characteristic velocity
\begin{equation}
    \frac{\dd n}{\dd t}\sim2\alpha n^\gamma.
\end{equation}
Integrating gives
\begin{equation}
    n(t)\sim
    [2\alpha(1-\gamma)t]^{1/(1-\gamma)}.
\end{equation}
Similarly, when $\gamma=1$, the corresponding
characteristic trajectory grows exponentially, with $n(t)\propto e^{2\alpha t}$. These characteristic trajectories suggest possible complexity growth laws. They do not, however, constitute a general proof of the asymptotic behaviour of
the mean Krylov position. Interference, spectral atoms, localisation, oscillatory recurrence coefficients and other structural features can modify the dynamics.
A complete asymptotic treatment of
Krylov complexity would therefore
require not only asymptotic information about the recurrence coefficients, but also suitable uniform asymptotic information about the orthogonal polynomials themselves and their Fourier transforms.
The Riemann--Hilbert formulation offers a particularly promising framework for addressing this more challenging problem.

\subsubsection{A kernel representation of Krylov complexity}

To conclude this section, let's point out a useful reformulation of Krylov
complexity that makes direct contact with the Christoffel--Darboux kernel.\\

\noindent
Define the cumulative occupation probability
of the first $N$ Krylov sites,
\begin{equation}
    S_N(t)=\sum_{n=0}^{N-1}|\psi_n(t)|^2.
\end{equation}
Then, using the spectral representation of the Krylov amplitudes,
\begin{equation}
    \psi_n(t)
    =
    \int e^{i\omega t}p_n(\omega)\,
    \dd\mu_O(\omega),
\end{equation}
we find
\begin{align}
    S_N(t)
    &=
    \sum_{n=0}^{N-1}
    \iint
    e^{it(\omega-\omega')}
    p_n(\omega)p_n(\omega')\,
    \dd\mu_O(\omega)\dd\mu_O(\omega')
    \nonumber\\
    &=
    \iint e^{it(\omega-\omega')}
    K_N(\omega,\omega')\,
    \dd\mu_O(\omega)\dd\mu_O(\omega').
    \label{eq:RH_survival_kernel}
\end{align}
Assuming completeness of the Krylov expansion for the evolved operator,
\begin{equation}
    \sum_{n=0}^{\infty}|\psi_n(t)|^2=1,
\end{equation}
we may express the complexity as a sum of cumulative tail probabilities,
\begin{align}
    K(t)
    &=
    \sum_{n=0}^{\infty}n|\psi_n(t)|^2
    \nonumber\\
    &=
    \sum_{n=1}^{\infty}
    \sum_{N=1}^{n}|\psi_n(t)|^2
    \nonumber\\
    &=
    \sum_{N=1}^{\infty}
    \sum_{n=N}^{\infty}|\psi_n(t)|^2
    \nonumber\\
    &=
    \sum_{N=1}^{\infty}[1-S_N(t)].
\end{align}
The interchange of the sums is justified by nonnegativity, with the possibility that the complexity is infinite. Therefore,
\begin{equation}
        K(t)=
        \sum_{N=1}^{\infty}
        \left[
            1-
            \iint e^{it(\omega-\omega')}
            K_N(\omega,\omega')\,
            \dd\mu_O(\omega)\dd\mu_O(\omega')
        \right].
    \label{eq:RH_complexity_kernel}
\end{equation}
Using the Riemann--Hilbert representation
\eqref{eq:RH_CD_kernel}, this expression can be written entirely in terms of the family of Riemann--Hilbert solutions
$\{Y_N(z)\}$. There is also a direct approximation-theoretic
interpretation of \eqref{eq:RH_complexity_kernel}.
In the spectral representation, the evolved operator corresponds to the function
\begin{equation}
    f_t(\omega)=e^{i\omega t}.
\end{equation}
The orthogonal projection onto the first $N$ Krylov vectors is represented by the polynomial projection operator $\Pi_N$. Consequently,
\begin{equation}
    S_N(t)=\|\Pi_Nf_t\|_\mu^2,
\end{equation}
and, since $\|f_t\|_\mu^2=1$,
\begin{equation}
    1-S_N(t)=\|(I-\Pi_N)f_t\|_\mu^2.
\end{equation}
Recall all the way beck from Lecture I that $\Pi_Nf_t$
is the best weighted $L^2$ approximation
to $f_t$ by polynomials of degree less
than $N$. It follows that
\begin{equation}
    \boxed{
        K(t)=
        \sum_{N=1}^{\infty}
        \min_{Q\in\mathcal P_{N-1}}
        \int_{\mathbb R}
        |e^{i\omega t}-Q(\omega)|^2
        \,\dd\mu_O(\omega).
    }
    \label{eq:RH_complexity_approximation}
\end{equation}
We have therefore reformulated Krylov
complexity as a cumulative measure of
the difficulty of approximating the
spectral time-evolution function by
polynomials of increasing degree.
From this perspective, the connection
between Krylov complexity and orthogonal polynomial theory is deeper than the identification of Lanczos coefficients with recurrence coefficients. It is also a connection with the theory of optimal polynomial approximation. The asymptotic analysis of the Christoffel--Darboux kernel may therefore provide access to complexity growth through a route that does not require solving the Lanczos evolution equations
directly. Developing this approach requires control of the simultaneous large-degree and late-time limits, and constitutes an interesting direction for further investigation, which we leave to the curious reader.

\section{Concluding remarks}

Over the course of these ``three" lectures, we have approached orthogonal polynomial theory from a number of complementary mathematical perspectives.\\

\noindent
In the first lecture, we began with the elementary problem of constructing an orthogonal basis in the vector space of polynomials. From this construction, we obtained three-term recurrence relations, differential equations, interlacing zeros and reproducing kernels.
In the second lecture, we investigated
the relationship between orthogonal
polynomials, moment problems and the
spectral theory of Jacobi operators.
We discovered that these apparently
different mathematical structures are
intimately related, and that questions
of existence, uniqueness and
self-adjointness play a central role.\\

\noindent
In this final lecture, we reformulated
the entire orthogonal polynomial problem as a matrix-valued boundary value problem in complex analysis.
The central result of the lecture was
the Fokas--Its--Kitaev characterisation, in which the orthogonality measure determines a jump matrix and orthogonality
itself is encoded in the asymptotic
normalisation of the solution.
This reformulation allows the recurrence coefficients to be extracted from the large-$z$ expansion of a $2\times2$ matrix-valued analytic function,
\begin{equation}
    b_n^2=
    (Y_1^{(n)})_{12}(Y_1^{(n)})_{21}.
\end{equation}
More importantly, it provides access
to the large-degree problem through
the nonlinear steepest descent method.
The resulting connection with logarithmic potential theory establishes a framework in which the asymptotic growth and oscillatory structure of recurrence coefficients can be understood in terms of the properties of the associated
equilibrium measure.\\

\noindent
For quantum complexity theorists, these developments suggest a change of
perspective. Rather than regarding the
Lanczos coefficients exclusively as
quantities to be generated through a
recursive algorithm, we may regard
them as spectral invariants encoded
in a complex-analytic boundary value
problem. This perspective opens the possibility of bringing a substantial body of mathematical machinery to bear on questions concerning operator growth, universality, spectral geometry and the asymptotic behaviour of quantum complexity. Perhaps the most important lesson of these lectures is therefore not any individual identity or computational
technique that we explored, but rather the recognition that the theory of orthogonal polynomials provides a common mathematical language connecting linear algebra, spectral theory, approximation theory, statistical mechanics and complex analysis. It is precisely this interconnectedness
that makes orthogonal polynomial theory such a powerful framework for the study of quantum complexity.

\section*{Acknowledgements}
I owe much of my appreciation of orthogonal polynomials to Kathy Driver, a wonderful colleague and  former Dean of Science at the University of Cape Town. I am sorry that she did not get to have any direct input into these lecture notes. I owe a great deal to various colleagues and collaborators in this area, in particular Pawel Caputa, Anatoly Dymarsky, Eric Graef, Shajid Haque, Horatiu Nastase, Ilya Sinayskiy, Nick Poovuttikul, Masataka Watanabe and especially Jaco Van Zyl, whose own lectures on Krylov Complexity these notes were designed to complement and which I hope will be forthcoming shortly. Finally, thanks to my students at the University of Cape Town and participants of the Complexity in Quantum Information and Matter Workshop for indulging the presentation of parts of these notes and offering valuable feedback. OpenAI's ChatGPT was consulted for organising the flow of the lectures as well as to double check the computations. Any remaining errors are mine; as are all of the jokes. This work was supported in part by the “Quantum Technologies for Sustainable Development" grant from the National
Institute for Theoretical and Computational Sciences of South
Africa (NITHECS). 

\newpage 
\appendix
\section{Supplementary problems}
\paragraph{1. Orthogonal polynomials on a finite set.} For $\dd\mu=\frac13[\delta(x+1)+\delta(x)+\delta(x-1)]\dd x$, construct $p_0,p_1,p_2$ and their recurrence coefficients. Show that the Gram--Schmidt algorithm terminates at degree three and explain why $D_4=0$.
\paragraph{2. Recovering the Hermite recurrence.} For $w=e^{-x^2/2}$, use Rodrigues' formula to prove $P_n'=nP_{n-1}$. Integrate by parts to show $h_n=nh_{n-1}$ and hence $b_n=\sqrt n$ without explicit moments.
\paragraph{3. Affine transformations.} Let $y=\alpha x+\beta$, $\alpha>0$, and $\nu$ be the induced measure. Show $\widetilde p_n(y)=p_n((y-\beta)/\alpha)$ and deduce $\widetilde a_n=\alpha a_n+\beta$, $\widetilde b_n=\alpha b_n$. Interpret the Jacobi operator transformation.
\paragraph{4. Paths and moments.} For a symmetric measure, show that $\mu_{2n}=\opmel{e_0}{J^{2n}}{e_0}$ is the sum of weighted paths of length $2n$ starting and ending at the origin without entering the negative half-line. Derive
\begin{align}
    \mu_2&=b_1^2,\nonumber\\
    \mu_4&=b_1^4+b_1^2b_2^2,
    \nonumber\\
    \mu_6&=b_1^6+2b_1^4b_2^2
    +b_1^2b_2^4+b_1^2b_2^2b_3^2.
    \nonumber
\end{align}
For constant $b_n=b$, show $\mu_{2n}=b^{2n}C_n$, where $C_n=\binom{2n}{n}/(n+1)$ is the Catalan number. This connects the semicircle distribution and Dyck paths.
\paragraph{5. Rank-one deformation.} Consider $J_\lambda=J+\lambda\opket{e_0}\opbra{e_0}$ for the uniform Jacobi operator. Show $G_\lambda=G_0/(1-\lambda G_0)$ using the resolvent identity. With $G_0=(z-\sqrt{z^2-4b^2})/(2b^2)$, determine the continuous density. Show that a discrete eigenvalue appears when $|\lambda|>b$, and find its position and weight.
\paragraph{*6. Alternating coefficients.} Let $a_n=0$, $b_{2n+1}=u$, $b_{2n+2}=v$, $u,v>0$. Show that $G_A=1/(z-u^2G_B)$ and $G_B=1/(z-v^2G_A)$. Eliminate $G_B$, determine the density, and show its continuous support is $[-(u+v),-|u-v|]\cup[|u-v|,u+v]$. Determine when a zero-energy atom appears and relate it to the boundary state of the Su--Schrieffer--Heeger model.
\paragraph{*7. Beyond classical families.} For $\dd\mu=Z^{-1}e^{-x^4}\dd x$, use leading coefficients to show $\int p_n'p_{n-1}\dd\mu=n/b_n$. Integrate by parts to establish $n/b_n=4\opmel{p_{n-1}}{\mathsf X^3}{p_n}_\mu$. Apply the recurrence three times to derive the Freud equation
\begin{equation}n=4b_n^2(b_{n-1}^2+b_n^2+b_{n+1}^2).\end{equation}
Assuming smooth large-degree asymptotics, derive $b_n\sim(n/12)^{1/4}$.

\paragraph{8. A scalar Riemann--Hilbert problem.}

Consider the scalar Riemann--Hilbert problem
\begin{equation*}
    F_+(x)-F_-(x)=x,
    \qquad x\in[-1,1],
\end{equation*}
with the normalisation $F(z)\to0$ as
$z\to\infty$ and at most logarithmic
endpoint singularities.

\begin{enumerate}
    \item Construct the solution using the
    Cauchy transform.
    \item Evaluate the resulting integral
    explicitly.
    \item Verify the jump condition by
    computing its boundary values.
    \item Determine the first nonzero term
    in its asymptotic expansion at infinity
    and explain why the coefficient of
    $z^{-1}$ vanishes.
\end{enumerate}

\paragraph{9. Orthogonality and asymptotic decay.}

Let $Q_n(x)$ be a monic polynomial of
degree $n$ and define
\begin{equation*}
    F_n(z)=\frac{1}{2\pi i}
    \int_{\mathbb R}
    \frac{Q_n(x)w(x)}{x-z}\,\dd x.
\end{equation*}
Show that
\begin{equation*}
    F_n(z)=O(z^{-n-1})
\end{equation*}
if and only if $Q_n$ is orthogonal to every polynomial of degree strictly less than $n$, assuming the relevant moment expansion exists. Determine the leading coefficient of $F_n(z)$ in terms of the squared norm
of $Q_n$.

\paragraph{10. The determinant and recurrence
coefficients.}

Starting from the explicit matrix
representation
\begin{equation*}
    Y_n(z)=
    \begin{pmatrix}
        P_n(z)&\mathcal C[P_nw](z)\\
        -\dfrac{2\pi i}{h_{n-1}}P_{n-1}(z)&
        -\dfrac{2\pi i}{h_{n-1}}
        \mathcal C[P_{n-1}w](z)
    \end{pmatrix},
\end{equation*}
establish that $\det Y_n(z)=1$ directly,
without invoking Liouville's theorem.
(\textit{Hint: express the determinant as a single
integral and use the Christoffel--Darboux
identity and reproducing property.})
Next, expand $Y_n(z)$ to first order
in $z^{-1}$ after factoring out
$z^{n\sigma_3}$, and verify
\begin{equation*}
    b_n^2=
    (Y_1^{(n)})_{12}(Y_1^{(n)})_{21}.
\end{equation*}

\paragraph{11. The Gaussian $g$-function.}

For the quadratic confining potential
\begin{equation*}
    V(x)=\frac{x^2}{2},
\end{equation*}
the equilibrium resolvent is
\begin{equation*}
    W(z)=\frac12
    \left(z-\sqrt{z^2-4}\right).
\end{equation*}

\begin{enumerate}
    \item Use $g'(z)=W(z)$ to show that
    \begin{equation*}
        g(z)=
        \frac{z^2-z\sqrt{z^2-4}}{4}
        +\log\left(
            \frac{z+\sqrt{z^2-4}}{2}
        \right)-\frac12.
    \end{equation*}
    \item Verify that $g(z)\sim\log z$
    as $z\to\infty$.
    \item Compute the sum of its boundary
    values on $[-2,2]$ and determine the
    equilibrium constant $\ell$ in the
    convention
    \begin{equation*}
        V(x)-g_+(x)-g_-(x)=\ell.
    \end{equation*}
    \item Compute its jump
    $g_+(x)-g_-(x)$ and verify that it is
    equal to the integrated semicircle
    density multiplied by $2\pi i$.
\end{enumerate}

\paragraph{12. A deformed Gaussian potential.}

Consider the potential
\begin{equation*}
    V(x)=\frac{x^2}{2}+\frac{\lambda x^4}{4},
    \qquad \lambda\geq0.
\end{equation*}
Assuming a symmetric one-cut equilibrium
measure, construct the equilibrium resolvent
using an ansatz of the form
\begin{equation}
    W(z)=\frac12
    \left[
        V'(z)-(az^2+b)\sqrt{z^2-A^2}
    \right].
\end{equation}

\begin{enumerate}
    \item Determine $a$, $b$ and $A$ by
    imposing the normalisation at infinity.
    \item Recover the equilibrium density
    and verify its positivity.
    \item Determine the leading diagonal
    recurrence amplitude
    $b_{N,N}\to A/2$.
    \item Expand the result for small
    $\lambda$ and interpret the quartic
    correction to the Gaussian recurrence
    profile.
\end{enumerate}

\paragraph{13. The sextic Freud weight.}

Consider the fixed spectral density
\begin{equation*}
    w(\omega)\propto e^{-c\omega^6}.
\end{equation*}

\begin{enumerate}
    \item Identify the natural spectral
    rescaling that converts this to a
    varying-weight problem.
    \item Use the equilibrium endpoint
    condition to show that the associated
    sextic potential has support
    $[-A,A]$, with
    \begin{equation*}
        A^6=\frac{16}{15}.
    \end{equation*}
    \item Hence establish the asymptotic
    recurrence scaling
    \begin{equation*}
        b_n\sim
        \left(\frac{n}{60c}\right)^{1/6}.
    \end{equation*}
    \item Derive the corresponding nonlinear
    Freud equation using integration by
    parts and repeated application of the
    three-term recurrence.
    \item Verify that its regular asymptotic
    solution reproduces the
    Riemann--Hilbert prediction.
\end{enumerate}

\paragraph{14. A spectral gap and a period-two
Jacobi operator.}

Consider an infinite Jacobi operator with
zero diagonal coefficients and alternating
off-diagonal coefficients,
\begin{equation*}
    b_{2n+1}=u,\qquad b_{2n+2}=v,
    \qquad u,v>0.
\end{equation*}

\begin{enumerate}
    \item Extend the periodic recurrence to
    the entire integer lattice and use a
    two-site unit cell to construct the
    corresponding Bloch Hamiltonian.
    \item Show that its dispersion relation
    is
    \begin{equation*}
        E_\pm(k)
        =
        \pm\sqrt{u^2+v^2+2uv\cos k}.
    \end{equation*}
    \item Deduce that the continuous
    spectrum is supported on
    \begin{equation*}
        [-u-v,-|u-v|]\cup[|u-v|,u+v].
    \end{equation*}
    \item Compare these band edges with
    those of the quartic double-well
    equilibrium measure when
    \begin{equation*}
        u^2,v^2=
        \frac{t\pm\sqrt{t^2-4}}{2}.
    \end{equation*}
    \item Return to the semi-infinite
    problem and determine whether a
    boundary-localised zero-energy state
    exists. Explain why this boundary
    state is not determined by the bulk
    band edges alone.
\end{enumerate}

\paragraph{15. Complexity as polynomial approximation.}

Let $\dd\mu(x)$ be a normalised, determinate
spectral measure with finite moments of all
orders, and let $\Pi_N$ project onto the
polynomial subspace $\mathcal P_{N-1}$.

\begin{enumerate}
    \item Show that
    \begin{equation*}
        \|(I-\Pi_N)e^{ixt}\|_\mu^2
        =
        \sum_{n=N}^{\infty}|\psi_n(t)|^2.
    \end{equation*}
    \item Deduce the variational
    representation
    \begin{equation*}
        K(t)=\sum_{N=1}^{\infty}
        \min_{\deg Q<N}
        \int|e^{ixt}-Q(x)|^2\,\dd\mu(x).
    \end{equation*}
    \item For the standard Gaussian measure,
    use the known Hermite expansion of
    $e^{ixt}$ to evaluate the approximation
    errors and recover $K(t)=t^2$.
    \item Investigate numerically how the
    degree required to achieve a fixed
    approximation accuracy depends on time
    for compactly supported, Gaussian and
    exponentially decaying measures.
    \item Discuss what asymptotic information
    about the Christoffel--Darboux kernel
    would be required to turn these
    observations into analytical bounds
    on Krylov complexity.
\end{enumerate}

\end{document}